%% file: paper.tex
\documentclass[%superscriptaddress,
reprint,
nofootinbib,
 amsmath,amssymb,
 aps,
 pra,
 superscriptaddress,
floatfix,
]{revtex4-2}

\usepackage{amsthm}
\usepackage{makecell}
\usepackage{balance}
\usepackage{todonotes}
\usepackage{tikz}
\usepackage{mathtools}
\usepackage{ragged2e} 
\usepackage{xcolor}
\usepackage{dcolumn}% Align table columns on decimal point
\usepackage{bm}% bold math
\usepackage{bbm}
\usepackage{orcidlink}
\usepackage{physics}

\let\bra\undefined
\let\ket\undefined
\let\braket\undefined
\let\ketbra\undefined
\let\norm\undefined 
\usepackage[version=4]{mhchem}
\usepackage{gensymb}
\usepackage{textcomp}
\makeatletter
\let\old@makecaption=\@makecaption
\usepackage{subcaption}
\let\@makecaption=\old@makecaption
\makeatother
\usepackage{silence}
\usepackage[normalem]{ulem}
\usepackage{graphicx,multirow}
\usepackage{array}
\usepackage{paralist}
\usepackage[printonlyused,withpage,nolist]{acronym}
\makeatletter
\AtBeginDocument{%
  \renewcommand*{\AC@hyperlink}[2]{%
    \begingroup
      \hypersetup{hidelinks}%
      \hyperlink{#1}{#2}%
    \endgroup
  }%
}
\makeatother
\usepackage{hyperref}

\usepackage[capitalize]{cleveref}
\usepackage[super]{nth}
\usepackage{lipsum}

\usepackage{booktabs}
\usepackage{dsfont}

\input{math}

\usepackage{crefthmpatch}
\crefthmalias{corollary}{theorem}
\crefthmalias{lemma}{theorem}
\crefthmalias{proposition}{theorem}
\crefthmalias{definition}{theorem}
\crefthmalias{observation}{theorem}
\crefthmalias{example}{theorem}
\crefname{observation}{Observation}{Observations}
\crefname{example}{Example}{Examples}

\definecolor{fra}{rgb}{0.1,0.5,0.1}

\definecolor{fedor}{rgb}{0.5, 0.0, 0.5}

\definecolor{mirko}{rgb}{0.6,0.1,0.05}

\definecolor{martin}{rgb}{0,.4,1}

\definecolor{david}{rgb}{0.3,0.15,0.6}

\newcommand{\omitmaincontents}{%
  \let\savedcontentsline\contentsline
  \renewcommand{\contentsline}[4]{}%
}
\newcommand{\includeappendixcontents}{%
  \let\contentsline\savedcontentsline
}

\begin{document}

\makeatletter
\immediate\write\@auxout{\string\@writefile{toc}{\string\omitmaincontents}}
\makeatother

%-------------------------------------------------------

\title{Scaling up quantum-classical Monte Carlo with\\ symmetry-adapted randomized measurements
}
\date{\today}
%-------------------------------------------------------

\author{Francesco Nappi}
\email{francesco.nappi@iqm.tech}
\affiliation{IQM Quantum Computers, Georg-Brauchle-Ring 23-25, 80992, Munich, Germany}
\affiliation{Ludwig Maximilian University of Munich, Geschwister-Scholl-Platz 1, 80539 Munich, Germany}

\author{Mirko Arienzo}
\affiliation{Department of Physics, University of Helsinki, FI-00014 Helsinki, Finland}
\affiliation{Institute for Quantum Inspired and Quantum Optimization, Hamburg University of Technology, Germany}

\author{David C. Malaspina}
\affiliation{IQM Quantum Computers, Spaces Castellana, Paseo de la Castellana 200, oficina 909, 28046, Madrid, Spain}

\author{Matthew Kiser}
\affiliation{IQM Quantum Computers, Georg-Brauchle-Ring 23-25, 80992, Munich, Germany}

\author{Martin Kliesch}
\affiliation{Institute for Quantum Inspired and Quantum Optimization, Hamburg University of Technology, Germany}

\author{Fedor Šimkovic IV}
\affiliation{IQM Quantum Computers, Georg-Brauchle-Ring 23-25, 80992, Munich, Germany}

%-------------------------------------------------------
\begin{abstract}
Quantum computers can prepare trial states that guide classical auxiliary-field quantum Monte Carlo and thereby reduce its bias.
The trial state enters only through its overlaps with Slater determinants, which are estimated from randomized measurements.
So far, this readout has been the bottleneck: its classical post-processing becomes prohibitively expensive beyond a few tens of qubits.
Here, we show that random orbital rotations, which conserve the particle number, yield complex-valued overlaps without ancillary qubits and admit error mitigation with rigorous guarantees.
Rotating the two spin species separately further halves the number of gates and allows errors to be detected in each spin sector.
At equal statistical accuracy, these measurements reduce the classical cost by up to three orders of magnitude compared to previous approaches, with the largest gains achieved when few electrons occupy many orbitals.
On a superconducting quantum processor, we perform the largest quantum--classical Monte Carlo calculation to date in which the measurement data directly guide the walkers, computing the barrier of a Diels--Alder reaction from trial states prepared on $36$ qubits in a basis of $552$ orbitals.
These results pave the way for quantum-enhanced simulations of larger molecules.
\end{abstract}
%-------------------------------------------------------
\maketitle

 \hypersetup{
	     pdftitle = {Scaling up quantum-classical Monte Carlo with symmetry-adapted randomized measurements},
	     pdfauthor = {Francesco Nappi; Mirko Arienzo; David C. Malaspina; Matthew Kiser; Martin Kliesch; Fedor \v{S}imkovic IV},
	     pdfsubject = {Quantum-classical auxiliary-field quantum Monte Carlo with particle-number-preserving classical shadows},
	     pdfkeywords = {classical shadows; fermionic shadows; particle-number symmetry; robust shadows; error mitigation; auxiliary-field quantum Monte Carlo; QC-AFQMC; quantum chemistry; Diels-Alder reaction}
	    }
%%%=============================================

\section{Introduction}

Computing ground-state energies and other properties of quantum many-body systems is a promising application of quantum computing~\cite{Bauer20QuantumAlgorithmsFor,McArdle20QuantumComputationalChemistry}.
Despite considerable progress, the scalability of near-term approaches remains limited by the costs of variational optimization and measurement~\cite{Bittel21TrainingVariationalQuantum,Gonthier22MeasurementsRoadblock} or by the sampling requirements of subspace diagonalization~\cite{Reinholdt25CriticalLimitations}.
These limitations persist in the fault-tolerant regime, where logical circuit execution incurs additional time overhead~\cite{Yamasaki24TimeEfficientFT}.
This motivates the development of methods that use quantum resources frugally to improve the accuracy of established classical many-body solvers.

We pursue this strategy with \ac{QC-AFQMC}, which uses quantum-prepared trial wave functions to guide classical imaginary-time projection~\cite{huggins2022unbiasing}.
\Ac{AFQMC} propagates a population of stochastic walkers in imaginary time, asymptotically projecting an initial state with nonzero ground-state overlap onto the ground state.
For generic fermionic systems, however, the sign or phase problem causes the signal-to-noise ratio to deteriorate exponentially with projection time.
Practical calculations therefore employ the constrained-path or phaseless approximation, in which a trial wave function is used to constrain the stochastic propagation~\cite{Zhang03PhaseFreeAFQMC,Lee22TwentyYearsAFQMC}.
This controls the instability at the cost of a systematic bias that vanishes for an exact trial wave function, making the quality of the trial state central to the accuracy of AFQMC.

Conventional trial wave functions include single-determinant \ac{HF} states and multideterminant expansions~\cite{Mahajan22SelectedCITrial,Yoshida25QSCIAFQMC,Danilov25SQDAFQMC}, while more expressive representations based on tensor networks, neural quantum states, and correlated states accessed through stochastic sampling have recently been explored~\cite{Jiang25MPSTrialAFQMC,Xiao25StochasticTrialAFQMC,Xiao25NeuralTrialAFQMC}.
Another possibility is to incorporate quantum-prepared trial states directly~\cite{Amsler23ClassicalQuantumTrials,Kiser25ContextualSubspaceAFQMC,Rofougaran26QuantumTrials}, but this requires evaluating overlap ratios between the trial wave function and the \ac{SD} walkers throughout the stochastic propagation.

Computing these quantities through separate quantum measurements for every walker and imaginary-time step would be prohibitively expensive.
Classical-shadow techniques~\cite{huangPredictingManyProperties2020} address this challenge by collecting randomized measurements of the trial state once and reusing the resulting data to estimate overlaps with different walkers through classical post-processing~\cite{huggins2022unbiasing,Goings25MolecularProperties}.
This substantially reduces the need for repeated quantum circuit execution, making the approach attractive for both near-term and early fault-tolerant devices.
Indeed, recent resource estimates suggest that quantum-data acquisition can remain tractable even after accounting for fault-tolerant execution overhead~\cite{Nappi26AFQMCPracticability}.

Although classical shadows eliminate the need to query the quantum computer for each overlap, they leave the computational cost of extracting these overlaps from the measurement data.
Indeed, in the original Clifford-shadow implementation, this classical post-processing scaled exponentially with system size~\cite{huggins2022unbiasing}.
Matchgate shadows reduce the asymptotic cost to polynomial scaling~\cite{wanMatchgateShadowsFermionic2023}, but despite recent advances in evaluating force biases and local energies, and in optimizing classical implementations~\cite{Jiang25MPSTrialAFQMC,Zhao26IonQMatchgate,Nappi26AFQMCPracticability}, the repeated evaluation of overlaps across many walkers and imaginary-time steps can remain a substantial computational bottleneck in practice~\cite{HuangEtAl2024,KiserEtAl2023,Nappi26AFQMCPracticability,Provazza26ShadowTrainedNQS}.
Particle-number-preserving fermionic shadows~\cite{lowClassicalShadowsFermions2024} have recently been shown to offer efficient classical post-processing and mode-independent sample-complexity bounds for overlap estimation~\cite{west2026particlepreservingfermionicshadowsmodeindependent,zhao2026orbitalrotationshadowtomographyreduces}.
However, the existing construction for estimating complex overlaps requires additional ancillary modes~\cite{zhao2026orbitalrotationshadowtomographyreduces}, and the potential of these measurement ensembles for error detection and mitigation remains largely unexplored.

In this work, we develop an ancilla-free scheme for estimating complex overlaps using particle-number-preserving fermionic shadows.
For systems with separately conserved spin-up and spin-down particle numbers, we further exploit this symmetry by applying independent orbital rotations to the two spin sectors.
We complement these developments with an error-mitigation scheme based on robust shadow estimation~\cite{Chen21RobustShadowEstimation,wu2023robustfermionicshadows}, applicable to both the general particle-number-preserving and spin-separated protocols. Since the classical cost of particle-number-preserving shadow post-processing depends on the particle number as well as the system size~\cite{west2026particlepreservingfermionicshadowsmodeindependent}, we investigate the performance of both protocols at different fillings.
At equal statistical accuracy, both protocols reduce the classical cost relative to matchgate shadows~\cite{Nappi26AFQMCPracticability} by factors of $25$--$55$ at half filling and by up to three orders of magnitude at quarter filling.

We demonstrate the resulting framework in \ac{QC-AFQMC} calculations on hydrogen chains up to $\text{H}_{12}$, as well as for three geometries along the Diels--Alder reaction pathway, using \ac{HF} trial wave functions on up to $36$ qubits, with shadows measured on the $54$-qubit IQM Emerald device.
By restricting the quantum overlap estimation to an active space and treating the remaining orbitals using the \ac{VCE} approach~\cite{huggins2022unbiasing,Zhao26IonQMatchgate}, we extend these calculations to systems containing up to 552 orbitals.
Together, these advances significantly extend the practical reach of shadow-based \ac{QC-AFQMC} and establish a promising route toward applications on larger near-term and early fault-tolerant quantum devices.

The remainder of this paper is organized as follows. We first derive the complex-overlap estimators and their spin-separated and noise-mitigated extensions. We then quantify the classical cost of \ac{QC-AFQMC} with these estimators and finally demonstrate them on quantum hardware for hydrogen chains and the Diels--Alder reaction.

%%%==================================
\begin{table*}[t]
\centering
\resizebox{\textwidth}{!}{%
\begin{tabular}{lcccc}
\toprule
Shadow Protocol & Classical cost & Snapshots for & Error & Circuit overhead \\
& per snapshot and overlap & $\epsilon$ (worst-case) & mitigation & (two-qubit gates) \\
\midrule
Clifford~\cite{huggins2022unbiasing}
& $\exp(\nm)$
& $\LandauO(1/\epsilon^2)$
& robust shadows~\cite{Chen21RobustShadowEstimation}
& $\nm^2 - 1$~\cite{huggins2022unbiasing} \\
Matchgate~\cite{wanMatchgateShadowsFermionic2023}
& $\LandauO(\nm^3)$
& $\LandauO(\sqrt{\nm}\log\nm/\epsilon^2)$
& robust, postselect on parity
& $\nm(\nm - 1/2)/2^c$~\cite{Braccia2025,Jiang26MLQuantumData} \\
Spin-separated matchgate~\cite{zhao2024group,Jiang26MLQuantumData}
& $\LandauO(\nm_\uparrow^3+\nm_\downarrow^3)$
& $\LandauO\!\left(
    \sqrt{\nm_\uparrow\nm_\downarrow}\,
          \log\nm_\uparrow\,\log\nm_\downarrow/\epsilon^2
\right)$
& robust, postselect on spin parities
& $\nm(\nm/2 - 1/2)/2^c$~\cite{Jiang26MLQuantumData} \\
Particle-number-preserving$^{a}$~\cite{zhao2026orbitalrotationshadowtomographyreduces}
& $\LandauO((\nm+\np)\np^2)$
& $\LandauO(\np/\epsilon^2)$ (RMS error)
& postselect on $\np$
& $(\nm + \np)(\nm + \np - 1)$~\cite{Braccia2025} \\
% (Matchgate) ML surrogates$^{b}$~\cite{Jiang26MLQuantumData,Provazza26ShadowTrainedNQS}
% & model evaluation
% & no guarantee
% & robust~\cite{wu2023robustfermionicshadows}, postselect on parity
% & $\nm(\nm - 1/2)/2$~\cite{Jiang26MLQuantumData,Braccia2025} \\
\textbf{Particle-number-preserving (here)}
& $\LandauO(\nm\np^2)$
& $\LandauO(\np\log\np/\epsilon^2)$
& robust, postselect on $\np$
& $\nm(\nm - 1)$~\cite{Braccia2025} \\
\textbf{Spin-separated (here)}
& $\LandauO(\nm(\np_\uparrow^2+\np_\downarrow^2))$
& $\LandauO\bigl(\np_\uparrow\np_\downarrow\log\np_\uparrow\log\np_\downarrow/\epsilon^2\bigr)$
& robust, postselect on $\np_\uparrow$, $\np_\downarrow$
& $\nm(\nm - 2)/2$~\cite{Braccia2025} \\
\bottomrule
\end{tabular}%
}%resizebox
\caption{\label{tab:protocol-comparison}
Comparison of shadow protocols for estimating overlaps $\braket{\phi}{\psi}$ with Slater determinants for $\np$ particles in $\nm$ modes. 
Snapshots: second-moment bound of the single-snapshot estimator divided by $\epsilon^2$, i.e., a number of snapshots that suffices for a root-mean-square error $\epsilon$; for simplicity, we assume $\np, \np_\uparrow, \np_\downarrow \geq 2$.
Circuit overhead: two-qubit gates to implement the random unitary.
$^{a}$Called \emph{orbital-rotation shadows} in Ref.~\cite{zhao2026orbitalrotationshadowtomographyreduces}; their estimation of complex overlaps requires $\np$ ancillary modes.
% $^{b}$One-time training on overlaps estimated from the shadows; afterwards, overlaps are evaluated with the surrogate, independently of the number of snapshots.
$^{c}$ Upper bound on the expected number of two-qubit gates. }%caption 
\end{table*}

\section{Results}\label{sec:results}
%%%==================================
We first develop particle-number-preserving shadow estimators for complex overlaps, together with spin-separated and noise-robust variants, then quantify the resulting classical cost of \ac{QC-AFQMC}, and finally demonstrate the algorithm in quantum experiments with up to $36$ qubits.  
\subsection{Efficient estimation of overlaps}
\label{sec:slater-overlaps-shadows}
In \ac{AFQMC}, both the auxiliary-field propagation and the walker weight updates depend on overlaps between the walker states and the trial wave function.
The force bias used for importance sampling and the mixed estimator of the energy can also be expressed in terms of these overlaps and their ratios.
Efficient evaluation of complex overlap ratios is therefore central to \ac{AFQMC} and poses a particular challenge in \ac{QC-AFQMC}, where the trial wave function is prepared on a quantum computer.

A convenient approach to tackle this problem
is offered by shadow estimation \cite{huangPredictingManyProperties2020}.
To estimate complex overlaps, it is often not necessary to reconstruct all overlaps or even a complete classical description of the (unknown) input state $\rho$. 
Instead, it may suffice to store a \emph{classical shadow} $\hat \rho$ of $\rho$ obtained by performing randomized measurements that are independent of the target overlaps.

A suitable choice of randomization ensures that $\hat \rho$ mimics the behaviour of $\rho$ for the task at hand \cite{Elben_2022}.
Previous applications to \ac{QC-AFQMC} are based on Clifford shadows \cite{huggins2022unbiasing} or matchgate shadows \cite{wanMatchgateShadowsFermionic2023,Zhao21FermionicPartialTomography,Heyraud25UnifiedMatchgateShadows,Nappi26AFQMCPracticability}.
However, \ac{AFQMC} requires estimating overlaps with Slater determinants, so it is more natural to restrict the randomized measurements within a fixed particle-number subspace.
Here, we take this approach and adopt fermionic shadow estimation with particle-number conservation, which has already been applied to the estimation of reduced density matrices \cite{lowClassicalShadowsFermions2024} and, more recently, to the estimation of fidelities of arbitrary Slater determinants
\cite{west2026particlepreservingfermionicshadowsmodeindependent}.
Most recently, \citet{zhao2026orbitalrotationshadowtomographyreduces} proposed an efficient algorithm also based on particle-number-preserving fermionic shadows \cite{lowClassicalShadowsFermions2024} to estimate complex overlaps with Slater determinants in the context of \ac{AFQMC} \cite{KiserEtAl2023}.
However, their construction requires additional ancillary qubits, as many as there are particles in the system. 
Here, we follow a different approach:
We extend the results of \citet{west2026particlepreservingfermionicshadowsmodeindependent}, and propose estimators for complex overlaps without an ancilla overhead.

To state the technical problem, let $\focksec{\nm}{\np}$ be the Hilbert space of $\np$ particles distributed over $\nm$ modes and let $\ket{\psi} \in \focksec{\nm}{\np}$ be an (unknown) input state with fixed total number of particles.
We extend the strategy described in Ref.~\cite{wanMatchgateShadowsFermionic2023} 
to the particle-number-preserving setting.
For a given Slater determinant $\ket{\phi} \in \focksec{\nm}{\np}$, we estimate $\braket{\phi}{\psi}$ as follows: 
To obtain the phase, we use a known \emph{reference state} $\ket{R}$ which we assume can be prepared accurately, and prepare the input state $\ket{\Psi} \coloneqq \frac{\ket{R} + \ket{\psi}}{\sqrt 2}$.
Then, we use classical shadows to estimate $\Tr[ \ketbra{R}{\phi} \ketbra{\Psi}{\Psi}]$.
The protocol can be split in two stages: 
In the first stage (the quantum experiment), we prepare $\ket{\Psi}$ and apply a Haar-random particle-number-preserving passive Gaussian unitary given by $g \in \U(\nm)$ to it.
Then, we perform a Fock basis measurement which, under the Jordan-Wigner transform, corresponds to a computational basis measurement.
The outcome of this primitive is the pair $(g, Z)$, called the \emph{classical snapshot} of $\ket{\Psi}$, where $Z \in \{0, 1\}^\nm$ denotes the measurement outcome. 
We repeat this primitive $\numsamples$ times.
Next, in the classical post-processing stage, we evaluate a scalar function 
\begin{equation}
	\label{eq:estimator-spinless-informal}
	E_{\phi, R}(g, Z)
	\coloneqq
	\Tr[ \ketbra{R}{\phi} \hat \rho(g, Z, \ket{\Psi}) ] \,,
\end{equation}
where $\hat \rho$ denotes the \emph{classical shadow} of $\ketbra{\Psi}{\Psi}$, that only depends on the classical snapshots.
Note that $E_{\phi, R}(g, Z)$ depends on $\ket{\Psi}$ via the distribution of $(g, Z)$. Given $\numsamples$ snapshots, we take the empirical average $\hat E_{\phi, R} \coloneqq \frac{1}{\numsamples} \sum_{i = 1}^\numsamples E_{\phi, R}(g_i, Z_i)$, which is an unbiased estimator for $\Tr[ \ketbra{R}{\phi} \ketbra{\Psi}{\Psi}]$, and is both time- and sample-efficient:
\begin{theorem}[Slater determinants overlaps -- informal]
	\label{thm:shadow-estimator-spinless-informal}
	The single-shot estimator $E_{\phi, R}(g, Z)$ can be computed in time $\LandauO(\nm \np^2)$.
	Moreover, for $\epsilon, \delta > 0$, the $\numsamples$-shot estimator $\hat E_{\phi, R}$ is $\epsilon$-accurate with probability at least $1-\delta$ 
	provided that $\numsamples \geq (\np + 1) (1 + \log(\np + 1)) / (\epsilon^2 \delta)$.
\end{theorem}
Note this procedure is enough to estimate complex overlaps, as we obtain the estimate $\braket{\phi}{\psi} = 2\hat E_{\phi, R}-\braket{\phi}{R}$ when $\braket{R}{\psi}=0$, as is the case for \ac{HF} trial states. For a general trial state, $\braket{R}{\psi}$ has to be determined as well. Further details of this procedure are discussed in \cref{sec:shadows}. We compare our results with existing literature in~\cref{tab:protocol-comparison}. In particular, note that, while \citet{zhao2026orbitalrotationshadowtomographyreduces} obtained a tighter bound in the sampling complexity for fixed failure probability $\delta$ (in RMSE),  this comes at the price of a linear overhead in $\np$, the number of ancilla qubits. This is reflected in an increased circuit depth and gate counts.

\begin{figure*}[th!]
    \centering
    \includegraphics[width=0.9\linewidth]{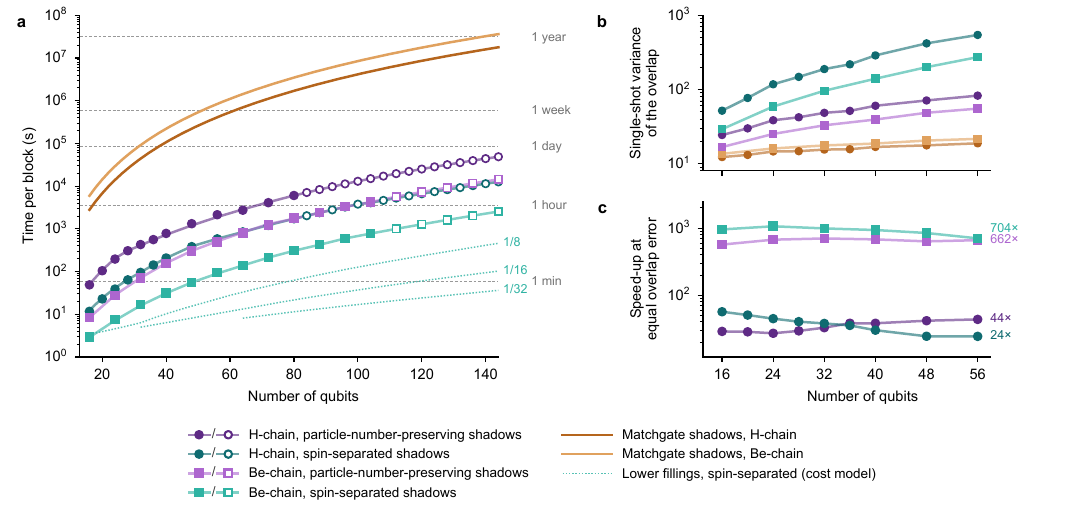}
    \caption{
    \justifying
    \textbf{Classical cost of \ac{QC-AFQMC} with particle-number-preserving and spin-separated shadows compared with matchgate shadows.}
    (a) Wall time of one \ac{AFQMC} block (ten time steps and one local-energy evaluation) of a walker on one CPU core with $10^5$ snapshots, against the number of modes (qubits) $\nm$, for particle-number-preserving (purple) and spin-separated shadows (teal) applied to half-filled hydrogen (circles) and quarter-filled beryllium chains (squares).
    Filled symbols: measured; open symbols: cost model.
    Orange: matchgate shadows, extrapolated from the measurement of Ref.~\cite{Nappi26AFQMCPracticability} at $40$ qubits, for the H (dark) and Be chains (light).
    Dotted: spin-separated shadows at fillings of $1/8$, $1/16$ and $1/32$ (cost model).
    (b) Single-shot variance $\sigma^2$ of the overlap estimate for the three protocols, averaged over $20$ equilibrated walkers, from noiseless simulations.
    (c) Speed-up over matchgate shadows at equal statistical error of the overlap, i.e., the speed-up at an equal number of snapshots from (a) multiplied by $\sigma^2_\mathrm{MG}/\sigma^2$ from (b); annotated values at $56$ qubits.
    The cost model and matchgate reference are found in \cref{sec:methods-runtime}.
    }
    \label{fig:time_scaling}
\end{figure*}

Next, we extend our finding to particles with spins.
In this case, for $\nso=\nm/2$ spatial orbitals, we consider independent spin sectors with fixed particle numbers $\np_\uparrow$ and $\np_\downarrow$. 
The randomized measurements induced by the ensemble of spin-separated particle-number-preserving fermionic unitaries are given by the group $\U(\nso) \times \U(\nso)$.
Correspondingly, each measurement shot yields classical snapshots of the form $((g_\uparrow, Z_\uparrow), (g_\downarrow, Z_\downarrow))$, where $g_\uparrow, g_\downarrow \in \U(\nso)$ are Haar random.
For product target and reference states $\ket{\psi}$ and $\ket{R}$, \cref{thm:shadow-estimator-spinless-informal} holds for each spin sector, separately, see~\cref{sec:shadows-spin-separated}.
While this comes at the price of a higher variance, spin-separated shadows yield a cheaper post-processing stage and a reduced circuit overhead, cf.~\cref{tab:protocol-comparison}.

In practice, randomized measurements are susceptible to noise that will, in general, reduce the accuracy of shadow estimation \cite{Brieger23StabilityOfClassical}. 
For this reason, we introduce an error mitigation scheme
 based on the robust classical shadows framework developed for the Clifford and matchgate ensembles \cite{Chen21RobustShadowEstimation,wu2023robustfermionicshadows,Koh22ClassicalShadowsWithNoise,Onorati24NoiseMitigated,Brieger23StabilityOfClassical}.
Under the \ac{GTM} assumptions, we devise a two-stage procedure to mitigate the noise affecting particle-number-preserving shadows:
First, in the \emph{calibration stage}, we assess the quality of the implementation of the randomized measurements by performing shadow estimation on a trusted input state, here taken to be the reference state $\ket{R}$ as before.
In this stage, we estimate noise parameters $\{f_k\}_{k=0}^\np$ using $\ncal$ classical snapshots.
Next, we perform a shadow estimation experiment with the correct input state, and decouple the information about the noise from the classical snapshots to construct a robust version $E_{\phi, R}^\mathrm{rob}$ of the estimator $E_{\phi, R}$.
Denoting with $\numsamples$ the number of classical snapshots in this stage, and with $\beta > 0$ an overall parameter that accounts for the effect of noise, we have the following result. 
\begin{theorem}[Robust sampling complexity -- informal]
	\label{thm:robust-sampling-informal}
	Under \ac{GTM} noise and for $\epsilon, \delta > 0$,
	$\hat E_{\phi, R}^\mathrm{rob}$ is $\epsilon$-accurate with probability at least $1 - \delta$ provided that
	\begin{equation*}
		\begin{aligned}
			\ncal
			\geq
			C \frac{\np^2 \log(\np + 1)}{\epsilon^2 \delta \beta^2} \,,\,
			\numsamples
			\geq
			C \frac{\np^{3/2} \log(\np + 1)}{\epsilon^2 \delta \beta^2} \, , 
		\end{aligned}
	\end{equation*}
	where $C > 0$ is an absolute constant.
\end{theorem}
Note that, if the noise factorizes over the spin sectors, the latter results can be readily applied to the case of spin-separated shadows.
For more information about this procedure, see~\cref{sec:shadows-robust}.

\subsection{Improved classical cost of QC-AFQMC}\label{sec:classical_cost}

The classical post-processing of shadows has so far been the main bottleneck of \ac{QC-AFQMC}~\cite{HuangEtAl2024,Nappi26AFQMCPracticability}.
In every time step, each walker requires overlaps, force biases and, periodically, local energies (\cref{sec:qc-afqmc}), each of which is an average over all stored snapshots, so that the classical cost per time step is the cost per snapshot multiplied by the number of snapshots and the number of walkers.
With matchgate shadows, every snapshot requires Pfaffians of $2\nm \times 2\nm$ matrices for $\nm$ qubits, and even with the improvements of Ref.~\cite{Nappi26AFQMCPracticability}, a single time step of a single walker at $40$ qubits takes $737$\,s on ten CPU cores.
Our estimators instead involve $\np \times \np$ matrices (\cref{tab:protocol-comparison}), which are four times smaller at half filling and eight times smaller at quarter filling, while spin-separated shadows halve their size once more.
Since a lower cost per snapshot pays off only if it is not offset by a larger number of snapshots due to an increased variance, we compare the protocols both at an equal number of snapshots and at an equal statistical accuracy. Our findings are summarized in \cref{fig:time_scaling}.

We consider two families of systems that cover the same range of qubit counts but differ in their filling: half-filled hydrogen chains  and quarter-filled beryllium chains. More specifically, we use linear hydrogen chains H$_{\nm/2}$ with active spaces of $\nm/2$ electrons in $\nm$ spin-orbitals  and linear beryllium chains Be$_{\nm/8}$ with active spaces of $\nm/4$ valence electrons in $\nm$ spin-orbitals and inactive 1s orbitals, both built from DMRG-CASSCF orbitals in the cc-pVDZ basis. 
The number of Cholesky vectors grows linearly with the number of modes $\nm$, as $N_\gamma \approx 1.44\,\nm$ (H) and $N_\gamma \approx 2.90\,\nm$ (Be), see \cref{sec:methods-runtime}.
We consider $10^4$ random unitaries with $10$ shots each, i.e., $10^5$ snapshots per walker, and compare the protocols by the wall time of one block of a walker on one CPU core, which does not depend on how many walkers and blocks a given calculation requires. We measure the wall time of complete \ac{AFQMC} blocks, including propagation, local energy and synchronization between walkers, for systems of up to $80$ (H$_{40}$) and $104$ qubits (Be$_{13}$). A cost model built from the operation counts of our estimators describes these timings to within a few percent, and we use it to extrapolate to $144$ qubits.

At an equal number of snapshots, the gain is substantial already at moderate system sizes (\cref{fig:time_scaling}(a)): for $40$ qubits, a time step with particle-number-preserving shadows is $140$ (H$_{20}$) and $1\,400$ times (Be$_{5}$) faster than with matchgate shadows, and spin-separated shadows gain an additional factor of $4$ to $5$.
The gain grows with the system size, since the cost of the propagation is set almost entirely by the number of electrons: although the cost per snapshot scales as $\LandauO(\nm\np^2)$, the parts that depend only on the number of electrons dominate in practice (\cref{sec:methods-runtime}).
The cost of the local energy, in contrast, grows with the number of Cholesky vectors; it accounts for about half of the cost of a block for the largest measured systems and dominates for even larger ones.
With spin-separated shadows, a block thus takes less than an hour for the Be chains up to $144$ qubits and for the H chains up to $96$ qubits, whereas with matchgate shadows, it exceeds a day beyond $32$ (Be) and $38$ qubits (H).

\begin{figure*}
	\centering
	\includegraphics[width=.99\linewidth]{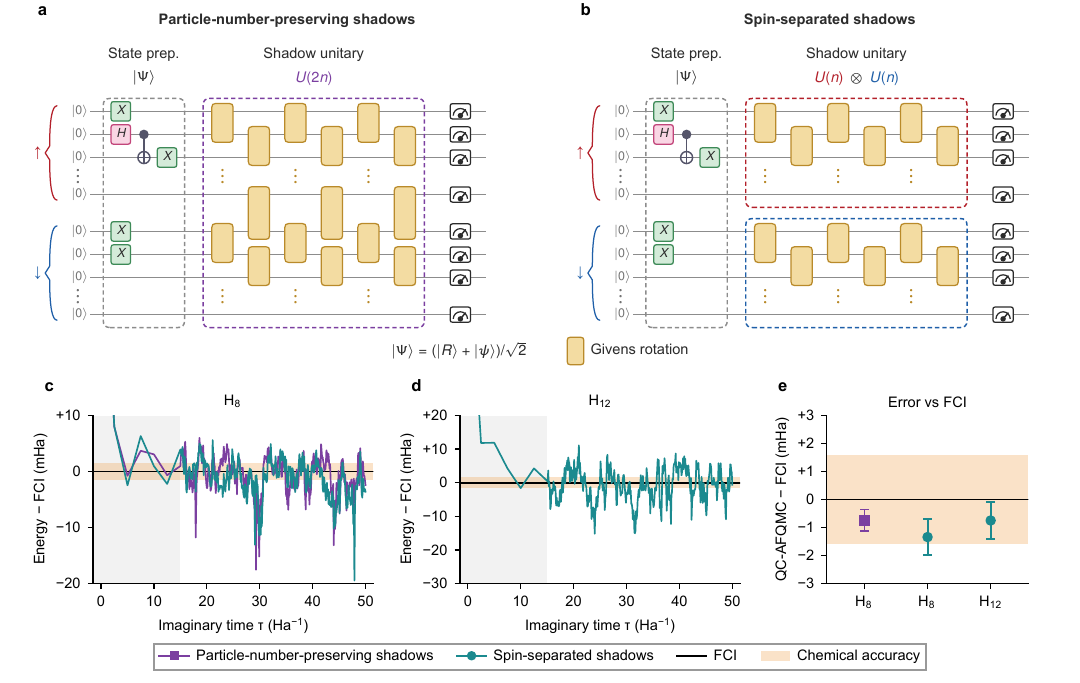}
	\caption{
	\justifying
	\textbf{\ac{QC-AFQMC} of hydrogen chains with particle-number-preserving and spin-separated shadows.}
    (a,b) Circuits for $\nso$ spatial orbitals ($\nm=2\nso$ qubits): preparation of $\ket{\Psi} = (\ket{R} + \ket{\psi})/\sqrt{2}$ for the \ac{HF} trial state $\ket{\psi}$ and a single excitation $\ket{R}$ of it, followed by a random brickwork of nearest-neighbor Givens rotations from $\U(\nm)$ (a) or $\U(\nso) \times \U(\nso)$ (b).
	(c,d) Energy relative to \ac{FCI} against imaginary time for H$_8$ (16 qubits, both protocols) and H$_{12}$ (24 qubits, spin-separated shadows) with shadows measured on IQM Emerald; grey: equilibration; orange band: chemical accuracy ($\pm 1.6$\,mHa).
	(e) Averages over the sampling phase with one standard error.
	}
	\label{fig:hchain}
\end{figure*}

A lower cost per snapshot, however, translates into a lower cost per calculation only if it is not offset by an increase in the number of snapshots required for a given accuracy. This number is set by the variance of the single-shot overlap estimate, which we determined from noiseless shadows with one snapshot per random unitary for $20$ walkers drawn from equilibrated classical \ac{AFQMC} populations of both chains up to $56$ qubits, limited by the steep cost of evaluating the matchgate shadows overlap estimates
(\cref{fig:time_scaling}(b)).

For matchgate shadows, the variance grows only slowly with the system size, from $12$ to $19$ (H) and from $14$ to $22$ (Be) between $16$ and $56$ qubits; while its worst-case bound depends only on the number of modes, the measured value depends on the states, which explains the small difference between the H and Be chains.
For particle-number-preserving shadows, the variance grows linearly with the number of electrons, as about $3\np$ (H) and $4\np$ (Be), well below the bound of \cref{thm:shadow-estimator-spinless-informal}. For spin-separated shadows, it grows approximately in proportion to the product $\np_\uparrow \np_\downarrow$, since their estimator is a product of two independent single-sector estimators whose second moments multiply.
Dividing the speed-up at an equal number of snapshots by the ratio of the variances yields the speed-up at an equal statistical error (\cref{fig:time_scaling}(c)).
Since the larger variance of our estimators grows at a similar pace as their advantage per snapshot, this speed-up depends only weakly on the system size in this range: between $16$ and $56$ qubits, it amounts to $27$--$44$ (particle-number-preserving) and $24$--$57$ (spin-separated) at half filling, and to $570$--$700$ and $700$--$1\,070$ at quarter filling.

The two protocols trade places along the H chains: the advantage per snapshot of spin-separated over particle-number-preserving shadows stays at about a factor four, whereas the ratio of their variances grows with the number of electrons, so that particle-number-preserving shadows become faster at equal accuracy between $32$ and $36$ qubits; for the Be chains, with half as many electrons, this crossover is approached at $56$ qubits.

The filling is therefore the decisive parameter: at equal accuracy, the quarter-filled chains gain about $20$ times more than the half-filled ones, both because their matrices are smaller and because the variance of our estimators grows with the number of electrons rather than with the number of modes.
This trend continues to lower fillings.
At $144$ qubits, the cost model gives block times of $460$, $102$ and $36$\,s for spin-separated shadows at fillings of $1/8$, $1/16$ and $1/32$ (dotted lines in \cref{fig:time_scaling}(a)), at which point fixed overheads of the time step dominate, while the variance, and hence the number of snapshots required, decreases further with the number of electrons.
Asymptotically, the local energy dominates the scaling for both protocols, with costs of $\LandauO(N_\gamma \nm \np^2)$ and $\LandauO(N_\gamma \nm^3)$ per snapshot for $N_\gamma \propto \nm$ Cholesky vectors, so that the advantage per snapshot grows as $(\nm/\np)^2$.
At fixed filling, this advantage therefore saturates, whereas the variance ratio keeps growing with $\np$. This makes particle-number-preserving shadows particularly well suited for systems with few correlated electrons in many orbitals, such as molecules described within large basis sets.

\subsection{Experimental results}\label{sec:exp_results}
We proceed to demonstrating both protocols within \ac{QC-AFQMC} calculations and using shadows measured on IQM Emerald, a $54$-qubit superconducting quantum computer.
We first benchmark the complete pipeline on hydrogen chains against exact energies, then analyze how hardware noise affects the shadow estimators, and finally apply spin-separated shadows to a chemical reaction on $36$ qubits.
Throughout, we use the \ac{HF} state as the trial state and a single excitation of it as the reference state.
While classically simulable, this choice allows the energy of the same walkers to be computed exactly, which isolates the error introduced by the shadows.

The circuits of both protocols are shown in \cref{fig:hchain}(a,b).
After the preparation of $(\ket{R} + \ket{\psi})/\sqrt{2}$, which for the \ac{HF} trial state requires only $X$ gates, a Hadamard and a CNOT gate, a random brickwork of nearest-neighbor Givens rotations implements an element of $\U(\nm)$ on all qubits for particle-number-preserving shadows, or of $\U(\nso) \times \U(\nso)$ on the two spin registers separately for spin-separated shadows. 
The latter shadow unitaries require roughly half as many two-qubit gates and no entangling gates between the two spin registers. Since both ensembles conserve the number of electrons, in total or in each spin sector, measured bitstrings with the wrong electron numbers reveal errors and are discarded. This provides an error-detection mechanism at no additional cost and complements the use of symmetries for noise mitigation in fermionic shadows~\cite{zhao2024group}.
Hardware noise also reduces the weight of the reference state in the prepared superposition state, which we correct for from estimates obtained from the same snapshots (see \cref{sec:population} for details).

We first benchmark the algorithm on linear H$_8$ and H$_{12}$ chains with $16$ and $24$ qubits, $2.5 \times 10^5$ and $4.7 \times 10^5$ snapshots per walker, and $700$ and $800$ walkers, respectively.
Starting from the \ac{HF} state, $54$ and $76$\,mHa above the \ac{FCI} energy, all calculations converge within the equilibration phase and subsequently fluctuate around the exact energy, with fluctuations of a few mHa that are comparable for both protocols (\cref{fig:hchain}(c,d)).
For H$_8$, the averages deviate from \ac{FCI} by $-0.7 \pm 0.4$ and $-1.3 \pm 0.6$\,mHa with particle-number-preserving and spin-separated shadows, respectively, i.e., by $1.4$ and $2.5\%$ of the correlation energy, and they agree with the exact energies of the same walkers within $1.3$\,mHa (\cref{fig:hchain}(e)).
For H$_{12}$, we obtain a deviation of $-0.7 \pm 0.7$\,mHa, also within chemical accuracy.

\begin{figure*}
	\centering
	\includegraphics[width=0.99\linewidth]{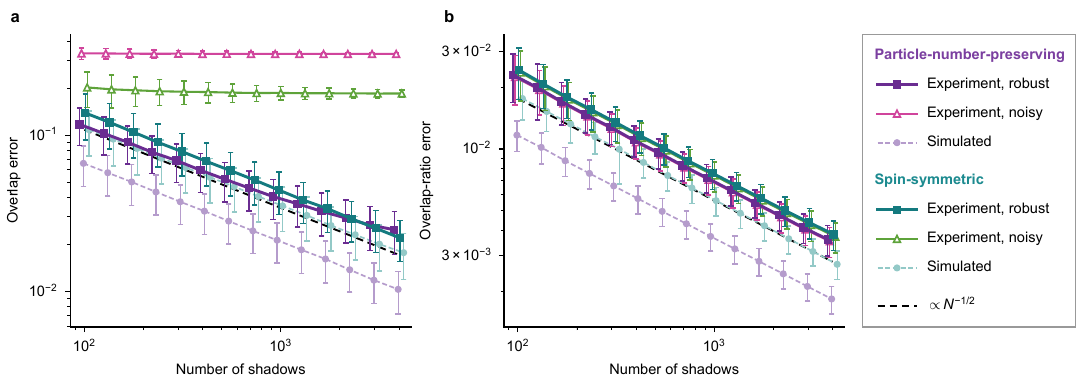}
	\caption[Noise resilience of overlap ratios]{%
	\justifying
	\textbf{Noise resilience of overlap ratios.}
	Mean absolute error of (a) single overlaps and (b) ratios of the overlaps of the same walkers one time step apart against the number of shadows $N$ (random unitaries with $50$ shots each) for H$_8$ ($16$ qubits), with particle-number-preserving and spin-separated shadows measured on IQM Emerald without (noisy) and with (robust) error mitigation, and from noiseless simulations. Error bars: standard deviation over random subsets of $N$ unitaries. Dashed line: $N^{-1/2}$ scaling.%
	}
	\label{fig:16qb_scaling}
\end{figure*}

In order to understand the influence of hardware noise on our results, we plot in \cref{fig:16qb_scaling} the error of single overlaps and of overlap ratios as a function of the number of shadows for H$_8$ in a CASSCF(8e,8o) active space, evaluated for $20$ walkers taken from a classical \ac{AFQMC} calculation and the same walkers one time step later, and averaged over random subsets drawn from $20\,000$ measured and $50\,000$ simulated unitaries.
Without mitigation, the error of single overlaps saturates at $0.33$ (particle-number-preserving) and $0.19$ (spin-separated), independently of the number of shadows, with the deeper circuits of particle-number-preserving shadows accumulating more noise.
Our robust shadows (\cref{sec:shadows-robust}), calibrated with $20\,000$ unitaries, remove this bias and restore the $N^{-1/2}$ scaling of the error with the number of shadows $N$, reaching $0.025$ and $0.022$ for the two respective protocols at $N = 4000$, compared to $0.010$ and $0.018$ in the noiseless simulation.
For overlap ratios, in contrast, the noise largely cancels: unmitigated and robust estimates coincide and follow the $N^{-1/2}$ scaling, within a factor of two of the noiseless simulation.
This behavior is consistent with \cref{eq:population-coherence}: as long as noise mainly reduces the coherence between $\ket{R}$ and $\ket{\psi}$, it rescales all overlaps by a common factor that cancels in their ratios, while the population of $\ket{R}$ is estimated directly.
Since the force bias and the local energy are likewise normalized by the overlap, \ac{QC-AFQMC} depends only on such ratios, in line with previous observations for matchgate shadows~\cite{HuangEtAl2024}.
We therefore use unmitigated shadows in all \ac{QC-AFQMC} calculations, which avoids the calibration measurements of robust shadows, whose number grows faster with the number of electrons than that of the estimation itself (\cref{sec:shadows-robust}).

\Cref{fig:16qb_scaling} also quantifies the trade-off between the two ensembles.
In the noiseless simulations, the errors of spin-separated shadows are larger by factors of $1.65$ for overlaps and $1.5$ for overlap ratios, consistent with the product structure of their estimator and far below the ratio of the worst-case bounds.
On hardware, however, the overlap ratios of both ensembles agree within $10\%$, as the shallower spin-separated circuits accumulate less noise and compensate for their larger variance.
Together with their lower classical cost and the absence of gates between the spin registers, this makes spin-separated shadows the protocol of choice on current hardware, and we use them for the remainder of this work.
Since their variance penalty grows with the number of electrons (\cref{fig:time_scaling}(b)), particle-number-preserving shadows become preferable for large systems close to half-filling once circuit noise no longer dominates.

\begin{figure*}
	\centering
	\includegraphics[width=.99\linewidth]{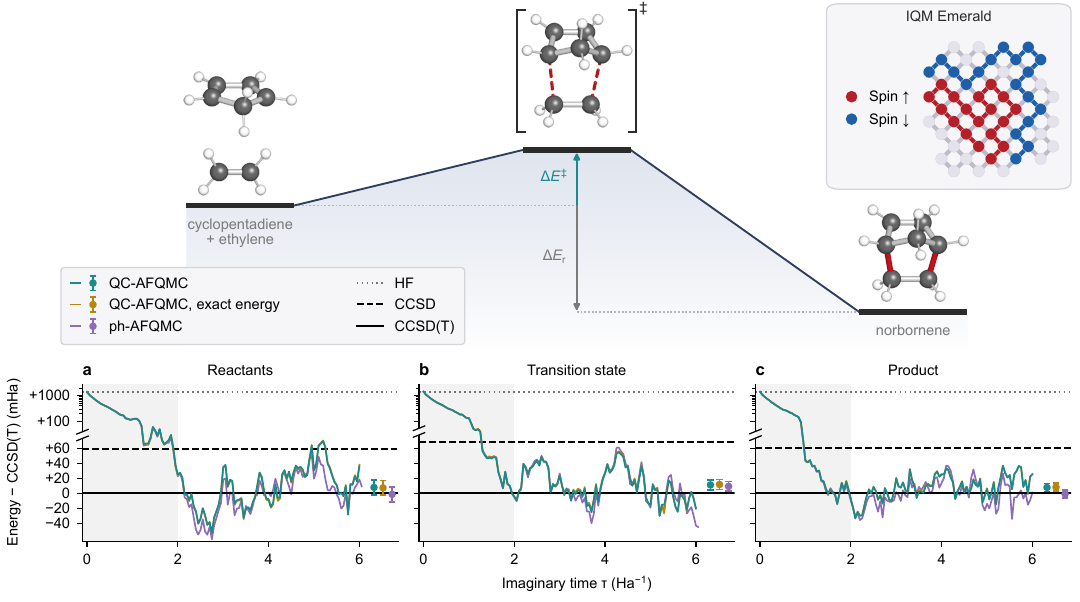}
	\caption{
	\justifying
	\textbf{\ac{QC-AFQMC} of the Diels--Alder reaction on $36$ qubits.}
	Top: schematic energy profile of the cycloaddition of cyclopentadiene and ethylene to norbornene via a concerted \ac{TS}, with the reaction barrier $\Delta E^\ddagger$ and the reaction energy $\Delta E_\mathrm{r}$; inset: the $36$ qubits of IQM Emerald used, one chain of $18$ qubits per spin sector.
	(a--c) Energy relative to all-electron CCSD(T)/aug-cc-pVTZ against imaginary time for the reactants, the \ac{TS} and the product: \ac{QC-AFQMC} with spin-separated shadows (teal), the energy of the same walkers computed exactly (gold) and classical \ac{ph-AFQMC} with the same seed (purple), together with \ac{HF} (dotted) and CCSD (dashed); grey: equilibration phase. Points: averages over $\tau > 2$\,Ha$^{-1}$ with one standard error of \ac{QC-AFQMC} (teal), classical \ac{ph-AFQMC} with the same seed (purple). The energy axis is logarithmic above the break. Geometries and further details in \cref{app:da-reaction}.
	}
	\label{fig:diels_alder}
\end{figure*}

Finally, we apply spin-separated shadows to the Diels--Alder cycloaddition of cyclopentadiene and ethylene to norbornene, a prototypical pericyclic reaction.
In its concerted transition state (\ac{TS}), the $\pi$ systems of the diene and the dienophile rearrange into the two forming $\sigma$ bonds, so that the barrier requires a balanced description of static and dynamic correlation and is a nontrivial benchmark for electronic-structure methods.
We treat an (18e,18o) active space of RHF orbitals on $36$ qubits of the quantum computer, as shown in \cref{fig:diels_alder}; since the \ac{HF} state has the same occupation pattern in the orbital basis of each geometry, the same $10^6$ of the $2.6 \times 10^6$ post-selected snapshots from $30\,000$ random unitaries serve all three structures. We include the remaining orbitals of the aug-cc-pVTZ basis, $552$ orbitals in total, through the \ac{VCE}~\cite{huggins2022unbiasing,Zhao26IonQMatchgate}, so that the walkers are propagated in the full orbital space and recover the dynamic correlation outside the active space. CCSD(T) reference energies were computed from the same RHF/aug-cc-pVTZ orbitals, correlating all 52 electrons (26 occupied and 526 virtual orbitals, no frozen core), so the total energies can be compared directly. With $400$ walkers propagated to $\tau = 6$\,Ha$^{-1}$ in steps of $\Delta\tau = 0.005$\,Ha$^{-1}$, the calculation for each structure took between $9$ and $12$ hours on $2\,400$ CPU cores.

As shown in \cref{fig:diels_alder}(a--c), \ac{QC-AFQMC} converges from the \ac{HF} energy, about $1.4$\,Ha above CCSD(T), to the CCSD(T) energy within $\tau \approx 2$\,Ha$^{-1}$ and closely follows the exact energy of the same walkers throughout the propagation.
The averaged energies of the reactants, the \ac{TS} and the product deviate from CCSD(T) by $+7.7$, $+11.1$ and $+7.7$\,mHa, lie well below the CCSD error in all three cases and agree with classical \ac{ph-AFQMC} within their statistical uncertainties.
Shadow estimation shifts these energies by only $+0.5$, $-0.6$ and $-0.5$\,mHa relative to the exact energies of the same walkers (\cref{tab:da-energies}), far less than their statistical uncertainty.

For the energy differences, electron correlations are decisive: at the \ac{HF} level, the barrier amounts to $70.8$\,mHa, and correlations lower it to $32.7$\,mHa for CCSD and $23.5$\,mHa for CCSD(T).
\ac{QC-AFQMC} yields a barrier of $27 \pm 12$\,mHa and a reaction energy of $-53 \pm 11$\,mHa, both consistent within their statistical uncertainty with CCSD(T), $23.5$ and $-53.3$\,mHa.
Evaluating the local energies exactly on the same walkers gives $28\pm12$ and $-52\pm11$~mHa, respectively. The differences of approximately $1$~mHa indicate that the contribution of shadow estimation to the evaluation of the local energy is small compared with the statistical uncertainty of the Monte Carlo calculation (\cref{app:da-energies}). The obtained QC-AFQMC barrier of 27~mHa ($\approx 17$~kcal\,mol$^{-1}$), is consistent with previous CCSD(T)/aug-cc-pVTZ calculations for this reaction~\cite{Liepuoniute} and also with the experimental gas-phase activation energies of 19.9--23.7~kcal\,mol$^{-1}$~\cite{WalshandWells}, keeping in mind that our values are electronic energies without zero-point corrections.

\section{Discussion}\label{sec:discussion}
We have presented two protocols for estimating overlaps between a quantum trial state and Slater determinants, which are central to \ac{QC-AFQMC}.
Because their worst-case variance scales with the number of particles, whereas that of matchgate shadows scales with the number of modes, these protocols are particularly promising for systems at low filling.
While the worst-case bounds break even around $\np \approx \sqrt{\nm}$, we have shown that our protocols remain highly beneficial well beyond that point.
At equal statistical accuracy, they reduce the classical cost of \ac{QC-AFQMC} compared to matchgate shadows by factors of $25$ to $55$ at half filling and by up to three orders of magnitude at quarter filling for systems of $16$ to $56$ qubits.
This gain stems from the reduced matrix sizes, by a factor of $2\nm/\np$ for particle-number-preserving shadows and by another factor of two for spin-separated shadows, as well as from the favorable prefactors of evaluating determinants rather than Pfaffians, which are required for matchgate shadows.
Additionally, we have developed a robust shadow protocol for gate-independent noise.
Relaxing this assumption may bias the estimators~\cite{Brieger23StabilityOfClassical}, and a stability analysis for particle-number-preserving shadows, beyond the robust-shadow framework, is left to future work.

For spin-separated shadows, there is also a circuit-level benefit, as the shadow unitary requires only half as many gates as for the other two protocols.
Together with error detection through post-selection in each spin sector, this is especially useful on noisy quantum hardware, where it enabled us to perform \ac{QC-AFQMC} calculations of a Diels--Alder reaction with trial states prepared on $36$ qubits in a basis of $552$ orbitals. To our knowledge, this is the largest quantum--classical Monte Carlo calculation to date in which measurement data from a quantum device directly guide the walkers.

Potentially reducing the two-qubit gate count of the shadow unitaries, which we implement as generic networks of Givens rotations, would free up \emph{circuit budget} for more expressive trial states, including ones beyond efficient classical simulation.
Which states are best suited as trial states for \ac{AFQMC} is an active research question for both the classical and the quantum communities~\cite{benchmarking_quantum_trials,afqmc_iron_sulfur,Oh26FreeFermionicDynamics}.

This work does not address the exponential decrease of the overlaps between trial states and Slater determinants with the system size~\cite{MazzolaCarleo2022, LeeEtAl2022Response}. As these overlaps decrease, the number of snapshots required to achieve a fixed relative precision may grow exponentially with the system size and become prohibitive for industrially relevant systems. Nevertheless, the reduced classical cost per snapshot may allow substantially larger datasets to be processed within a given computational budget.

Two recent preprints~\cite{Jiang26MLQuantumData,Provazza26ShadowTrainedNQS}, which appeared in the final stages of this work, approach the aforementioned issue differently.
Concretely, they only use the shadows to train a classical surrogate, such as a neural quantum state or a non-orthogonal ensemble of Slater determinants. 
These surrogates then supply the overlaps during the \ac{AFQMC} propagation. This has, in particular, enabled calculations based on quantum data for up to $40$ qubits~\cite{Jiang26MLQuantumData}. 
In our results, in contrast, the measurement data guide the walkers directly, with estimators whose accuracy is controlled by the number of snapshots. The surrogate approach relinquishes this control, relying instead on the expressivity of the surrogate and the quality of its training. How its training data requirements and accuracy scale with system size and trial state complexity, and how its performance compares with that of classically trained states of the same expressivity, remain open questions.
Since the training data itself corresponds to overlaps estimated from shadows, all improvements of the shadow protocols introduced in this work carry over directly to the training of such surrogates.

\section{Methods}\label{sec:methods}

\subsection{QC-AFQMC}\label{sec:qc-afqmc}
In this section we proceed by first introducing classical \ac{AFQMC} and identify which critical parts of the algorithm rely on the computation of overlaps between a trial state and Monte Carlo walkers. The main difference of \ac{QC-AFQMC} to \ac{AFQMC} is that instead of having continuous access to a classical trial state, a quantum trial wavefunction is first prepared on a quantum device and sampled through a classical shadow protocol. The saved samples are then used to compute overlaps as part of a classical post-processing step occurring within the Monte Carlo calculation. Hence, while the quantum resources are determined by the variance of the respective shadow protocol and the required precision of overlap calculations, the classical runtime also depends on the speed of a single shadow snapshot evaluation and the number of total overlap evaluations, which is also by far the most costly part of the classical Monte Carlo calculation within QC-AFQMC.

\subsubsection{Phaseless Auxiliary-field Quantum Monte Carlo}
AFQMC is a projective Quantum Monte Carlo algorithm \cite{Zhang03PhaseFreeAFQMC,Motta_2018}, where an initial wave function $\ket{\Psi_{0}}$, represented by a population of MC walkers, is stochastically propagated in imaginary time. If $\ket{\Psi_{0}}$ has a non-zero overlap with the ground state wave function $\ket{\Psi}_{\text{GS}}$, after a sufficient evolution $\ket{\Psi}_{\text{GS}}$ is reached:
\begin{equation}
	\label{eq:afqmc}
\begin{aligned}
    \ket{\Psi}_{\text{GS}}& \propto \lim _{\tau \rightarrow \infty} \exp (-\tau H)\ket{\Psi_{0}}\\
    &=\lim _{k\rightarrow \infty}\left(\exp 
 (-\Delta \tau H)\right)^k\ket{\Psi_{0}}.
\end{aligned}
\end{equation}

Given a general second-quantized Hamiltonian of the form:
\begin{equation}
\begin{split}
    H&=H_0+H_1+H_2 \\
    &=H_0 + \sum_{pq}h_{pq}a^{\dagger}_p a_q +
	\frac{1}{2}\sum_{pqrs}g_{pqrs}a^{\dagger}_p a^{\dagger}_r a_s a_q.
\end{split}
\end{equation}
We can reorder the Hamiltonian and write it as:
\begin{equation}
\begin{split}
    H &= H_0 + \sum_{pq}\left(h_{pq} - \frac{1}{2}\sum_r g_{prrq}\right)a^{\dagger}_p a_q
	\\&\quad 
    + \frac{1}{2}\sum_{pqrs} g_{pqrs}\,a^{\dagger}_p a_q a^{\dagger}_r a_s .
\end{split}
\end{equation}
The two-body tensor can be decomposed by a Cholesky decomposition
$g_{pqrs} = \sum_{\gamma=1}^{N_\gamma} L^{\gamma}_{pq} L^{\gamma}_{rs}$,
so we can rewrite the Hamiltonian in terms of the one-body operators
$v_0 = \sum_{pq}\left(h_{pq} - \frac{1}{2}\sum_r g_{prrq}\right)a^{\dagger}_p a_q$
and
$v_{\gamma} = \i\sum_{pq} L^{\gamma}_{pq}a^{\dagger}_p a_q$:
\begin{equation}
    H = H_0 + v_0 - \frac{1}{2}\sum_{\gamma=1}^{N_{\gamma}} v^2_{\gamma}.
\end{equation}
We can expand the short imaginary time propagator using a second-order Trotter decomposition:
\begin{equation}
	\label{eq:prop}
    \e^{-\Delta\tau H} = \e^{-\Delta\tau H_0}\e^{-\frac{\Delta\tau}{2}v_0}\e^{\frac{\Delta\tau}{2}\sum_{\gamma}^{N_{\gamma}}v_{\gamma}^2}\e^{-\frac{\Delta\tau}{2}v_0}+ \mathcal{O}(\Delta\tau^3)
\end{equation}
and further decompose the two-body term using a Hubbard-Stratonovich decomposition:
\begin{equation}
	\label{eq:hs}
\e^{\frac{\Delta\tau}{2}\sum_{\gamma} ^{N_{\gamma}}v_{\gamma}^{2}} 
= 
\prod_{\gamma}^{N_{\gamma}}
\int\frac{dx_{\gamma}}{\sqrt{2\pi}}\e^{-\frac{x_{\gamma}^{2}}{2}}
\e^{\sqrt{\Delta\tau}x_{\gamma} v_{\gamma}}
+
\mathcal{O}\left(\Delta\tau^{2}\right)\,.
\end{equation}
Plugging this back into \cref{eq:prop} allows us to rewrite the short imaginary-time
propagator in terms of only one-body operators:
\begin{equation}
    \e^{-\Delta\tau H} = \int d\mathbf{x}\,p(\mathbf{x})\,B(\Delta\tau,\mathbf{x}) + \mathcal{O}\left(\Delta\tau^{2}\right),
\end{equation}
with $p(\mathbf{x}) = (2\pi)^{-\frac{N_{\gamma}}{2}} \, \e^{-\frac{|\mathbf{x}|^{2}}{2}}$ and
\begin{equation}
B(\Delta \tau,\mathbf{x})
=
\exp\left(-\Delta\tau\left(H_{0}+v_{0}\right)
+
\sqrt{\Delta\tau}\sum_{\gamma}x_{\gamma}v_{\gamma}\right).
\end{equation}

In practice this integral is never evaluated, and the auxiliary fields are sampled with probability $p(\mathbf{x})$ every time the propagator is applied to a walker. According to Thouless' theorem, applying a one-body propagator to a Slater Determinant results in another Slater Determinant. However, simply letting the walkers evolve freely results in a cancellation effect between walkers which leads to a diminishing signal-to-noise ratio in the Monte Carlo process, known as the fermionic sign problem. To mitigate this effect, it is thus necessary to introduce a trial wave function $\ket{\Psi_{\textrm{T}}}$, which restricts the stochastic walks. $\ket{\Psi_{\textrm{T}}}$ is also used to perform importance sampling, improving the variance of the Monte Carlo process. Since the Hubbard-Stratonovich integral is invariant under a complex shift of the integration variables we can write
\begin{equation}
\e^{-\Delta\tau H}
= \int d\mathbf{x}\, p(\mathbf{x} - \bar{\mathbf{x}})\,
B(\Delta\tau, \mathbf{x} - \bar{\mathbf{x}}) + \mathcal{O}\left(\Delta\tau^{2}\right),
\end{equation}
and choose the shift $\bar{\mathbf{x}}$, called the force bias, to reduce the
fluctuations of the walker weights. Canceling the terms linear in $\mathbf{x}$
at leading order in $\Delta\tau$ gives the dynamical shift
\begin{equation}
	\label{eq:fb}
\bar{x}_\gamma
= -\sqrt{\Delta\tau}\,
\frac{\left\langle\Psi_{\textrm{T}}\left| v_\gamma \right| \phi_i\right\rangle}
     {\left\langle\Psi_{\textrm{T}} |\phi_i\right\rangle}
= -\i\sqrt{\Delta\tau}\sum_{pq}L_{pq}^\gamma
\frac{\left\langle\Psi_{\textrm{T}}\left| a_p^\dagger a_q\right| \phi_i\right\rangle}
     {\left\langle\Psi_{\textrm{T}} |\phi_i\right\rangle}.
\end{equation}
At a certain time $\tau$ the wave function is represented by:
\begin{equation}
    \ket{\Psi(\tau)}= \sum_i^{N_w}w_i(\tau)\frac{\ket{\phi_i(\tau)}}{\langle\Psi_T|\phi_i(\tau)\rangle}
\end{equation}
where $\ket{\phi_i}$ is a single walker and $w_i$ is its weight, usually initialized to 1 at $\tau=0$. At the next time step, we have 
\begin{equation}
	\label{eq:propagate}
\ket{\phi_i(\tau+\Delta \tau)}  =B\left(\Delta \tau, \mathbf{x}_i-\overline{\mathbf{x}}_i\right)\ket{\phi_i(\tau)}
\end{equation}
and 
\begin{equation}
	\label{eq:phaseless}
w_i(\tau+\Delta \tau)  =|I\left(\mathbf{x}_i, \overline{\mathbf{x}}_i, \tau, \Delta \tau\right)| \, w_i(\tau) \, \max \left(0, \cos \left(\theta_i(\tau)\right)\right),
\end{equation}
where $I$ is the hybrid importance function defined by
\begin{equation}
    I\left(\mathbf{x}_i, \overline{\mathbf{x}}_i, \tau, \Delta \tau\right)=S_i(\tau, \Delta \tau) \e^{\mathbf{x}_i \cdot \overline{\mathbf{x}}_i-\overline{\mathbf{x}}_i \cdot \overline{\mathbf{x}}_i / 2}
\end{equation}
and $\theta_i(\tau)$ is the phase of the ratio of the new and old overlaps
\begin{equation}
    \theta_i(\tau)=\arg \left(S_i(\tau, \Delta \tau)\right)
\end{equation}
of the trial state with the $i-th$ walker defined by
\begin{equation}
	\label{eq:ovlp_ratio}
    S_i(\tau, \Delta \tau)=\frac{\langle\Psi_{\textrm{T}}|B\left(\Delta \tau, \mathbf{x}_i-\overline{\mathbf{x}}_i\right)| \phi_i(\tau)\rangle}{\left\langle\Psi_{\textrm{T}}|\phi_i(\tau)\right\rangle}.
\end{equation}
The cosine projection term $\max \left(0, \cos \left(\theta_i(\tau)\right)\right)$ guarantees that all walkers have a nonnegative weight in order to avoid possible cancellations that increase the variance. This comes at the cost of introducing a bias, that disappears  when $\ket{\Psi_{\textrm{T}}}$ is the actual ground state of the system of interest. 

The energy 
\begin{equation}
    E = \frac{\sum_i^{N_w}w_iE^L_i}{\sum_i^{N_w}w_i}. 
\end{equation}
is measured as the weighted average over local energies $E^L_i$
\begin{equation}
    E^L_i  =\frac{\langle\Psi_{\textrm{T}}|H| \phi_i(\tau)\rangle}{\left\langle\Psi_{\textrm{T}}|\phi_i(\tau)\right\rangle}
\end{equation}
The local energy can have small imaginary components, in practice only the real term is considered. Multiple energy measurements are collected once the walker population has equilibrated and a statistical analysis is performed to  make sure the final result is given by the average over statistically independent data. 

From these derivations we can infer how overlaps enter the evaluations of walker updates, as well as the calculations of the force bias and local energy. We now proceed to introduce QC-AFQMC specific algorithmic improvements in computing the force bias and local energy using quantum data, as well as the treatment of virtual correlation energy, which allows to run large system classical calculations while only using a quantum trial state within an active space thereof.

\subsubsection{Force Bias}
The force bias can be evaluated by computing $\LandauO (1)$ overlaps by taking advantage of the gradient of the overlap function \cite{Jiang25MPSTrialAFQMC,Nappi26AFQMCPracticability}.
Let $f(\phi)=\braket{\Psi_{\textrm{T}}}{\phi}$, where $\phi$ is the matrix representation of the SD walker $\ket{\phi}$ and define the \emph{overlap function} $F_A(\lambda)$ by 
\begin{equation}
    \label{eq:overlap-directional}
    F_A(\lambda)
    = f(\e^{\lambda A}\phi)
    = \sandwich{\Psi_{\textrm{T}}}{\e^{\lambda A}}{\phi},
\end{equation}
with $A=\sum_{pq}A_{pq}a_p^\dagger a_q$.
By Thouless's theorem ${\e^{\lambda A}}\ket{\phi}$ is also a SD and the force bias \eqref{eq:fb} becomes
\begin{equation}
    \label{eq:fb-final}
    \bar x_\gamma
    = -\sqrt{\Delta\tau}\,\frac{F_{v_\gamma}'(0)}{f(\phi)}
    = -\i\sqrt{\Delta\tau}\sum_{pq}L^\gamma_{pq}G_{pq},
\end{equation}
where $v_\gamma=\i L^\gamma$ and
$G_{pq}=\sandwich{\Psi_{\textrm{T}}}{a_p^\dagger a_q}{\phi}/f(\phi)$
is the mixed one-body Green's function.  
For particle-number-preserving shadows, the derivative can be evaluated analytically from the overlap estimator function, with the same asymptotic  cost as the overlap itself. 
The derivative formulas and computational costs are given in \cref{sec:overlap-derivatives}. Then, all components of the force bias follow from the contraction of the mixed Green's function with the respective Cholesky vectors at a total cost per walker of $\LandauO(\numsamples\nm\np^2 + \nm^2\np + N_\gamma \nm^2)$ for $\numsamples$ snapshots (\cref{eq:fb-cost}).
\subsubsection{Local Energy}
The two body term of the Hamiltonian can be obtained from the second derivative of the overlap function \eqref{eq:overlap-directional}~\cite{Jiang25MPSTrialAFQMC}:
\begin{equation}
    \label{eq:le-second-derivative}
    F_A''(0)=\sandwich{\Psi_{\textrm{T}}}{A^2}{\phi}= \left.\frac{\partial^2}{\partial\lambda^2}
      f(\e^{\lambda A}\phi)\right|_{\lambda=0}.
\end{equation}
Together with $F_A'(0)=\sandwich{\Psi_{\textrm{T}}}{A}{\phi}$ and
$H=H_0+v_0-\frac12\sum_\gamma v_\gamma^2$, this gives
\begin{equation}
    \label{eq:le-directional}
    E^L
    = H_0+
    \frac{F_{v_0}'(0)-\frac12\sum_\gamma F_{v_\gamma}''(0)}{f(\phi)}.
\end{equation}
For each Cholesky vector, we define $D_\gamma=L^\gamma\phi$.
Since $v_\gamma=\i L^\gamma$, the chain rule gives
\begin{equation}
    \label{eq:le-cholesky-derivative}
    \begin{aligned}
        F_{v_\gamma}''(0)
        &=\left.\frac{\partial^2}{\partial\lambda^2}
          f(\e^{\i\lambda L^\gamma}\phi)\right|_{\lambda=0}\\
        &=-\sum_{pa}\frac{\partial f}{\partial\phi_{pa}}
          \big[(L^\gamma)^2\phi\big]_{pa}\\
        &\quad-\nabla_\phi^2 f[D_\gamma,D_\gamma].
    \end{aligned}
\end{equation}
Here $\nabla_\phi^2 f[D_\gamma,D_\gamma]$ denotes the Hessian of the overlap contracted with $D_\gamma$ on both sides. When inserted into \cref{eq:le-directional}, the gradient term cancels the correction in $v_0=h-\frac12\sum_\gamma(L^\gamma)^2$, leaving the one-body contribution $\sum_{pq}h_{pq}G_{pq}$. The remaining two-body contribution is therefore obtained from the contracted Hessians. We evaluate these contractions analytically from the overlap estimator in two different ways. The first approach consists of constructing the full Hessian of the overlap estimate, averaged over all snapshots, and subsequently contracting it with each $D_\gamma$. The Hessian contains $(\nm\np)^2$ elements and requires $\LandauO(\numsamples\nm^2\np^3)$ operations to construct, independently of $N_\gamma$. Contracting it with all $D_\gamma$ costs $\LandauO(N_\gamma\nm^2\np^2)$, giving a total cost of $\LandauO(\numsamples\nm^2\np^3+N_\gamma\nm^2\np^2)$ per walker. Alternatively, it is also possible to avoid constructing the full Hessian. We can evaluate $\nabla_\phi^2 f[D_\gamma,D_\gamma]$ directly for each Cholesky matrix and snapshot, without constructing the full Hessian. Since the single-snapshot estimator depends on the walker only through two $\np\times\np$ matrices that are linear in $\phi$ (\cref{eq:derivative-CX}), each contraction can be evaluated in $\LandauO(\nm\np^2)$ operations. The total cost per walker is therefore $\LandauO(N_\gamma\numsamples\nm\np^2+N_\gamma\nm^2\np)$, where the second term accounts for computing $D_\gamma=L^\gamma\phi$ once per Cholesky matrix and reusing it for every snapshot. The latter approach is advantageous when $N_\gamma$ is small compared with the Hessian dimension $\nm\np$, while the former is otherwise preferable, in particular with VCE, where $N_\gamma$ is set by the full basis.  The derivative formulas are given in \cref{sec:overlap-derivatives}.

\subsubsection{Virtual Correlation Energy}
\label{sec:vce}
In calculations related to the Diels–Alder reaction, we evaluate trial states defined only within an active space and treat orbitals outside that space classically, while still accounting for their contribution to the correlation energy. To capture this additional correlation, we use the Virtual Correlation Energy (VCE) method~\cite{huggins2022unbiasing}, described below.
We write the full-space trial wave function as
\begin{equation}
\label{eq:vce-trial-factorization}
\ket{\Psi_{\textrm{T}}}
=\ket{\Xi_c}\otimes\ket{\Psi_{\textrm{T},a}}\otimes\ket{0_v},
\end{equation}
where \(\ket{\Xi_c}\) is a Slater determinant composed of occupied orbitals, \(\ket{\Psi_{\textrm{T},a}}\) is the active-space trial state prepared on the quantum device, and \(\ket{0_v}\) is the vacuum state in the space of external virtual orbitals.
This factorization reduces the overlap with a full-space walker to
\begin{equation}
\label{eq:vce-overlap}
\braket{\Psi_{\textrm{T}}}{\phi}
=\mathcal N(\phi)
\braket[\big]{\Psi_{\textrm{T},a}}{\widetilde\phi_a}.
\end{equation}
The reduced determinant \(\ket[\big]{\widetilde\phi_a}\) is constructed classically by separating the core contribution through an SVD and orthonormalizing the residual active-space orbitals through a QR decomposition.
The complex prefactor \(\mathcal N(\phi)\) collects the core contribution and the resulting normalization and phase factors.
Only the active-space overlap requires shadow estimation, while AFQMC propagation remains in the full simulation space and can recover correlation outside the quantum active space.
The complete overlap, including the prefactor, is retained in overlap ratios and in the force-bias and local-energy derivatives.
The construction of the reduced walker and its prefactor is given in \cref{sec:vce-reduction}.

%%% ====================
\subsection{Notation on fermionic classical shadows}
%%% ====================
We work in second quantization; see, for instance, \cite{araiAnalysisFockSpaces2018} for a comprehensive overview.
For positive integers $k$, write $[k] = \{1, \ldots, k\}$.
Set $R \equiv \{1, \ldots, \np\}$ and define the index set
\begin{equation}
	\label{eq:occupation-index-set}
	\occset{\nm}{\np}
	\coloneqq
	\left\{	(z_1, \dots, z_\np) \colon 1 \leq z_1 < \cdots < z_\np \leq \nm \right\} .
\end{equation}
Let $\mathbb{C}^{\nm}$ be the single-particle Hilbert space of a $\nm$ modes fermionic system and let $\{\ket{j}\}_{j=1}^{\nm} \subseteq \CC^\nm$ be an orthonormal basis.
The fermionic Fock space is defined as $\fock_\nm \coloneqq \bigoplus_{\np=0}^{\nm} \focksec{\nm}{\np}$, where $\focksec{\nm}{\np}$ is the subspace of $\np$ particles distributed over $\nm$ modes.
Note that $\dim(\focksec{\nm}{\np}) = \binom{\nm}{\np}$.
The fermionic creation and annihilation operators associated with the $j$th mode, denoted by $\create_j$ and $\annihi_j$, respectively, satisfy the \acp{CAR} 
\begin{align}
	\label{eq:CARs}
	\{\annihi_i, \create_j\} = \delta_{ij} \1 \,, \quad
	\{\annihi_i, \annihi_j\} = \{\create_i, \create_j\} = 0 \,.
\end{align}
An orthonormal basis of $\focksec{\nm}{\np}$ is formed by the Fock, or occupation-number states, $\ket{Z} \coloneqq \ket{z_1} \wedge \cdots \wedge \ket{z_\np}$, where $Z \in \occset{\nm}{\np}$.
We will make frequent use of a reference state $\ket{R} \coloneqq \ket{1} \wedge \dots \wedge \ket{\np}$.
For $\ket{\psi}, \ket{\phi} \in \focksec{\nm}{\np}$, we use the notation $E_{\psi, \phi} \equiv \ketbra{\psi}{\phi}$ and we set $E_{\psi, \psi} \equiv E_\psi$.

A particle-preserving Gaussian transformation preserves the total number of particles of the system.
Its action on $\focksec{\nm}{\np}$, described by the \ac{irrep}
\begin{equation}
	\begin{aligned}
		\tau_\np^\nm \colon \U(\nm)
		&\longrightarrow
		\U\!\left(\focksec{\nm}{\np}\right) \,,
	\end{aligned}
\end{equation}
is obtained by restricting the tensor power of $\np$ copies of $g \in \U(\nm)$ to the antisymmetric subspace.
For simplicity, we write $\tau(g) \equiv \tau_\np^\nm(g)$ when the mode and particle numbers can be understood from the context.

For any orthonormal set $\{\ket{\xi_j}\}_{j=1}^{\np} \subset \CC^\nm$, a Slater determinant is the state
\begin{equation}
	\ket{\phi} = \ket{\xi_1} \wedge \cdots \wedge \ket{\xi_\np} \,.
\end{equation}
Passive transformations act transitively on the set of Slater determinants, i.e.,~for any pair of Slater determinants $\ket{\phi}, \ket{\psi}$, there exists $g \in \U(\nm)$ such that $\ket{\psi} = \tau(g) \ket{\phi}$.
We will consider the Fock-states \ac{POVM} $\{E_Z\}_{Z \in \occset{\nm}{\np}}$.
Under the Jordan-Wigner isomorphism, the latter corresponds to the computational basis measurement in the qubit space.

%%%
\subsection{Shadow estimation with particle-number symmetry}
\label{sec:shadows}
%%%

We review the formalism of shadow estimation introduced in \cite{huangPredictingManyProperties2020} in its particle-preserving fermionic incarnation \cite{lowClassicalShadowsFermions2024} using the language of frame theory, cf.~\cite{Arienzo22Closed-formAnalytic}.
Define $\omega(g) \coloneqq \tau(g) (\argdot) \tau(g)^\ad$ to be the representation of $\U(\nm)$ on the space of linear operators $\End \left( \focksec{\nm}{\np} \right)$.
We call $\omega$ the \emph{reference representation}.
The experimental procedure described in \cref{sec:slater-overlaps-shadows}, to estimate $\Tr(O \rho)$, amounts to applying the \emph{measurement channel, or frame operator,}
\begin{equation}
	\label{eq:measurement-channel}
	\frameop(\cdot) \coloneqq
	\sum_{Z \in \occset{\nm}{\np}} \int_{\U(\nm)} dg\, 
	\Tr[E_Z \omega(g)(\argdot)] 
	\omega(g)^\ad (E_Z) .
\end{equation}
By Haar invariance, $\frameop$ commutes with $\omega(g)$ for every $g \in \U(\nm)$.
Hence, by Schur's lemma we have 
\begin{equation}
	\label{eq:frameop_passive_fermions-methods}
	\frameop
	=
	\sum_{k = 0}^{\min(\np, \nm - \np)} s_k \mathcal P_k,
	\quad
	s_k
	\coloneqq
	\frac{1}{d_k} \sum_{Z \in \occset{\nm}{\np}} \osandwich{E_Z}{\mathcal P_k}{E_Z} \,, 
\end{equation}
where $\mathcal P_k$ denote suitable projectors onto \acp{irrep} of $\U(\nm)$,
see e.g.~\cite{Kliesch2020TheoryOfQuantum}.
In the particle-preserving setting, $\frameop$ is invertible \cite{lowClassicalShadowsFermions2024,Koizumi26FermionicCorrelations}, so we have
\begin{equation}
	\label{eq:reconstruction_shadow}
	\begin{aligned}
		\Tr ( O \rho ) 
		&=
		\Tr ( O \frameop^{-1} \frameop (\rho) ) \\
		&=
		\sum_{Z \in \occset{\nm}{\np}} \int_{\U(\nm)} dg\,
		\Tr[O \frameop^{-1} \circ \omega(g)^\ad(E_Z)] \\
		&\times
		\Tr[E_Z \omega(g)(\rho)] \,.
	\end{aligned}
\end{equation}
Hence, the single-shot estimator $o(g, Z) \coloneqq \Tr[O \frameop^{-1} \circ \omega(g)^\ad(E_Z)]$ is unbiased.
For $\numsamples$ classical snapshots $\{(g_i, Z_i)\}_{i = 1}^\numsamples$, we consider the empirical average estimator $\hat o \coloneqq \frac{1}{\numsamples} \sum_{i = 1}^\numsamples o(g_i, Z_i)$.

To estimate complex overlaps with Slater determinants,
we adapt the strategy described in \cite{wanMatchgateShadowsFermionic2023} to the particle-preserving setting:
Let $\ket{\phi}, \ket{\psi} \in \focksec{\nm}{\np}$ be a Slater determinant and the input state, respectively, and let $\ket{R}$ be a reference state.
To estimate $\braket{\phi}{\psi}$, we prepare the superposition $\ket{\Psi} = (\ket{R} + \ket{\psi}) / \sqrt{2 + 2 \Re\braket{R}{\psi}}$, assuming $\ket{\psi} \ne -\ket{R}$, and set $\rho = \ketbra{\Psi}{\Psi}$.
Then,
\begin{equation}
	\begin{aligned}
		\Tr[\ketbra{R}{\phi} \rho]
		&=
		\frac{(\braket{\phi}{R} + \braket{\phi}{\psi})(1 + \braket{\psi}{R})}{2 + 2 \Re\braket{R}{\psi}} \,.
	\end{aligned}
\end{equation}
In particular, if $\braket{R}{\psi} = 0$, the desired overlap is $\braket{\phi}{\psi} = 2 \Tr[\ketbra{R}{\phi} \rho] - \braket{\phi}{R}$. For a general trial state $\ket\psi$ we also need $\braket{R}{\psi}$ to compute $\braket\phi\psi$. For real trial states, as is common for real molecular Hamiltonians, $\ket R$ can be chosen such that $\braket{R}{\psi}$ is real.  Then it can be determined by the population of the reference state, $\Tr[E_R \rho] = (1 + \braket{R}{\psi}) / 2$, which can be estimated from the same snapshots with the fidelity estimator of \citet{west2026particlepreservingfermionicshadowsmodeindependent}. 
Alternatively, $\ket{R}$ can be chosen orthogonal to $\ket{\psi}$ using symmetry, e.g., in a different irrep of the molecule's symmetry group. 
In our experiments, $\ket{\psi}$ is the \ac{HF} state and $\ket{R}$ is a single excitation of it, so $\braket{R}{\psi} = 0$ holds, see \cref{sec:exp_results}.
Then, we estimate $\Tr[\ketbra{R}{\phi} \rho]$ using the estimator $E_{\phi, R}(g, Z) \coloneqq \Tr[ \ketbra{R}{\phi} \frameop^{-1} \circ \omega(g)^\ad (E_Z) ]$.
To compute the latter,
let us introduce the following notation:
We consider $g, g_\phi, g_Z \in \U(\nm)$ such that $\ket{\phi} = \tau(g_\phi) \ket{R}$ and $\ket{z_j} = g_Z \ket{j}$ for each $j \in R$.
Then, set $C_\phi \equiv (g_\phi^\ad)_{R, R}$ 
and $X_\phi(w) \equiv (w g_\phi)_{R, R}^\ad w_{R, R}$, with $w \equiv g_Z^\ad g$, and consider the \emph{mixed determinant coefficients} $d_k$ defined by the polynomial expansion
\begin{equation}
	\label{eq:def_dr}
	\det(C_\phi + t X_\phi(w))
	\coloneqq
	\sum_{k = 0}^\np d_k(C_\phi, X_\phi(w)) t^k \,,
\end{equation}
where $t \in \CC$.
These coefficients generalizes the elementary symmetric polynomials used to estimate fidelities, c.f.~\cite[Thm.~3]{west2026particlepreservingfermionicshadowsmodeindependent}, in the sense that $d_k(I, X) = e_k(X)$.
They appear since  the estimation of $\Tr[\ketbra{R}{\phi}\rho]$ involves two generally distinct Slater determinants, whose dependence enters through the matrices $C_\phi$ and $X_\phi(w)$:
\begin{theorem}
	\label{thm:shadow-estimator-spinless-methods}
	For a Slater determinant $\ket{\phi} \in \focksec{\nm}{\np}$ and a reference state $\ket{R}$, the single-shot shadow estimator  is
	\begin{equation}
		\label{eq:overlap-estimator}
		E_{\phi, R} (g, Z)
		=
		\sum_{r = 0}^\np (-1)^{\np - r} \frac{\binom{\nm + 1}{r}}{\binom{\np}{r}} d_r (C_\phi, X_\phi (w)) \,.
	\end{equation}
\end{theorem}
We prove this result in \cref{sec:slater_determinants_overlaps}.
Next, we bound the total number of samples $\numsamples$, here referred as the sampling complexity, sufficient to get an $\epsilon$-accurate estimator with probability at least $1-\delta$. %$\delta$.
By Chebyshev inequality, in particular, we have $\numsamples = \LandauO \left( \frac{\Var[E_{\phi, R}]}{\epsilon^2 \delta} \right)$.
Since $\Var[E_{\phi, R}] = \EE \abs{E_{\phi, R}}^2 - \abs{ \EE E_{\phi, R} }^2 \leq \EE \abs{E_{\phi, R}}^2$, it is enough to bound the second moment of the estimator.
We remark that a median-of-means estimator can also be used to improve the dependence on the failure probability from $1/\delta$ to $\log(1/\delta)$~\cite{huangPredictingManyProperties2020,Kliesch2020TheoryOfQuantum}, which can  be applied to the real and imaginary parts separately for complex quantities. 

For simplicity, we will state all our bounds in the case $\np \leq \nm/2$, as the remaining cases mostly follow from particle-hole symmetry.
Denoting with $H_{\np + 1} = \sum_{i = 1}^{\np + 1} \frac{1}{i} \leq 1 + \log(\np + 1)$ the $(\np+1)$th harmonic number, we have  
\begin{theorem}
	\label{thm:shadow-variance}
	In the same setting of \cref{thm:shadow-estimator-spinless-methods}, we have
	\begin{equation}
		\EE \abs{ E_{\phi, R} }^2 \leq (\np + 1) H_{\np + 1} \,.
	\end{equation}
\end{theorem}
The proof of the above result is postponed to \cref{sec:second-moment-overlap}.
We will use tools from random matrix theory and Wick polynomials, introduced in \cref{sec:complex-gaussian-wick}, to express the second moment in terms of polynomials in the entries of complex Gaussian random matrices.

%%%
\subsubsection{Spin-separated shadows}
\label{sec:shadows-spin-separated}
%%%

The latter results generalize to spin systems.

For $\nso$ spatial orbitals, we introduce $\nm = 2 \nso$ fermionic modes, the spin orbitals, and consider the number operators $N_\uparrow \coloneqq \sum_{i = 1}^\nso f_{i, \uparrow}^\dagger f_{i, \uparrow}$ and $N_\downarrow \coloneqq \sum_{i = 1}^\nso f_{i, \downarrow}^\dagger f_{i, \downarrow}$ counting the number of spin-up and spin-down particles, respectively.
Without loss of generality, 
we use the modes $1, \dots, \nso$ to label spin-up orbitals, and modes $\nso + 1, \dots, \nm$ to label spin-down orbitals (equivalently, $f_i \equiv f_{i, \uparrow}$ and $f_{i + \nso} \equiv f_{i, \downarrow}$).
With this ordering, we have the identification \cite{araiAnalysisFockSpaces2018} $\fock_{\nm} \cong \fock_\nso \otimes \fock_\nso$,
where the two factors on the right-hand side describe the spin-up and spin-down sectors, respectively.
Hence, for fixed particle number $\np_\uparrow$ and $\np_\downarrow$, the relevant Hilbert space becomes $\focksec{\nso}{\np_\uparrow} \otimes
\focksec{\nso}{\np_\downarrow}$.
Let $\tau \colon \U(\nm) \rightarrow \U\left( \fock_{\nm} \right)$ be the representation of passive Gaussian transformations on the Fock space of $\nm$ modes.
We consider passive Gaussian unitaries obeying the \emph{spin-separated symmetry}, namely all the $g \in \U(\nm)$ such that
\begin{equation}
	\label{eq:spin-symmetry-conditions}
	[\tau(g), N_\uparrow]
	=
	[\tau(g), N_\downarrow]
	=
	0 \,.
\end{equation}
The group of spin-separated particle-preserving Gaussian unitaries is isomorphic to $\U(\nso) \times \U(\nso)$, cf.~\cref{lem:spin-preserving-group}.
This implies that the measurement channel factorizes on the spin sectors as $\frameop = \frameop_\uparrow \otimes \frameop_\downarrow$, see
\cref{sec:spin-shadows}.
Then, we consider a reference state and the Slater determinants that factorize across the spin sectors, i.e., $\ket{R_\uparrow}\otimes \ket{R_\downarrow}$ and $\ket{\phi_\uparrow} \otimes \ket{\phi_\downarrow}$, and we consider the single-shot estimator
\begin{equation}
	\begin{split}
		&\prod_{\sigma \in \{\uparrow, \downarrow\}}
		\Tr[\ketbra{R_\sigma}{\phi_\sigma} \frameop_\sigma^{-1} \circ \omega(g_\sigma)^\ad (E_{Z_\sigma})]
		\\
		=&
		\prod_{\sigma \in \{\uparrow, \downarrow\}}
		E_{\phi_\sigma, R_\sigma}(g_\sigma, Z_\sigma).
	\end{split}
\end{equation}
We evaluate the two factors using \cref{thm:shadow-estimator-spinless-methods} on the spin-up and spin-down outcomes of the same shot.
Therefore, the product estimator can be computed in time $\LandauO(\nso(\np_\uparrow^2 + \np_\downarrow^2))$, and we have the following sampling complexity guarantees that we prove in \cref{sec:spin-shadows}:
\begin{corollary}
	\label{cor:spin-separated-second-moment}
	For each $\sigma \in \{\uparrow, \downarrow\}$, let $\ket{\phi_\sigma}$ be a normalized Slater determinant and $\ket{R_\sigma}$ an occupation-number reference state in $\focksec{\nso}{\np_\sigma}$, and consider the estimators defined in \cref{eq:overlap-estimator} on each spin sector.
	Then, we have
	\begin{equation}
		\begin{aligned}
			\EE \abs{E_{\phi_\uparrow, R_\uparrow}(g_\uparrow, Z_\uparrow) E_{\phi_\downarrow, R_\downarrow}(g_\downarrow, Z_\downarrow)}^2 \\
			\leq
			(\np_\uparrow + 1) H_{\np_\uparrow + 1} (\np_\downarrow + 1) H_{\np_\downarrow + 1} \,.
		\end{aligned}
	\end{equation}
\end{corollary}

%%%
\subsubsection{Robust shadows }
\label{sec:shadows-robust}
%%%

In this section, we extend the robust shadows framework introduced in \cite{Chen21RobustShadowEstimation} to particle-preserving shadows.
In the implementation map model \cite{Kliesch2020TheoryOfQuantum}, the effect of the noise is modeled by replacing the reference representation $\omega$ with an \emph{implementation map} $\widetilde \omega$ which takes values in the set of quantum channels on $\focksec{\nm}{\np}$.
The gate-independent hypothesis ensures that we can write $\widetilde \omega(g) = \Lambda \circ \omega(g)$, where $\Lambda$ is an arbitrary quantum channel on $\focksec{\nm}{\np}$.
Note that such `left-noise action' can also incorporate the noisy implementation of the \ac{POVM} elements as well.
Therefore, samples are drawn from the noisy distribution $\tilde p(g, Z) \coloneqq \Tr[\ketbra{Z}{Z} \Lambda \circ \omega(g){\rho}]$.
In the spin-separated setting, we work under the assumption that the the implementation map factorizes across the spin sectors as well, namely, $\tilde \omega(g_\uparrow, g_\downarrow) = \left( \Lambda_\uparrow \circ \omega(g_\uparrow) \right) \otimes \left( \Lambda_\downarrow \circ \omega(g_\downarrow) \right)$.
This ensures that our results carry over immediately.

To mitigate the effect of the noise on the experimental data, \citet{Chen21RobustShadowEstimation} proposed two separate steps, which we here extend to particle-preserving fermionic shadows:
First, in the \emph{calibration stage}, we estimate the effect of the noise on the randomized measurements.
This amounts to the estimation of the noisy measurement channel
\begin{equation}
	\widetilde{\frameop} 
	\coloneqq
	\sum_{Z \in \occset{\nm}{\np}} \int_{\U(\nm)} dg\, \Tr[E_Z \Lambda \circ \omega(g)(\argdot)] \omega(g)^\ad(E_Z) \, .
\end{equation}
By construction $\widetilde \frameop$ commutes with $\omega(h)$ for any $h \in \U(\nm)$.
Hence, by Schur's lemma,
\begin{equation}
	\widetilde \frameop
	=
	\sum_{k = 0}^{\min(\np, \nm - \np)} \frac{1}{d_k} 
	\sum_{Z \in \occset{\nm}{\np}} \sandwich{Z}{\Lambda \circ \mathcal P_k(E_Z)}{Z} \mathcal P_k
	\,,
\end{equation}
where $\mathcal P_k$ is introduce in
\cref{eq:frameop_passive_fermions-methods}, and $f_k \equiv \frac{1}{d_k} \sum_{Z \in \occset{\nm}{\np}} \sandwich{Z}{\Lambda \circ \mathcal P_k(E_Z)}{Z}$ are the (noisy) eigenvalues of $\widetilde \frameop$, with $d_k \equiv \Tr[ \mathcal P_k]$.
We estimate  the $f_k$'s as follows:
Implement a known trusted state, in our case, the reference state $\ket{R}$, and estimate the noisy eigenvalues by performing shadow estimation as in \cref{sec:shadows}.
We discuss the case of noisy preparation of $\ket{R}$ in \cref{sec:noisy-reference-preparation}.
In post-processing , we use the single-shot estimator
\begin{equation}
	\label{eq:calibration-function-def-methods}
	\tilde s_k (g, Z)
	\coloneqq
	\frac{\Tr[E_R \mathcal P_k \circ \omega(g)^\ad(E_Z)]}{\Tr[E_R \mathcal P_k(E_R)]} , 
\end{equation}
which is unbiased for $f_k$, see~\cref{sec:calibration}.
Hence, for $\ncal$ shots, we estimate the noisy eigenvalues via the empirical average $\hat f_k \coloneqq \frac{1}{\ncal}  \sum_{a = 1}^{\ncal} \tilde s_k (g_a, Z_a)$.
Next, we define
\begin{equation}
	\label{eq:calibrated-frame-methods}
	\widehat \frameop
	\coloneqq
	\sum_{k = 0}^{\min(\np, \nm-\np)} \hat f_k \mathcal P_k \,,
\end{equation}
which has the interpretation of the estimated noisy measurement channel.
With high probability, $\hat f_k \neq 0$ and $\widehat{\frameop}$ can be inverted.
In the next step, we perform shadow estimation to estimate complex overlaps with respect to Slater determinants:
Given the estimated noisy measurement channel, we consider the single-shot estimator
\begin{equation}
	\label{eq:robust-estimator-methods}
	E_{\phi, R}^\mathrm{rob} (g, Z)
	\coloneqq
	\Tr[\ketbra{R}{\phi} \widehat \frameop^{-1} \circ \omega(g)^\ad E_{Z}] \,.
\end{equation} 
Let $\hat E_{\phi, R}^\mathrm{rob} \coloneqq \frac{1}{\numsamples} \sum_{i = 1}^\numsamples E_{\phi, R}^\mathrm{rob}(g_i, Z_i)$ be the empirical average over $\numsamples$ many samples.
In \cref{sec:robust_shadows}, we show how to compute estimators \eqref{eq:calibration-function-def-methods} and \eqref{eq:robust-estimator-methods} in time $\LandauO(\nm \np^2)$.
As in \cref{thm:shadow-estimator-spinless-methods}, the main idea is to express such estimators as linear combinations of mixed determinant coefficients, see \cref{thm:calibration-estimator-appendix,thm:robust-slater-estimators-appendix} for more details.
As before, we consider the case $\np \leq \nm/2$ for simplicity. 
Then, 
\begin{theorem}
	\label{thm:robust-sampling-methods}
	Suppose $0 < \beta < \min_{0 \leq k \leq \np} \abs{f_k / s_k}$ and let $\epsilon_1, \epsilon_2 > 0$ and $0 < \delta_1, \delta_2 < 1$.
	Let $\ncal$ and $\numsamples$ be the number of independent shots in the calibration and robust estimation steps, respectively, such that
	\begin{align}
		\ncal \geq \frac{(1 + \epsilon_1)^2}{\delta_1 \epsilon_1^2 \beta^2} \sum_{k = 1}^{\np} (k + 1) H_{k + 1} \,, \\
		\numsamples
		\geq
		\frac{(1 + \epsilon_1)^2}{\delta_2 \epsilon_2^2 \beta^2} \sqrt{2 \np} (\np + 1) H_{\np + 1}
		\,.
	\end{align}
	Then, under \ac{GTM} noise, with probability at least $1 - \delta_1 - \delta_2$, $\widehat\frameop$ is invertible and $\abs{\hat E_{\phi, R}^\mathrm{rob} - \Tr[\ketbra{R}{\phi} \rho]} < \epsilon_1 + \epsilon_2$.
\end{theorem}
The proof of this result, postponed to \cref{sec:proof-robust-sampling}, follows from the variance bound on the calibration procedure we prove in \cref{thm:calibration-second-moment-appendix}.
We obtain the estimate on the noisy measurement channel by the union bound, which is used in the construction of the robust single-shot estimator.
The bound \cref{thm:robust-estimator-second-moment-appendix} provides sufficient shot count $\numsamples$ by Chebyshev's inequality.

\subsubsection{Reference-state population and post-selection}\label{sec:population}
The derivations above assume the ideal input state $(\ket{R} + \ket{\psi})/\sqrt{2}$.
In our experiments, the trial state $\ket{\psi}$ is the \ac{HF} state and the reference state $\ket{R}$ a single excitation of it, so that $\braket{R}{\psi} = 0$ holds exactly and does not need to be estimated.
Noise, however, changes the weights of the prepared superposition.
For a state $\rho$ in the span of $\ket{R}$ and $\ket{\psi}$,
\begin{equation}
	\label{eq:population-coherence}
	\Tr[\ketbra{R}{\phi} \rho]
	=
	p_R \braket{\phi}{R} + c \, \braket{\phi}{\psi} ,
\end{equation}
with the population $p_R = \sandwich{R}{\rho}{R}$ and the coherence $c = \sandwich{\psi}{\rho}{R}$.
The coherence is a common factor of all overlaps and cancels in every ratio of overlaps that enters \ac{QC-AFQMC}, whereas the population multiplies the known term $\braket{\phi}{R}$ and has to be known.
We estimate $p_R$ from the same snapshots with the fidelity estimator of \citet{west2026particlepreservingfermionicshadowsmodeindependent} evaluated at the Slater determinant $\ket{R}$, which requires no additional measurements, and use $2 \Tr[\ketbra{R}{\phi} \rho] - 2 \hat p_R \braket{\phi}{R} = 2 c \braket{\phi}{\psi}$ in place of the overlap.
This replaces the ideal values $p_R = c = 1/2$ of the derivations above by a measured population and a common factor that cancels, and leaves the estimators and their bounds otherwise unchanged.

The measured bitstrings are post-selected on the correct number of electrons, in total or in each spin sector. Post-selection renormalizes the snapshots by the acceptance probability, which in general depends on the input state. For overlap ratios, this normalization is again a common factor and cancels. The robust estimators, in contrast, assume that the post-selected measurement channel is the same for the calibration state and the input state, which we include in the \ac{GTM} assumptions.

\subsection{Classical runtime benchmarks}\label{sec:methods-runtime}

\paragraph*{Measurements.}
We timed \ac{AFQMC} blocks of ten time steps, each with two overlap and one force-bias evaluations, followed by one local-energy evaluation, for $100$ walkers on a single node of the LUMI-C partition (AMD EPYC 7763 CPUs), with one MPI rank, i.e., one CPU core, per walker.
The wall time of a block is measured between consecutive blocks and therefore includes the waiting for the slowest walker. For small values of $\np$, in practice it is more advantageous to evaluate overlaps and force bias using polynomial interpolation due to its smaller prefactor, despite its asymptotic cost of $\LandauO(\np^4)$. Similarly, the local energy can be evaluated using different methods. Which method is computationally more advantageous depends on the number of Cholesky vectors $N_\gamma$ relative to  $\nm$ and  $\np$. Further details are given in \cref{sec:overlap-derivatives}. For each data point in \cref{fig:time_scaling}, our implementation automatically selects the method expected to be most efficient for each of these quantities.

\paragraph*{Cost model and extrapolation.}
We model the wall time of a block as the sum of three contributions.
The propagation is described by the single-core cost per shot of the overlap and force-bias kernels, benchmarked for every block shape up to $\np = 64$ (and extrapolated with the local power law beyond), multiplied by the measured slowdown of a fully occupied node; at a fixed number of electrons, this cost increases by at most $15\%$ from two to four orbitals per electron for the block sizes of the measured systems.
The local energy is fitted with the operation counts of the two kernels, a constant and terms proportional to $\sum_b \np_b^2 \nm_b$, $\sum_b \np_b^3$, $\sum_b \np_b^4 \nm_b$ and $\sum_b \np_b (\np_b \nm_b)^2$ for each of the two variants of the dense kernel, and a constant and terms proportional to $\sum_b \np_b^2 \nm_b$ and $N_\gamma \sum_b (\np_b^2 \nm_b + 4 \np_b^3)$ for the direct kernel, where the sums run over the spin blocks $b$ with $\nm_b$ orbitals and $\np_b$ electrons, and each term is multiplied by the number of snapshots.
The waiting time is modeled as a constant plus fixed fractions of the propagation and local-energy times.
All coefficients are fitted by non-negative least squares on the relative deviations, with $R^2 = 0.998$ and a root-mean-square relative deviation of $4\%$ for the wall time.
For the extrapolation to $144$ qubits (H$_{72}$, Be$_{18}$), we use the same model with the number of Cholesky vectors extrapolated linearly in $\nm$.
The lower fillings in \cref{fig:time_scaling} use the same model with $\np = \nu \nm$ for fillings $\nu$, the Cholesky vectors of the Be chains, and the propagation kernels of the quarter-filled blocks at the same $\np$, corrected for the weak dependence on the number of orbitals; the lines start at $\np = 2$.

\paragraph*{Time per block and matchgate reference.}
\Cref{fig:time_scaling}(a) shows the wall time of one block, $10\,t(\nm)$, where $t(\nm)$ is the cost per time step of one walker on one core. For matchgate shadows, we use the cost $t_\mathrm{MG}(\nm) = t_\mathrm{HF}(\nm) + 7370\,\mathrm{s} \times (\nm/40)^4 \times N_\gamma(\nm)/\nm$, where $7370$ core-seconds per time step at $40$ qubits with $N_\gamma = \nm$ Cholesky vectors is the measured value of Ref.~\cite{Nappi26AFQMCPracticability} for the same number of snapshots, the factor $(\nm/40)^4$ is its extrapolation, the factor $N_\gamma(\nm)/\nm$ adapts it to the Cholesky vectors of the respective chain, and $t_\mathrm{HF}$ is the cost of the classical propagation with a single-determinant trial state.

\section*{Acknowledgements}
% \section*{Author contributions}
We thank Christian Gogolin for fruitful discussions on fermionic classical shadows and quantum-assisted corrected coupled cluster methods. 
Kliesch and Arienzo have been funded by the German Federal Ministry of Research, Technology and Space (BMFTR) within the research program ``Quantum Systems'' via the joint project NOGS (grant number 13N17144/01N124234B), the Deutsche Forschungsgemeinschaft (DFG, German Research Foundation) within the Emmy Noether program (grant number 441423094), and by the Fujitsu Germany GmbH as part of the endowed professorship ``Quantum Inspired and Quantum Optimization.''
Moreover, Arienzo acknowledges the financial support of the Research Council of Finland through the Finnish Quantum Flagship project (358878, University of Helsinki). The authors acknowledge CSC, Finland for awarding us access to LUMI, owned by the EuroHPC Joint Undertaking.

\section*{Competing interests}

\section*{AI disclosure}

An initial formulation of the variance bounds was suggested by ChatGPT Sol 5.6 and Astra 6.0 and subsequently reformulated and verified by the authors. Claude (Opus 5, 5.5) assisted in writing and optimizing code and in editing the text, under the direction and review of the authors.

\clearpage

\onecolumngrid

\section*{Supplemental material}
\addtocontents{toc}{\protect\includeappendixcontents}
\appendix

\tableofcontents

\section{Further notation}

We denote the Hilbert-Schmidt inner product by a braket-like notation, namely, for $A, B \in \CC^{d \times d}$
\begin{equation}
	\Tr(A^\ad B)
	\equiv
	\obraket{A}{B} \,,
\end{equation}
and use the notation $\norm{A}_2^2 = \obraket{A}{A}$ for the (squared) Hilbert-Schmidt norm of any operator $A \in \CC^{d \times d}$.
Likewise, the outer product $\oketbra{A}{B}$ denotes the superoperator $C \mapsto \obraket{B}{C} A$.
Then, we have $\Tr[\oketbra{A}{B}] = \obraket{B}{A}$.
For a superoperator $\mathcal C$, we have
\begin{equation}
	\osandwich{A}{\mathcal C}{B}
	=
	\Tr[A^\ad \mathcal C(B)]
	=
	\Tr[\mathcal C^\ad(A)^\ad B] \,,
\end{equation}
where $\mathcal C^\ad$ denotes the Hilbert-Schmidt adjoint of $\mathcal C$.
With this notation, the measurement channel \cref{eq:measurement-channel} becomes
\begin{equation}
	\frameop
	=
	\sum_{Z \in \occset{\nm}{\np}}
	\int_{\U(\nm)} dg\, \omega(g)^\ad \oketbra{E_Z}{E_Z} \omega(g) \,.
\end{equation}
Likewise, for a given $O \in \End\left( \focksec{\nm}{\np} \right)$, the single-shot shadow estimator becomes $o(g, Z) = \osandwich{O^\ad}{\frameop^{-1} \omega(g)^\ad}{E_Z}$. Throughout this work, we assume for simplicity $\np \leq \nm / 2$. The results here obtained can be further generalized via particle-hole symmetry, cf.~\cite{west2026particlepreservingfermionicshadowsmodeindependent}.

%%% =======================================
\section{Technical details}
%%% =======================================

%%%=============================================
\subsection{Passive fermionic Gaussian transformations}
\label{sec:passive-gaussian-app}
%%%=============================================

Fermionic Gaussian transformations correspond to the unitaries generated by Hamiltonians at most quadratic in the creation and annihilation operators.
Here, we consider the subgroup of \emph{passive} transformations, i.e. Gaussian unitaries that preserve the total number of particles, which is formally described by the unitary group $\U(\nm)$.

On the Fock space $\fock_\nm = \bigoplus_{\np = 0}^\nm \focksec{\nm}{\np}$, their action is described by a representation $\tau^\nm \colon \U(\nm) \rightarrow \U(\fock_\nm)$ such that $\tau^\nm(g) \ket{0} = \ket{0}$, where $\ket{0}$ denotes the vacuum state, and
\begin{equation}
	\label{eq:passive-creation-transformation}
	\tau^\nm(g) \create_j \tau^\nm(g)^\ad
	=
	\sum_{i = 1}^{\nm} g_{i, j} \create_i 
\end{equation}
for every $j \in [\nm]$.
We denote with $\num \coloneqq \sum_{i=1}^\nm f_i^\ad f_i$ the number operator.
We will also use the notation $n_i \coloneqq f_i^\ad f_i$.
Since $\U(\nm)$ is compact, $\tau^\nm$ is completely reducible.
In particular, since $[\tau^\nm(g), \num] = 0$ for any $g \in \U(\nm)$, $\tau^\nm = \bigoplus_{\np = 0}^\nm \tau_\np^\nm$, where $\tau_\np^\nm \colon \U(\nm) \rightarrow \U\left(\focksec{\nm}{\np}\right)$ is the $\np$th antisymmetric \ac{irrep} of $\U(\nm)$ obtained by restricting $g^{\otimes \np}$ to the antisymmetric subspace, namely, $\tau_\np^\nm(g) = \bigwedge^\np g$.
For simplicity, we set $\tau \equiv \tau_\np^\nm$ when $\np$ and $\nm$ are clear from the context, and we will consider the reference representation $\omega(g) \coloneqq \tau(g) (\cdot) \tau(g)^\ad$.
On Fock states, we have
\begin{equation}
	\tau(g) \ket{Z}
	=
	\sum_{Y \in \occset{\nm}{\np}} \det(g_{Y, Z}) \ket{Y} \,,
\end{equation}
where $g_{Y, Z}$ denotes the submatrix formed by taking rows and columns $Y, Z \in \occset{\nm}{\np}$, respectively, of $g \in \U(\nm)$.
For any operator $O$ on $\focksec{\nm}{\np}$, irreducibility of $\tau$ gives \cite{heinrich2023randomizedbenchmarking}
\begin{equation}
	\label{eq:passive-schur-average}
	\int_{\U(\nm)} d g\, \tau(g) O \tau(g)^\ad
	=
	\binom{\nm}{\np}^{-1} \Tr (O) \, \1_{\focksec{\nm}{\np}},
\end{equation}
where $dg$ is the normalized Haar measure.

Lastly, we will make frequent use of the subgroup $K \equiv \U(\np) \times \U(\nm - \np) \subseteq \U(\nm)$, which stabilizes $E_R = \ketbra{R}{R}$, where $\ket{R}$ is the chosen reference state \cite{west2026particlepreservingfermionicshadowsmodeindependent}, i.e., $\omega(k)(E_R) = \tau(k) E_R \tau(k)^\ad = E_R$ for every $k \in K$.
Under the action of $K$, the space of $\np$ fermions distributed across $\nm$ modes admits the irreducible decomposition
\cite{west2026particlepreservingfermionicshadowsmodeindependent}
\begin{equation}
	\label{eq:passive-stabilizer-decomposition}
	\focksec{\nm}{\np}
	\cong
	\bigoplus_{j = \max(0, 2 \np - \nm)}^\np \left(\focksec{\np}{j} \otimes \focksec{\nm - \np}{\np - j}\right) \,.
\end{equation}
The $j$th summand contains $j$ particles in $R$ and $\np - j$ particles in its complement, and is therefore the eigenspace of the number operator on the modes specified by $R$, defined as $N_R \coloneqq \sum_{j \in R} \num_j$, with eigenvalue $j$.
Note that each term in the direct sum is irreducible, since it is a tensor product of \acp{irrep} of $\U(\np)$ and $\U(\nm - \np)$.
Consequently, by Schur's lemma, every operator on $\focksec{\nm}{\np}$ commuting with $\tau(k)$ for all $k \in K$ is a multiple of the identity on each eigenspace of $N_R$.

%%%=============================================
\subsection{Elementary symmetric polynomials}
\label{sec:elementary-symmetric-polynomials}
%%%=============================================

We collect the identities for elementary symmetric polynomials used in the proofs.
For further details, see \cite{hornJohnsonMatrixAnalysis2013}.
For $d$ scalar variables $x_1, \ldots, x_d$ and $0 \leq k \leq d$, the elementary symmetric polynomial of degree $k$ is
\begin{equation}
	\label{eq:elementary-symmetric-polynomial}
	\begin{aligned}
		e_k(x_1, \ldots, x_d)
		&\coloneqq
		\sum_{I \in \occset{d}{k}} \prod_{j \in I} x_j , 
	\end{aligned}
\end{equation}
with the index set \eqref{eq:occupation-index-set}.
We assume $e_0 = 1$, and set $e_k = 0$ for $k < 0$ or $k > d$.
Expanding the product gives the generating identity for any scalar $t$
\begin{equation}
	\label{eq:elementary-symmetric-generating-product}
	\prod_{j = 1}^d (1 + t x_j)
	=
	\sum_{k = 0}^d e_k(x_1, \ldots, x_d) t^k \,.
\end{equation}
For a matrix $X \in \CC^{d \times d}$, we write $e_k(X)$ for the elementary symmetric polynomial in its eigenvalues $\lambda_1, \ldots, \lambda_d$, counted with algebraic multiplicity.
Its determinant expansion is
\begin{equation}
	\label{eq:elementary-symmetric-matrix-generating}
	\begin{aligned}
		\det(\1_d + t X)
		=
		\prod_{j = 1}^d (1 + t \lambda_j)
		=
		\sum_{k = 0}^d e_k(X) t^k \,,
	\end{aligned}
\end{equation}
where $\1_d$ is the identity matrix.
The action of $\bigwedge^k X$ on $\focksec{d}{k}$ is the natural action obtained by applying $X$ to each factor of the exterior product.
In the occupation basis, in particular, we have
\begin{equation}
	\label{eq:exterior-power-matrix-entries}
	\begin{aligned}
		\sandwich{I}{\bigwedge^k X}{J}
		&=
		\det X_{I, J},
	\end{aligned}
\end{equation}
The latter also implies \cite[Theorem~1.2.16]{hornJohnsonMatrixAnalysis2013}
\begin{equation}
	\label{eq:elementary-symmetric-principal-minors}
	\begin{aligned}
		e_k(X)
		=
		\sum_{I \in \occset{d}{k}} \det X_{I, I}
		=
		\Tr\!\left(\bigwedge^k X\right) \,.
	\end{aligned}
\end{equation}
In particular, $e_1(X) = \Tr X$ and $e_d(X) = \det X$.
In the following, we will use the identity
\begin{equation}
	\label{eq:elementary-symmetric-exterior-product}
	e_k(XY)
	=
	\Tr\!\left[ \left( \bigwedge^k X \right) \left( \bigwedge^k Y \right) \right] ,
\end{equation}
which follows from Cauchy--Binet identity, which we recall below.
We set by convention $\det X_{\emptyset, \emptyset} = 1$ and $\bigwedge^0 X = \1$.
For $A, B \in \CC^{p \times d}$ and $I, J \in \occset{d}{k}$, the Cauchy--Binet formula \cite[Sec.~0.8.7]{hornJohnsonMatrixAnalysis2013} is the identity
\begin{equation}
	\label{eq:cauchy-binet-minors}
	\det\!\left((A^\ad B)_{I, J}\right)
	=
	\sum_{K \in \occset{p}{k}} \overline{\det A_{K, I}} \det B_{K, J}.
\end{equation}
Then, by  \cref{eq:elementary-symmetric-principal-minors}, we obtain
\begin{equation}
	\label{eq:elementary-symmetric-mixed-gram}
	\sum_{I \in \occset{d}{k}} \det \left( (A^\ad B)_{I, I} \right)
	=
	e_k(A^\ad B)
	=
	\sum_{I \in \occset{d}{k}} \sum_{K \in \occset{p}{k}}
	\overline{\det A_{K, I}} \det B_{K, I}
	\,.
\end{equation}
Thus, for  $k \leq \min(p, d)$,
\begin{equation}
	\label{eq:elementary-symmetric-gram-minors}
	e_k(A^\ad A)
	=
	\sum_{I \in \occset{d}{k}} \sum_{K \in \occset{p}{k}} \abs{\det A_{K, I}}^2 \,.
\end{equation}
Now, take $N_R = \sum_{j \in R} \num_j$,
and consider, for $k = 0, \dots, \np$, the operator $\binom{N_R}{k} \coloneqq \frac{1}{k!} \prod_{a = 0}^{k - 1}(N_R - a \1)$, with $\binom{N_R}{0} \equiv \1$.
For any $Z \in \occset{\nm}{\np}$, we have $\binom{N_R}{k} \ket{Z} = \binom{\abs{Z \cap R}}{k} \ket{Z}$ since $N_R \ket{Z} = \abs{Z \cap R} \ket{Z}$.
Moreover, note that
\begin{equation}
	\begin{aligned}
		\left(\sum_{\substack{I \subseteq R \\ \abs{I} = k}} \prod_{j \in I} \num_j\right) \ket{Z}
		&=
		\sum_{\substack{I \subseteq R \cap Z \\ \abs{I} = k}} \ket{Z}
		=
		\binom{\abs{R \cap Z}}{k} \ket{Z}
		=
		\frac{1}{k!} \prod_{a = 0}^{k - 1} \left(\abs{R \cap Z} - a\right) \ket{Z}
		=
		\binom{N_R}{k} \ket{Z} \,.
	\end{aligned}
\end{equation}
Since the latter holds for any $Z \in \occset{\nm}{\np}$, we have $\binom{N_R}{k} = \sum_{\substack{I \subseteq R \\ \abs{I} = k}} \prod_{j \in I} \num_j$.
Moreover, for an arbitrary $t \in \CC$, the binomial theorem implies
\begin{equation}
	\begin{aligned}
		\left( \sum_{k = 0}^{\np} \binom{N_R}{k} t^k \right) \ket{Z}
		&=
		\sum_{k = 0}^{\abs{R \cap Z}} \binom{\abs{R \cap Z}}{k} t^k \ket{Z}
		=
		(1 + t)^{\abs{R \cap Z}} \ket{Z}
		=
		(1 + t)^{N_R} \ket{Z} \,.
	\end{aligned}
\end{equation}
Since the latter holds for any $Z \in \occset{\nm}{\np}$, we have
\begin{equation}
	\label{eq:elementary-symmetric-number-generating}
	(1 + t)^{N_R}
	=
	\sum_{k = 0}^{\np} \binom{N_R}{k} t^k,
\end{equation}
Lastly, we introduce the following definition that will be useful to compute the single-shot estimators we consider in this work:
\begin{definition}[\cite{hornJohnsonMatrixAnalysis2013}]
	\label{def:mixed-determinant-coefficients}
	For two matrices $C, X \in \CC^{d \times d}$ and a formal variable $t$, we define the \emph{mixed determinant coefficients} as the coefficients of the formal polynomial expansion
	\begin{equation}
		\label{eq:mixed-determinant-coefficients-preliminaries}
		\sum_{k = 0}^d d_k(C, X) t^k
		\coloneqq
		\det(C + t X)
		 \,.
	\end{equation}	
\end{definition}
Note that $d_0(C, X) = \det C$, $d_d(C, X) = \det X$, and $d_k(\1_d, X) = e_k(X)$.
In particular, note that, if $C$ is invertible, we have, cf.~\cref{eq:elementary-symmetric-matrix-generating}, $d_k(C, X) = \det(C) e_k(C^{-1} X)$.
Importantly, the coefficients $d_k$ can be computed in polynomial time in $d$.
To see this, recall that a matrix $H \in \CC^{d \times d}$ is \emph{upper Hessenberg} if $H_{i, j} = 0$ for $i > j + 1$.
Then, for $C, X \in \CC^{d \times d}$, there exist unitary matrices $Q, V \in \U(d)$ such that $H = Q^\ad C V$ is upper Hessenberg and $T = Q^\ad X V$ is upper triangular \cite[Sec.~2.4.8.1]{lapackUsersGuide1999}.
\begin{proposition}
	\label{prop:mixed-determinant-computation}
	For any $C, X \in \CC^{d \times d}$, all mixed determinant coefficients $d_k(C, X)$, $0 \leq k \leq d$, can be computed using $\LandauO(d^3)$ operations.
\end{proposition}
\begin{proof}
	Consider the Hessenberg--triangular reduction of $(C, X)$ described above.
	Since $C + t X = Q(H + t T)V^\ad$, we have
	\begin{equation}
		\label{eq:mixed-determinant-hessenberg}
		\det(C + t X)
		=
		\det(Q) \overline{\det(V)} \det(H + t T) \,.
	\end{equation}
	Then, it suffices to compute the coefficients of $\det(H + t T)$.
	First, note that $H + t T$ is upper Hessenberg with subdiagonal entries $H_{j + 1, j}$, because $T$ is upper triangular.
	Next, set $p_k(t) \equiv \det((H + t T)_{[k], [k]})$ for $1 \leq k \leq d$ and $p_0(t)  = 1$.
	Deleting the $i$th row and $k$th column from $(H + t T)_{[k], [k]}$ gives the block upper triangular matrix
	\begin{equation*}
		(H + t T)_{[k] \setminus \{i\}, [k - 1]}
		=
		\left(
		\begin{array}{c|cccc}
			(H + t T)_{[i - 1], [i - 1]} & * & * & \cdots & * \\
			\hline
			0 & H_{i + 1, i} & * & \cdots & * \\
			0 & 0 & H_{i + 2, i + 1} & \cdots & * \\
			\vdots & \vdots & \ddots & \ddots & \vdots \\
			0 & 0 & \cdots & 0 & H_{k, k - 1}
		\end{array}
		\right).
	\end{equation*}
	The leading block has determinant $p_{i - 1}(t)$, while the trailing block is upper triangular, so
	\begin{equation*}
		\det\!\left((H + t T)_{[k] \setminus \{i\}, [k - 1]}\right)
		=
		p_{i - 1}(t) \prod_{j = i}^{k - 1} H_{j + 1, j} \,.
	\end{equation*}
	Expanding $p_k(t)$ along its last column as in~\cite[Chap.~6, Eq.~(57.1)]{wilkinson1965}, therefore, gives 
	\begin{equation}
		\label{eq:mixed-determinant-hessenberg-recurrence}
		\begin{aligned}
			p_k(t)
			&=
			\sum_{i = 1}^k (-1)^{i + k} (H_{i, k} + t T_{i, k}) \det\!\left((H + t T)_{[k] \setminus \{i\}, [k - 1]}\right)
			=
			\sum_{i = 1}^k (-1)^{k - i} (H_{i, k} + t T_{i, k}) \left(\prod_{j = i}^{k - 1} H_{j + 1, j}\right) p_{i - 1}(t) \,.
		\end{aligned}
	\end{equation}
	We store each $p_k(t)$ through its coefficients.
	In the $i$th summand of \eqref{eq:mixed-determinant-hessenberg-recurrence}, forming $\prod_{j = i}^{k - 1} H_{j + 1, j}$ costs $\LandauO(k - i)$ operations.
	Since each entry of $H + t T$ has degree at most one in $t$, we have $\deg p_{i - 1}(t) \leq i - 1$, so multiplying $p_{i - 1}(t)$ by $(H_{i, k} + t T_{i, k}) \prod_{j = i}^{k - 1} H_{j + 1, j}$ and adding the result to the coefficients of $p_k(t)$ requires $\LandauO(i)$ operations.
	Hence, we need $\sum_{i = 1}^k \LandauO((k - i) + i) = \LandauO(k^2)$ operations to compute the coefficients of $p_k(t)$, and those of $p_1(t), \dots, p_d(t)$ cost $\sum_{k = 1}^d \LandauO(k^2) = \LandauO(d^3)$ operations.
	The Hessenberg--triangular reduction, including the construction of $Q$ and $V$, can be computed in time $\LandauO(d^3)$ \cite{molerStewart1973,kagstrom2008lawn198}, and the assertion follows.
\end{proof}

%%% =============================================
\subsection{Reduced density operators}
\label{sec:reduced-density-operators}
%%% =============================================

In this section we collect relevant properties about reduced density operators in fermionic systems that will be used in our derivation.
For $X \in \End(\focksec{\nm}{\np})$ and $0 \leq j \leq \np$, define the map $\gamma_j \colon \End(\focksec{\nm}{\np}) \to \End(\focksec{\nm}{j})$ by \cite{lewin2011geometric}
\begin{equation}
	\label{eq:gamma-reduction-def}
	\gamma_j(X) \coloneqq \binom{\np}{j} \Tr_{j + 1, \ldots, \np}(X) \,.
\end{equation}
In particular, $\gamma_0(X) = \Tr X$, $\gamma_\np(X) = X$, $\Tr \gamma_j(X) = \binom{\np}{j} \Tr X$, and $\gamma_j$ is positive.
For $I, K \in \occset{\nm}{j}$ and $L \in \occset{\nm}{\np - j}$, write $\ket{I \wedge L} = \ket{I} \wedge \ket{L}$, with $\ket{\varnothing} = 1$.
In the occupation basis, $\gamma_j$ has matrix representation
\begin{equation}
	\label{eq:unrestricted-reduction}
	\sandwich{I}{\gamma_j(X)}{K}
	=
	\sum_{L \in \occset{\nm}{\np - j}} \sandwich{I \wedge L}{X}{K \wedge L} \,.
\end{equation}
It follows that its Hilbert--Schmidt adjoint $\gamma_j^\ad$ satisfies \cite{lewin2011geometric}
\begin{equation}
	\label{eq:gamma_j-adjoint}
	\begin{aligned}
		\gamma_j^\ad(\ketbra{I}{K})
		&=
		\sum_{L \in \occset{\nm}{\np - j}} \ketbra{I \wedge L}{K \wedge L}
		=
		\create_I \annihi_K \,,
	\end{aligned}
\end{equation}
where $\create_I = \create_{i_1} \cdots \create_{i_j}$.
In particular,
\begin{equation}
	\label{eq:gamma-occupation-projector}
	\begin{aligned}
		\gamma_j(E_Z)
		&=
		\sum_{\substack{K \subseteq Z \\ \abs{K} = j}} E_K \,,
		\qquad
		\gamma_j^\ad(E_I)
		&=
		\sum_{\substack{Y \in \occset{\nm}{\np} \\ I \subseteq Y}} E_Y
		=
		\prod_{i \in I} \num_i \,.
	\end{aligned}
\end{equation}
Hence,
\begin{equation}
	\label{eq:gamma-adjoint-number}
	\begin{aligned}
		\gamma_j^\ad(\gamma_j(E_R))
		&=
		\sum_{\substack{I \subseteq R \\ \abs{I} = j}} \prod_{i \in I} \num_i
		=
		\binom{N_R}{j} \,.
	\end{aligned}
\end{equation}
Lastly, note that we have the covariance properties
\begin{equation}
	\label{eq:gamma-equivariance}
	\gamma_j \circ \omega_\np^\nm(g)
	=
	\omega_j^\nm(g) \circ \gamma_j \,,
	\qquad
	\gamma_j^\ad \circ \omega_j^\nm(g)
	=
	\omega_\np^\nm(g) \circ \gamma_j^\ad \,.
\end{equation}
Indeed, let $g \in \U(\nm)$ and $X \in \End(\focksec{\nm}{\np})$.
Then,
\begin{equation}
	\begin{aligned}
		\gamma_j \circ \omega_\np^\nm(g)(X)
		&=
		\binom{\np}{j} \Tr_{j + 1, \ldots, \np}\!\left[\tau_\np^\nm(g) X \tau_\np^\nm(g)^\ad\right] \\
		&=
		\binom{\np}{j} \tau_j^\nm(g) \Tr_{j + 1, \ldots, \np}\!\left[(\1 \otimes \tau_{\np - j}^\nm(g)) X (\1 \otimes \tau_{\np - j}^\nm(g)^\ad)\right] \tau_j^\nm(g)^\ad \\
		&=
		\tau_j^\nm(g) \gamma_j(X) \tau_j^\nm(g)^\ad \,.
	\end{aligned}
\end{equation}

%%% =======================================================
\subsection{Complex Gaussian matrices and Wick polynomials}
\label{sec:complex-gaussian-wick}
%\label{sec:shadows_passive_fermions}
%%% =======================================================

\begin{definition}[{\citealp[Def.~5.1,5.2]{haagerup2003complexgaussian}}]
	\label{def:grm-ensemble}
	For $p, q \in \NN \setminus \{0\}$, the ensemble of \acp{GRM}, denoted with $\GRM(p, q, 1)$, is the class of complex $p \times q$ random matrices $G$ such that each matrix element is independently drawn from a Gaussian distribution 
	$p_{G_{i j}}(z) = \frac{1}{\pi} \exp(-\abs{z}^2), \, z \in \CC$ with respect to the Lebesgue measure $d\Re z \, d\Im z$ on $\CC$.
	The \emph{complex Wishart ensemble} is the family of random matrices $W = G^\ad G$, where $G \in \GRM(p, q, 1)$.
\end{definition}
Let $G \in \GRM(p, q, 1)$ and consider the Gaussian
\begin{equation}
	\label{eq:ideal-gaussian-distribution}
	p_G(X)
	=
	\prod_{i = 1}^{p} \prod_{\alpha = 1}^q \frac{1}{\pi} \exp(-\abs{X_{i\alpha}}^2)
	=
	\frac{1}{\pi^{p q}} \exp[-\Tr(X^\ad X)] \,.
\end{equation}
Let $dX = \prod_{i = 1}^{p} \prod_{\alpha = 1}^q d\Re X_{i\alpha} \, d\Im X_{i\alpha}$.
For every $f \in L^1(\CC^{p \times q}, p_G(X)dX)$, we denote with $\EE_G$ the expectation value
\begin{equation}
	\label{eq:ideal-gaussian-expectation}
	\begin{aligned}
		\EE_G[f(G)]
		\coloneqq
		\int_{\CC^{p \times q}} dX\, f(X) \, p_G(X)
		\,,
	\end{aligned}
\end{equation}
Note that, by definition, $p_G(g X h) = p_G(X)$ for any $g \in \U(p)$ and $h \in \U(q)$, and $p_{G^T}(X^T) = p_G(X)$.
Let $P(G)$ and $Q(G)$ be polynomials with complex coefficients in the entries of $G$ and their complex conjugates.
We set
\begin{equation}
	\langle P, Q \rangle_G \coloneqq \EE_G[\overline{P(G)} Q(G)] \,,
\end{equation}
which defines an inner product in the space of polynomials.
We use $\norm{P}_{G, 2}^2 \coloneqq \langle P, P \rangle_G$ to denote the induced (squared) norm.
For one standard complex Gaussian variable $z$, the monomials $\{z^a\}_{a \geq 0}$ form an orthogonal basis in the space of holomorphic polynomials.
In particular, $\EE[\overline{z^a} z^b] = \delta_{a, b} a!$ for $a, b \in \NN$~\cite[Sec.~1.4]{mingo2017freeprobabilityrandommatrices}.

Next, note that the following useful formula holds:
Let $0 \leq \ell, \ell' \leq \min(p, q)$.
For $S \in \occset{p}{\ell}$, $T \in \occset{p}{\ell'}$, $J \in \occset{q}{\ell}$ and $K \in \occset{q}{\ell'}$, we have, see also \cite{Han26SpectralRadius},
\begin{equation}
	\label{eq:ideal-gaussian-minor-inner-product}
	\EE_G\!\left[\overline{\det G_{S, J}} \det G_{T, K}\right]
	=
	\ell! \, \delta_{S, T} \delta_{J, K} \,.
\end{equation}
In fact, suppose $J \neq K$ first, and choose $k$ belonging to exactly one of the two index sets $J$ and $K$.
Let $G'$ be obtained from $G$ by multiplying its $k$-th column by $-1$.
By the invariance of $p_G$ \eqref{eq:ideal-gaussian-distribution} under this transformation, we have
\begin{equation}
	\begin{aligned}
		\EE_G\!\left[\overline{\det G_{S, J}} \det G_{T, K}\right]
		&=
		\EE_G\!\left[\overline{\det G'_{S, J}} \det G'_{T, K}\right]
		=
		-\EE_G\!\left[\overline{\det G_{S, J}} \det G_{T, K}\right]
		=
		0 \,.
	\end{aligned}
\end{equation}
If $J = K$, then $\ell = \ell'$.
Let $\mathfrak S_\ell$ be the symmetric group of $\ell$ elements.
By the Leibniz formula and independence of the columns of $G$, we have
\begin{equation}
	\begin{aligned}
		\EE_G\!\left[\overline{\det G_{S, J}} \det G_{T, J}\right]
		&=
		\sum_{\sigma, \pi \in \mathfrak S_\ell} \operatorname{sgn}(\sigma) \operatorname{sgn}(\pi) \EE_G\!\left[\prod_{a = 1}^\ell \overline{G_{s_{\sigma(a)}, j_a}} G_{t_{\pi(a)}, j_a}\right] \\
		&=
		\sum_{\sigma, \pi \in \mathfrak S_\ell} \operatorname{sgn}(\sigma) \operatorname{sgn}(\pi) \prod_{a = 1}^\ell \EE_G\!\left[\overline{G_{s_{\sigma(a)}, j_a}} G_{t_{\pi(a)}, j_a}\right] \\
		&=
		\sum_{\sigma, \pi \in \mathfrak S_\ell} \operatorname{sgn}(\sigma) \operatorname{sgn}(\pi) \prod_{a = 1}^\ell \delta_{s_{\sigma(a)}, t_{\pi(a)}} \\
		&=
		\delta_{S, T} \sum_{\sigma \in \mathfrak S_\ell} \operatorname{sgn}(\sigma)^2 \\
		&=
		\ell! \, \delta_{S, T} \,,
	\end{aligned}
\end{equation}
where we used $\EE_G[\overline{G_{i, j}} G_{k, j}] = \delta_{i, k}$.

Next, we consider Wick ordering of polynomials \cite{knowles2025bosonsfields} in standard complex Gaussian variables.
\begin{definition}
	\label{def:wick-ordering}
	Let $\Delta \coloneqq \sum_{i = 1}^p \sum_{\alpha = 1}^q \partial_{X_{i\alpha}} \partial_{\overline{X_{i\alpha}}}$.
	The \emph{Wick ordering} of a polynomial $P$ is
	\begin{equation}
		\normalord{P}
		\coloneqq
		\exp(-\Delta) P
		=
		\sum_{k \geq 0} \frac{(-1)^k}{k!} \Delta^k P \,.
	\end{equation}
\end{definition}
Let $z$ be a standard complex Gaussian variable and let $a, b, c, d$ be nonnegative integers.
Note that, differentiating term-by-term, for $0 \leq \ell \leq \min(a, b)$,
\begin{equation}
	\begin{aligned}
		\normalord{z^a \bar z^b}
		&=
		\e^{-\partial_z \partial_{\bar z}} (z^a \bar z^b)
		=
		\sum_{\ell = 0}^{\min(a, b)} \frac{(-1)^\ell a! b!}{\ell! (a - \ell)! (b - \ell)!} \, z^{a - \ell} \bar z^{b - \ell} \,.
	\end{aligned}
\end{equation}
In particular, since $\normalord{z^a \bar z^b}$ is a complex Hermite polynomial,
%Hence, 
we have $\EE_G \left[ \overline{\normalord{z^a \overline z^{\,b}}} \, \normalord{z^c \overline z^{\,d}} \right] = \delta_{a, c} \delta_{b, d} \, a! b!$ \cite[Eq.~1.8]{ismail2015complexhermite}.
Then, it follows
\begin{equation}
	\begin{aligned}
		\innerp{\normalord{z^a \bar z^b}}{\normalord{z^c \bar z^d}}_G
		&=
		\innerp{z^a}{z^c}_G \, \innerp{z^d}{z^b}_G
		=
		\delta_{a, c} \delta_{b, d} \, a! b! \,.
	\end{aligned}
\end{equation}
Since the derivatives in $\Delta$ commute, we have $\normalord{\prod_{i = 1}^p \prod_{\alpha = 1}^q z_{i\alpha}^{a_{i\alpha}} \overline{z_{i\alpha}}^{b_{i\alpha}}} = \prod_{i = 1}^p \prod_{\alpha = 1}^q \normalord{z_{i\alpha}^{a_{i\alpha}} \overline{z_{i\alpha}}^{b_{i\alpha}}}$ and, for holomorphic polynomials $P, Q, R, S$ in the (independent) entries of $G$,
\begin{equation}
	\label{eq:ideal-wick-isometry}
	\innerp{\normalord{P \overline Q}}{\normalord{R \overline S}}_G
	=
	\innerp{P}{R}_G \, \innerp{S}{Q}_G \,.
\end{equation}
In particular, homogeneous Wick-ordered polynomials are orthogonal if they have different degree.
Next, for $a \in \NN$ and $b \in \NN \setminus \{0\}$, the recurrence \cite[Remark~3.3]{ghanmi2008generalizedcomplexhermite} yields
\begin{equation}
	\begin{aligned}
		z \normalord{z^a \bar z^b}
		&=
		\normalord{z^{a + 1} \bar z^b} + b \normalord{z^a \bar z^{b - 1}}
		=
		\normalord{z^{a + 1} \bar z^b} + \normalord{\partial_{\bar z}(z^a \bar z^b)} \,,
	\end{aligned}
\end{equation}
while, for $b = 0$, we have $z \normalord{z^a} = \normalord{z^{a + 1}}$ and $\partial_{\bar z} z^a = 0$.
Let $P = z_{i\alpha}^a \overline{z_{i\alpha}}^b Q$, where $Q$ is a monomial in the remaining variables and their complex conjugates.
Then,
\begin{equation}
	\begin{aligned}
		z_{i\alpha} \normalord{P}
		&=
		z_{i\alpha} \normalord{z_{i\alpha}^a \overline{z_{i\alpha}}^b} \normalord{Q}
		=
		\left(\normalord{z_{i\alpha}^{a + 1} \overline{z_{i\alpha}}^b} + \normalord{\partial_{\overline{z_{i\alpha}}}(z_{i\alpha}^a \overline{z_{i\alpha}}^b)}\right) \normalord{Q}
		=
		\normalord{z_{i\alpha} P} + \normalord{\partial_{\overline{z_{i\alpha}}} P} \,.
	\end{aligned}
\end{equation}
By linearity, for any polynomial $P$ in the entries of $G$ and their complex conjugates,
\begin{equation}
	\label{eq:ideal-wick-coordinate-product}
	G_{ij} \normalord{P}
	=
	\normalord{G_{ij} P} + \normalord{\partial_{\overline{G_{ij}}} P} \,.
\end{equation}
\begin{lemma}
	Let $H \in \GRM(p + 1, q, 1)$ and consider the Wishart-distributed matrix $W_* = H^\ad H \in \CC^{q \times q}$.
	Then, for any $X \in \CC^{q \times q}$, and for $ 0 \leq \ell \leq q$, we have
	\begin{equation}
		\label{eq:ideal-radial-elementary-symmetric}
		\EE_* e_\ell(W_*^{1/2} X W_*^{1/2})
		=
		\ell! \binom{p+1}{\ell} e_\ell(X) \,,
	\end{equation}
	where $\EE_*$ denotes the expectation value with respect to $W_*$.
\end{lemma}
\begin{proof}
	For $J, K \in \occset{q}{\ell}$, observe that $\left(\EE_* \bigwedge^\ell W_*\right)_{J, K} = \sandwich{J}{\EE_* \bigwedge^\ell W_*}{K} = \EE_* \det (W_*)_{J, K}$.
	Then, by \cref{eq:cauchy-binet-minors,eq:ideal-gaussian-minor-inner-product}, we have
	\begin{equation}
		\begin{aligned}
			\EE_* \det\left((W_*)_{J, K}\right)
			&=
			\EE_H \det\left((H^\ad H)_{J, K}\right)
			=
			\sum_{I \in \occset{p + 1}{\ell}} \EE_H\!\left[\overline{\det H_{I, J}} \det H_{I, K}\right]
			=
			\sum_{I \in \occset{p + 1}{\ell}} \ell! \, \delta_{J, K}
			=
			\ell! \binom{p + 1}{\ell} \delta_{J, K} \,.
		\end{aligned}
	\end{equation}
	Hence,
	\begin{equation}
		\label{eq:ideal-radial-exterior}
		\EE_* \bigwedge^\ell W_*
		=
		\ell! \binom{p + 1}{\ell} \, \1_{\focksec{q}{\ell}} \,.
	\end{equation}
	Then, since $e_\ell(X) = \Tr(\bigwedge^\ell X)$, we have by \cref{eq:elementary-symmetric-exterior-product}
	\begin{equation}
		\begin{aligned}
			\EE_* e_\ell(W_*^{1/2} X W_*^{1/2})
			&=
			\EE_* \Tr\!\left[\left(\bigwedge^\ell W_*^{1/2}\right)\left(\bigwedge^\ell X\right)\left(\bigwedge^\ell W_*^{1/2}\right)\right] \\
			&=
			\EE_* \Tr\!\left[\left(\bigwedge^\ell X\right)\left(\bigwedge^\ell W_*\right)\right] \\
			&=
			\ell! \binom{p + 1}{\ell} \Tr\!\left(\bigwedge^\ell X\right) \\
			&=
			\ell! \binom{p + 1}{\ell} e_\ell(X).
		\end{aligned}
	\end{equation}	
\end{proof}
For $X = [X_1, \dots, X_q] \in \CC^{p \times q}$ and $Y \in \focksec{p}{q}$, define the holomorphic polynomial
\begin{equation}
	\label{eq:h-overlap-poly}
	\begin{aligned}
		h_Y(X)
		\coloneqq
		\braket{Y}{X_1 \wedge \cdots \wedge X_q}
		=
		\sum_{S \in \occset{p}{q}} \det \left( X_{S, [q]} \right) \braket{Y}{S} 
		\, .
	\end{aligned}
\end{equation}
Note that, for $q \leq p$ and by \cite[Proposition~5.3]{haagerup2003complexgaussian}, for every nonnegative measurable function $v$ defined on the space of the positive definite Hermitian $q \times q$ matrices,
\begin{equation}
	\label{eq:ideal-radial-bias}
	\EE_*[v(W_*)]
	=
	\frac{\EE_G[\det W \, v(W)]}{\EE_G \det W}
	=
	\frac{1}{q!} \binom{p}{q}^{-1} \EE_G[\det W \, v(W)] \,,
\end{equation}
where $\EE_G \det W = \EE_G \det(G^\ad G) = \EE_G \,  e_q(G^\ad G) = q! \binom{p}{q}$ by \cref{eq:elementary-symmetric-gram-minors,eq:ideal-gaussian-minor-inner-product}.
The following result will be used to bound the second moments of the single-shot estimators we introduced in the main text:
\begin{proposition}
	\label{prop:ideal-weighted-gaussian-transfer}
	Let $1 \leq q \leq p$, and let $H \in \GRM(p + 1, q, 1)$, with $G \in \GRM(p, q, 1)$, $W_* = H^\ad H$, and $\EE_*$ as above.
	For every $Y \in \focksec{p}{q}$ and every nonnegative measurable function $f : \CC^{p \times q} \to [0, \infty]$, we have
	\begin{equation}
		\label{eq:ideal-weighted-gaussian-transfer}
		\EE_G[\abs{h_Y(G)}^2 f(G)]
		=
		q! \binom{p}{q} \int_{\U(p)} du\, \EE_*\!\left[\abs{h_Y(u_{[p], [q]})}^2 f(u_{[p], [q]} W_*^{1/2})\right] \,.
	\end{equation}
\end{proposition}
\begin{proof}
	Let $f$ be nonnegative, and set $W \equiv G^\ad G$.
	Note that $\det G_{[q], [q]}$ is non-zero almost surely.
	Hence, $\rank G = q$, $W$ is positive definite, and $(G W^{-1/2})^\ad G W^{-1/2} = \1_q$ almost surely.
	For each fixed $G$ of rank $q$, choose $V \in \U(p)$ whose first $q$ columns are those of $G W^{-1/2}$.
	Then $G = V_{[p], [q]} W^{1/2}$, and right invariance of the Haar measure yields
	\begin{equation}
		\begin{aligned}
			\int_{\U(p)} du\, f(u G)
            &=
            \int_{\U(p)} du\, f(u V_{[p], [q]} W^{1/2})
			=
			\int_{\U(p)} du\, f((u V)_{[p], [q]} W^{1/2})
			=
			\int_{\U(p)} du\, f(u_{[p], [q]} W^{1/2}).
		\end{aligned}
	\end{equation}
	Thus, by Tonelli's theorem and left-invariance of $p_G$,
	\begin{equation}
		\label{eq:ideal-gaussian-haar-integral}
		\begin{aligned}
			\EE_G[f(G)]
			=
			\int_{\U(p)} du\, \EE_G[f(G)]
			=
			\EE_G\!\left[\int_{\U(p)} du\, f(u G)\right]
			=
			\int_{\U(p)} du\, \EE_G[f(u_{[p], [q]} W^{1/2})] \,.
		\end{aligned}
	\end{equation}
	By the definition of $h_Y$ \eqref{eq:h-overlap-poly} and multiplicativity of the determinant,
	\begin{equation}
		\label{eq:ideal-gaussian-polar}
		\begin{aligned}
			h_Y(u_{[p], [q]} W^{1/2})
			&=
			\sum_{S \in \occset{p}{q}} \det\!\left(u_{S, [q]} W^{1/2}\right) \braket{Y}{S}
			=
			\det(W^{1/2}) \sum_{S \in \occset{p}{q}} \det\!\left(u_{S, [q]}\right) \braket{Y}{S}
			=
			\sqrt{\det W} \, h_Y(u_{[p], [q]}) \,.
		\end{aligned}
	\end{equation}
	Therefore, the latter two equations, together with, \cref{eq:ideal-radial-bias} imply
	\begin{equation}
		\begin{aligned}
			\EE_G[\abs{h_Y(G)}^2 f(G)]
			&=
			\int_{\U(p)} du\, \EE_G[\abs{h_Y(u_{[p], [q]} W^{1/2})}^2 f(u_{[p], [q]} W^{1/2})] \\
			&=
			\int_{\U(p)} du\, \EE_G[\det W \, \abs{h_Y(u_{[p], [q]})}^2 f(u_{[p], [q]} W^{1/2})] \\
			&=
			q! \binom{p}{q} \int_{\U(p)} du\, \EE_*[\abs{h_Y(u_{[p], [q]})}^2 f(u_{[p], [q]} W_*^{1/2})].
		\end{aligned}
	\end{equation}
\end{proof}

%%% =============================================
\subsection{Gaussian second moment bounds}
\label{sec:gaussian-second-moment-bounds}
%%% =============================================

In this section, we prove two technical lemmas on Gaussian matrices that will be used to bound the second moment of the single-shot estimator in \cref{sec:second-moment-overlap}.

Let $G \in \GRM(\nm, \np, 1)$.
For the columns $G_1, \ldots, G_\np$ of $G$ and $J \in \occset{\np}{s}$, with $s = 0, \dots, \np$, set $\ket{G_J} \equiv G_{j_1} \wedge \cdots \wedge G_{j_s}$ and let $G_J = [G_{j_1}, \ldots, G_{j_s}]$ be the corresponding submatrix of $G$.
In particular, $\ket{G} = \ket{G_1} \wedge \dots \wedge \ket{G_\np}$ and, by convention, $\ket{G_\varnothing} = 1$.
We will need the following technical result:
\begin{lemma}
	\label{lem:unrestricted-tensor-multiplication}
	Let $0 \leq j \leq \np$ and $J \in \occset{\np}{\np - j}$.
	For every $\Xi \in \focksec{\nm}{\np} \otimes \focksec{\nm}{\np - j}$, we have
	\begin{equation}
		\label{eq:unrestricted-tensor-multiplication}
		\EE_G \abs{\bra{\Xi} \left( \ket{G_R} \otimes \ket{G_J} \right)}^2
%		\EE_G \abs{\braket{\Xi}{G_{R} \otimes G_J}}^2
		\leq
		\np! (\np - j)! \frac{\np + 1}{j + 1} \norm{\Xi}^2.
	\end{equation}
\end{lemma}
\begin{proof}
	By invariance of $G$ under column permutations, it suffices to take $J = [\np - j]$.
	Note that $\ket{R} \otimes \ket{[\np - j]}$ is a highest-weight vector in the $\GL(\nm, \CC)$-representation $\focksec{\nm}{\np} \otimes \focksec{\nm}{\np - j}$, which gives, by the theorem of the highest weight, an irreducible subrepresentation $\mathcal W$ for $\mathrm{SL}(\nm, \CC)$ \cite[Prop.~14.13]{fulton1991representation}.
	The latter extends to an \ac{irrep} of $\GL(\nm, \CC)$ and, by the unitary trick, its restriction to $\U(\nm)$ is irreducible \cite[Sec.~9.3]{fulton1991representation}.
	When $G$ has full column rank, its columns extend to a basis of $\CC^\nm$, so $\ket{G_{R}} \otimes \ket{G_{[\np-j]}}$ lies in the $\GL(\nm, \CC)$-orbit of $\ket{R} \otimes \ket{[\np-j]}$.
	Otherwise, $\ket{G_{R}} \otimes \ket{G_{[\np-j]}} = 0$.
	Consequently, $\ran\!\left( \EE_G\!\left[\ketbra{G_{R}}{G_{R}} \otimes \ketbra{G_{[\np-j]}}{G_{[\np-j]}}\right] \right) \subseteq \mathcal W$.
	Next, note that, for any $g \in \U(\nm)$ and since $\tau_\abs{I}^\nm(g) \ket{G_I} = \ket{(g G)_I}$ for $I \subseteq [\np]$, left-invariance of $p_G$ implies that the operator
	\begin{equation}
		\EE_G\!\left[\ketbra{G_R}{G_R} \otimes \ketbra{G_{[\np - j]}}{G_{[\np - j]}}\right]
		=
		\int_{\CC^{\nm \times \np}} \left(\ketbra{X_R}{X_R} \otimes \ketbra{X_J}{X_J}\right) p_G(X) \, dX \,.
	\end{equation}
	commutes with $\left( \tau_\np^\nm \otimes \tau_{\np-j}^\nm \right)(g)$.
	Therefore, by Schur's lemma, we have
	\begin{equation}
		\EE_G\!\left[\ketbra{G_{R}}{G_{R}} \otimes \ketbra{G_{[\np-j]}}{G_{[\np-j]}}\right] = c \, P_{\mathcal W} \,, \qquad
		c \coloneqq
		\EE_G \left[ \abs{ \braket{R}{G_R} }^2 \abs{ \braket{[\np-j]}{G_{[\np-j]}} }^2 \right] ,
	\end{equation}
	which implies $\EE_G\!\left[\abs{\bra{\Xi}\left(\ket{G_R} \otimes \ket{G_{[\np - j]}}\right)}^2\right] \leq c \norm{\Xi}^2$, so it is sufficient to bound $c$.
	For this purpose, set for simplicity $G^{(R)} \equiv G_{R, R} \in \GRM(\np, \np, 1)$, and let $W = (G^{(R)})^\ad G^{(R)}$ and $H \in \GRM(\np + 1, \np, 1)$.
	Recall that $G^{(R)}$ is left invariant under $u \in \U(\np)$, cf.~\cref{eq:ideal-gaussian-distribution}, and note that $\abs{\det(u G^{(R)})} = \abs{\det G^{(R)}}$.
	Then, by Haar invariance,
	\begin{equation}
		\label{eq:ideal-tilted-minor}
		\begin{aligned}
			c
			%				&=
			%				\EE_G\!\left[\abs{\det G^{(R)}}^2 \abs{\braket{[\np - j]}{G^{(R)}_{[\np - j]}}}^2\right] \\
			&=
			\EE_G\!\left[\abs{\det G^{(R)}}^2 \int_{\U(\np)} du \, \abs{\bra{[\np - j]} \tau_{\np - j}^{\np}(u) \ket{G^{(R)}_{[\np - j]}}}^2\right] \\
			&=
			\binom{\np}{\np - j}^{-1} \EE_G\!\left[\abs{\det G^{(R)}}^2 \braket{G^{(R)}_{[\np - j]}}{G^{(R)}_{[\np - j]}}\right] \\
			&=
			\binom{\np}{\np - j}^{-1} \EE_G\!\left[\det W \, \det\!\left(W_{[\np - j], [\np - j]}\right)\right] \\
			&=
			\binom{\np}{\np - j}^{-1} \np! \, \EE_H\!\left[\det\!\left((H^\ad H)_{[\np - j], [\np - j]}\right)\right] \\
			&=
			\np! \, (\np - j)! \frac{\binom{\np + 1}{\np - j}}{\binom{\np}{\np - j}} \\
			&=
			\np! \, (\np - j)! \frac{\np + 1}{j + 1}.
			\end{aligned}
		\end{equation}
		The second equality follows from \cref{eq:passive-schur-average}.
		The third follows from \cref{eq:cauchy-binet-minors}.
		The expectation over $H$ follows from \cref{eq:ideal-radial-bias}.
		The last steps are a consequence of \cref{eq:exterior-power-matrix-entries,eq:ideal-radial-exterior}.
\end{proof}
For $K \in \occset{\np}{j}$, $J = R \setminus K$, and $b \in [\nm]^j$, let $\partial_{b, K} \coloneqq \prod_{a = 1}^j \partial_{G_{b_a, k_a}}$.
Given the single-particle basis $\{\ket{r}\} \subseteq \CC^\nm$, let $G_\ell = \sum_{r = 1}^{\nm} G_{r, \ell} \ket{r}$, so that $\partial_{G_{b_a, k_a}} G_\ell = \delta_{\ell, k_a} \ket{b_a}$.
By multilinearity,
\begin{equation}
	\partial_{G_{b_a, k_a}} \ket{G}
	=
	G_1 \wedge \cdots \wedge G_{k_a - 1} \wedge \ket{b_a} \wedge G_{k_a + 1} \wedge \cdots \wedge G_\np.
\end{equation}
Then, we apply $\partial_{b, K}$ to $\ket{G}$.
After differentiation, we rearrange the outcome so that $\ket{b_1}, \ldots, \ket{b_j}$ appear to the front in such order.
Of the $(k_a - 1)$ positions before $k_a$, exactly $a - 1$ belong to $K$, so $\ket{b_a}$ crosses $k_a - a$ columns from $J$.
Thus,
\begin{equation}
	\label{eq:column-wedge-derivative}
	\begin{aligned}
		\partial_{b, K} \ket{G}
		&=
		\left(\prod_{a = 1}^j \prod_{\substack{\ell \in J \\ \ell < k_a}} (-1)\right) \ket{b_1} \wedge \cdots \wedge \ket{b_j} \wedge \ket{G_J} \\
		&=
		\left(\prod_{a = 1}^j (-1)^{k_a - a}\right) \ket{b_1} \wedge \cdots \wedge \ket{b_j} \wedge \ket{G_J} \\
		&=
		(-1)^{\sum_{a = 1}^j (k_a - a)} \ket{b_1} \wedge \cdots \wedge \ket{b_j} \wedge \ket{G_J}.
	\end{aligned}
\end{equation}
Note that two derivatives in the same column give zero.
Next, for $A \in \End(\focksec{\nm}{\np})$, define
\begin{equation}
	\label{eq:ideal-wick-operator}
	F_A(G)
	\coloneqq
	\normalord{\sandwich{G}{A}{G}}.
\end{equation}
\begin{lemma}
	\label{lem:unrestricted-weighted-wick}
	Let $\gamma_j$ be as defined in \cref{eq:gamma-reduction-def}.
	For every $A \in \End(\focksec{\nm}{\np})$ and every unit vector $\ket{\psi} \in \focksec{\nm}{\np}$, the polynomial $h_\psi$ \eqref{eq:h-overlap-poly} satisfies
	\begin{equation}
		\label{eq:unrestricted-weighted-wick}
		\frac{\norm{h_\psi F_A}_{G, 2}^2}{(\np!)^3}
		\leq
		(\np + 1) \sum_{j = 0}^\np \frac{\norm{\gamma_j(A A^\ad)}_{\mathrm{op}}}{j + 1}.
	\end{equation}
\end{lemma}
\begin{proof}
	Note that \cref{eq:ideal-wick-operator} can be written as
	\begin{equation}
	\label{eq:wick-occupation-expansion}
		\begin{aligned}
			F_A(G)
			&=
			\sum_{S \in \occset{\nm}{\np}} \normalord{\braket{G}{S} \, \sandwich{S}{A}{G}}
			=
			\sum_{S \in \occset{\nm}{\np}} \normalord{h_{A^\ad \ket{S}}(G) \, \overline{h_S(G)}},
		\end{aligned}
	\end{equation}
	where $h_{(\cdot)}$ is defined in \cref{eq:h-overlap-poly} .
	Let $P, Q$ be holomorphic polynomials and set $(\partial_{\overline G})_{r, k} \coloneqq \partial_{\overline{G_{r, k}}}$.
	Note that $\partial_{\overline{G_{r, k}}} G_{s, \ell} = 0$ and $\partial_{\overline{G_{r, k}}} P = 0$ for every $r, s \in [\nm]$ and $k, \ell \in R$.
	Fix $(i_1, \ldots, i_\np) \in [\nm]^\np$.
	Applying \cref{eq:ideal-wick-coordinate-product} factor by factor, we obtain
	\begin{equation}
		\label{eq:wick-monomial-columns}
		\begin{aligned}
			\left(\prod_{k \in R} G_{i_k, k}\right) \normalord{P \overline Q}
			&=
			\left(\prod_{k = 2}^\np G_{i_k, k}\right) \normalord{\left(G_{i_1, 1} + \partial_{\overline{G_{i_1, 1}}}\right) (P \overline Q)}
			=
			\normalord{\left[\prod_{k \in R} \left(G_{i_k, k} + \partial_{\overline{G_{i_k, k}}}\right)\right] (P \overline Q)}.
		\end{aligned}
	\end{equation}
	Since $h_\psi(G)$ is a linear combination of such monomials, linearity and holomorphicity of $P$ imply
	\begin{equation}
		\label{eq:wick-polynomial-product}
		\begin{aligned}
			h_\psi(G) \normalord{P \overline Q}
			&=
			\normalord{h_\psi(G + \partial_{\overline G}) (P \overline Q)}
			=
			\normalord{P \, h_\psi(G + \partial_{\overline G}) \overline Q}.
		\end{aligned}
	\end{equation}
	Next, let $X = [X_1, \ldots, X_\np] \in \CC^{\nm \times \np}$ and write its columns in the single-particle orthonormal basis $\{\ket{r}\}_{r = 1}^\nm$ of $\CC^\nm$, namely, $\ket{X_k} = \sum_{r = 1}^\nm X_{r, k} \ket{r}$.
	By \cref{eq:h-overlap-poly}, $h_\psi$ is multilinear in the columns of $G$.
	In particular, by \cref{eq:column-wedge-derivative},
	\begin{equation*}
		\begin{aligned}
			h_\psi(G_1 + X_1, G_2, \ldots, G_\np)
			&=
			h_\psi(G) + \bra{\psi} \bigl(\ket{X_1} \wedge \ket{G_2} \wedge \cdots \wedge \ket{G_\np}\bigr) \\
			&=
			h_\psi(G) + \sum_{r = 1}^\nm X_{r, 1} \bra{\psi} \bigl(\ket{r} \wedge \ket{G_2} \wedge \cdots \wedge \ket{G_\np}\bigr) \\
			&=
			h_\psi(G) + \sum_{r = 1}^\nm X_{r, 1} \bra{\psi} \bigl(\partial_{G_{r, 1}} \ket{G}\bigr) .
		\end{aligned}
	\end{equation*}
	Applying the same argument to each column, we obtain
	\begin{equation}
		\label{eq:wick-column-shift}
		\begin{aligned}
			h_\psi(G + X)
			&=
			h_\psi(G_1 + X_1, \ldots, G_\np + X_\np) \\
			&=
			\left[\prod_{k \in R} \left(1 + \sum_{r = 1}^\nm X_{r, k} \partial_{G_{r, k}}\right)\right] h_\psi(G) \\
			&=
			\sum_{K \subseteq R} \sum_{b \in [\nm]^{\abs{K}}} (\partial_{b, K} h_\psi)(G) \prod_{a = 1}^{\abs{K}} X_{b_a, k_a}.
		\end{aligned}
	\end{equation}
	Hence,
	\begin{equation}
		\label{eq:wick-overlap-derivatives}
		\begin{aligned}
			h_\psi(G + \partial_{\overline G}) \overline Q
			&=
			\sum_{K \subseteq R} \sum_{b \in [\nm]^{\abs{K}}} (\partial_{b, K} h_\psi) \left(\prod_{a = 1}^{\abs{K}} \partial_{\overline{G_{b_a, k_a}}}\right) \overline Q
			=
			\sum_{K \subseteq R} \sum_{b \in [\nm]^{\abs{K}}} (\partial_{b, K} h_\psi) \, \overline{\partial_{b, K} Q},
		\end{aligned}
	\end{equation}
	where the last equality follows from the Wirtinger identity $\partial_{\overline{G_{r, k}}} \overline Q = \overline{\partial_{G_{r, k}} Q}$.
	Multiplying \cref{eq:wick-occupation-expansion} by $h_\psi$, and applying \cref{eq:wick-polynomial-product,eq:wick-overlap-derivatives} to each summand, yields
	\begin{equation}
		h_\psi F_A
		=
		\sum_{K \subseteq R} \sum_{b \in [\nm]^{\abs{K}}} \sum_{S \in \occset{\nm}{\np}} \normalord{(\partial_{b, K} h_\psi) \, h_{A^\ad \ket{S}} \, \overline{\partial_{b, K} h_S}}.
	\end{equation}
	Recall that \cref{eq:column-wedge-derivative} implies $\partial_{b, K} h_\psi = 0$ if two entries of $b$ coincide.
	Otherwise, we can always write $b_a = r_{\pi(a)}$ for a tuple $I = (r_1, \ldots, r_{\abs{K}}) \in \occset{\nm}{\abs{K}}$ and a permutation $\pi \in \mathfrak S_{\abs{K}}$.
	Then, by antisymmetry,
	\begin{equation}
		\begin{aligned}
			(\partial_{b, K} h_\psi)(G)
			=
			\bra{\psi} \bigl(\partial_{b, K} \ket{G}\bigr)
			&=
			(-1)^{\sum_{a = 1}^{\abs{K}} (k_a - a)} \bra{\psi} \bigl(\ket{b_1} \wedge \cdots \wedge \ket{b_{\abs{K}}} \wedge \ket{G_J}\bigr) \\
			&=
			(-1)^{\sum_{a = 1}^{\abs{K}} (k_a - a)} \operatorname{sgn}(\pi) \braket{\psi}{I \wedge G_J}.
		\end{aligned}
	\end{equation}
	In particular, note that $\sum_{\pi \in \mathfrak S_{\abs{K}}} \left[(-1)^{\sum_{a = 1}^{\abs{K}} (k_a - a)} \operatorname{sgn}(\pi)\right]^2 = \abs{K}!$.
	Next, write $\create_i \ket{\psi} = \ket{i} \wedge \ket{\psi}$~\cite[Sec.~1.2]{lewin2011geometric}, and, for $I \in \occset{\nm}{\abs{K}}$ and $\ket{\psi} \in \focksec{\nm}{\np}$, set $\ket{\psi_I} \equiv \annihi_I \ket{\psi}$, so that $\braket{\psi}{I \wedge G_J} = \sandwich{\psi}{\annihi_I^\ad}{G_J} = \braket{\psi_I}{G_J}$.
	This yields
	\begin{equation}
		\begin{aligned}
			\sum_{b \in [\nm]^{\abs{K}}} \sum_{S \in \occset{\nm}{\np}} (\partial_{b, K} h_\psi) \, h_{A^\ad \ket{S}} \, \overline{\partial_{b, K} h_S}
			&=
			\abs{K}! \sum_{I \in \occset{\nm}{\abs{K}}} \sum_{S \in \occset{\nm}{\np}} \braket{\psi_I}{G_J} \braket{I \wedge G_J}{S} \sandwich{S}{A}{G} \\
			&=
			\abs{K}! \sum_{I \in \occset{\nm}{\abs{K}}} \braket{\psi_I}{G_J} \sandwich{I \wedge G_J}{A}{G} \\
			&=
			\abs{K}! \sum_{\substack{I \in \occset{\nm}{\abs{K}} \\ L \in \occset{\nm}{\np - \abs{K}}}} \braket{\psi_I}{G_J} \sandwich{I \wedge L}{A}{G} \, \overline{\braket{L}{G_J}} \\
			&=
			\abs{K}! \sum_{L \in \occset{\nm}{\np - \abs{K}}} \braket{\Xi_L(A)}{G \otimes G_J} \, \overline{\braket{L}{G_J}}.
		\end{aligned}
	\end{equation}
	where we defined $\Xi_L(A) \coloneqq \sum_{I \in \occset{\nm}{\abs{K}}} A^\ad \ket{I \wedge L} \otimes \ket{\psi_I}$.
	Therefore, linearity implies
	\begin{equation}
	\label{eq:unrestricted-contraction}
		h_\psi F_A
		=
		\sum_{j = 0}^\np j! \sum_{J \in \occset{\np}{\np - j}} \sum_L \normalord{\braket{\Xi_L(A)}{G \otimes G_J} \, \overline{\braket{L}{G_J}}}.
	\end{equation}
	It follows from \cref{eq:ideal-wick-isometry} that
	\begin{equation}
		\begin{aligned}
			\norm{h_\psi F_A}_{G, 2}^2
			&=
			\sum_{j, j' = 0}^\np j! \, j'! \sum_{\substack{J \in \occset{\np}{\np - j} \\ L \in \occset{\nm}{\np - j}}}
			\sum_{\substack{J' \in \occset{\np}{\np - j'} \\ L' \in \occset{\nm}{\np - j'}}}
			\EE_G\! \left[\overline{\braket{\Xi_L(A)}{G \otimes G_J}} \, \braket{\Xi_{L'}(A)}{G \otimes G_{J'}}\right] \EE_G\! \left[\overline{\braket{L'}{G_{J'}}} \, \braket{L}{G_J}\right].
		\end{aligned}
	\end{equation}
	Observe now that, by \cref{eq:h-overlap-poly,eq:ideal-gaussian-minor-inner-product}, we have $\EE_G\!\left[\overline{\braket{L'}{G_{J'}}} \, \braket{L}{G_J}\right] = (\np - j)! \, \delta_{L, L'} \delta_{J, J'}$.
	Since $J = J'$ implies $j = j'$, we have, by \cref{lem:unrestricted-tensor-multiplication},
	\begin{equation}
	\label{eq:unrestricted-contraction-norm}
		\begin{aligned}
			\norm{h_\psi F_A}_{G, 2}^2
			&=
			\sum_{j = 0}^\np (j!)^2 (\np - j)! \sum_{\substack{J \in \occset{\np}{\np - j} \\ L \in \occset{\nm}{\np - j}}} \EE_G\!\left[\abs{\braket{\Xi_L(A)}{G \otimes G_J}}^2\right] \\
			&\leq
			\sum_{j = 0}^\np (j!)^2 (\np - j)! \sum_{\substack{J \in \occset{\np}{\np - j} \\ L \in \occset{\nm}{\np - j}}} \np! \, (\np - j)! \, \frac{\np + 1}{j + 1} \norm{\Xi_L(A)}^2 \\
			&=
			\sum_{j = 0}^\np (j!)^2 (\np - j)!^2 \binom{\np}{j} \np! \, \frac{\np + 1}{j + 1} \sum_{L \in \occset{\nm}{\np - j}} \norm{\Xi_L(A)}^2 \\
			&=
			(\np!)^3 (\np + 1) \sum_{j = 0}^\np \binom{\np}{j}^{-1} \frac{1}{j+1} \sum_{L \in \occset{\nm}{\np - j}} \norm{\Xi_L(A)}^2.
		\end{aligned}
	\end{equation}
	Lastly, note that, by \cref{eq:unrestricted-reduction},
	\begin{equation}
		\begin{aligned}
			\sum_L \norm{\Xi_L(A)}^2
			&=
			\sum_{I, I', L} \sandwich{I \wedge L}{A A^\ad}{I' \wedge L} \braket{\psi_I}{\psi_{I'}} \\
			&=
			\Tr\!\left[\gamma_j(A A^\ad) \gamma_j(\ketbra{\psi}{\psi})\right] \\
			&\leq
			\norm{\gamma_j(A A^\ad)}_{\mathrm{op}} \Tr \gamma_j(\ketbra{\psi}{\psi}) \\
			&=
			\binom{\np}{j} \norm{\gamma_j(A A^\ad)}_{\mathrm{op}},
		\end{aligned}
	\end{equation}
	where the inequality follows from the fact that $\gamma_j$ is positive and H\"older's inequality~\cite[Eq.~(1.174)]{watrous2018quantum}.
	The last equality follows from \cref{eq:gamma-reduction-def} and $\norm{\psi} = 1$.
\end{proof}

%%% ====================
\subsection{Gaussian representation of single-shot estimators}
\label{sec:gaussian-repr-shadow-estimator}
%%% ====================

We are now ready to write the single-shot shadow estimator using the formalism introduced in \cref{sec:complex-gaussian-wick}.
For convenience, we state the result for general operators, and we assume $\np \leq \nm / 2$ for simplicity.
For a given $O \in \End \left( \focksec{\nm}{\np} \right)$, consider the single-shot estimator $o(g, Z) \coloneqq \osandwich{O^\ad}{\frameop^{-1} \omega(g)^\ad}{E_Z}$.
For a classical snapshot $(g, Z)$, we set $(g^\ad)_{[\nm], z_j} = g^\ad \ket{z_j}$ for $j \in R$, so that
\begin{equation}
	\label{eq:Q-poly-def}
	(g^\ad)_{[\nm], z_1} \wedge \cdots \wedge (g^\ad)_{[\nm], z_\np}
	=
	\tau(g)^\ad \ket{Z} \,.
\end{equation}
Let $(g^\ad)_{[\nm], Z} = [(g^\ad)_{[\nm], z_1}, \dots, (g^\ad)_{[\nm], z_\np}]$ be the matrix representation of such state.
Then, $g_{Z, [\nm]} (g^\ad)_{[\nm], Z} = \1_\np$, and $\omega(g)^\ad(E_Z) = \ketbra{(g^\ad)_{[\nm], z_1} \wedge \cdots \wedge (g^\ad)_{[\nm], z_\np}}{(g^\ad)_{[\nm], z_1} \wedge \cdots \wedge (g^\ad)_{[\nm], z_\np}}$.
We also consider $G = [G_1, \dots, G_\np] \in \GRM(\nm, \np, 1)$.
For $H\in\GRM(\nm+1,\np,1)$, we consider the Wishart-distributed matrix $W_* = H^\ad H \in \CC^{\np \times \np}$ and set $\EE_* \equiv \EE_{W_*}$.
\begin{lemma}
	\label{lem:ideal-gaussian-estimator}
	With the above notation, for a classical snapshot $(g, Z)$ and $O \in \End \left( \focksec{\nm}{\np} \right)$, we have
	\begin{equation}
		\label{eq:ideal-gaussian-operator-estimator}
		\begin{aligned}
			o(g, Z)
			=
			\frac{1}{\np!} \EE_* F_{O}((g^\ad)_{[\nm], Z} W_*^{1/2}) \,.
		\end{aligned}
	\end{equation}
\end{lemma}
\begin{proof}
	It is convenient to prove \cref{eq:ideal-gaussian-operator-estimator} for $O = E_R$ first.
	In this case, the single-shot estimator can be written as
	\cite[Eq.~(A17)]{west2026particlepreservingfermionicshadowsmodeindependent}
	\begin{equation}
		\label{eq:ideal-gaussian-fidelity-estimator}
		\begin{aligned}
			E_R(g, Z) =
			\Tr[E_R \frameop^{-1}(\omega(g)^\ad(E_Z))]
			=
			\sum_{\ell = 0}^\np (-1)^{\np - \ell} \frac{\binom{\nm + 1}{\ell}}{\binom{\np}{\ell}} e_\ell(g_{Z, R} (g_{Z, R})^\ad).
		\end{aligned}
	\end{equation}
	Hence, by  \cref{eq:ideal-radial-elementary-symmetric}, we have
	\begin{equation}
		\begin{aligned}
			E_R(g, Z)
			&=
			\sum_{\ell = 0}^\np \frac{(-1)^{\np - \ell}}{\ell! \binom{\np}{\ell}} \EE_* e_\ell(W_*^{1/2} g_{Z, R} (g_{Z, R})^\ad W_*^{1/2})
			=
			\frac{1}{\np!} \EE_* \left[\sum_{\ell = 0}^\np (-1)^{\np - \ell} (\np - \ell)! \, e_\ell(W_*^{1/2} g_{Z, R} (g_{Z, R})^\ad W_*^{1/2})\right] \,.
		\end{aligned}
	\end{equation}
	%	In the last step, we used $(\np - \ell)! \ell! / \np! = \binom{\np}{\ell}^{-1}$.
	Next, note that, using the Leibniz formula for the determinant,
	\begin{equation}
		\left(\prod_{a = 1}^k \partial_{G_{i_a, j_a}}\right) \det G_{R, R}
		=
		\pm \det G_{R \setminus \{i_1, \ldots, i_k\}, R \setminus \{j_1, \ldots, j_k\}},
	\end{equation}
	for pairwise distinct $i_1, \ldots, i_k \in R$ and pairwise distinct $j_1, \ldots, j_k \in R$, whereas the derivative vanishes if either list contains a repeated index.
	Consequently,
	\begin{equation}
	\label{eq:ideal-determinant-laplacian-minors}
		\begin{aligned}
			\Delta^k \abs{\det G_{R, R}}^2
			&=
			\sum_{\substack{i_1, \ldots, i_k \in R \\ j_1, \ldots, j_k \in R}}
			\abs{\left(\prod_{a = 1}^k \partial_{G_{i_a, j_a}}\right) \det G_{R, R}}^2
			=
			(k!)^2 \sum_{\substack{I, J \subseteq R \\ \abs{I} = \abs{J} = \np - k}}
			\abs{\det G_{I, J}}^2.
		\end{aligned}
	\end{equation}
	Hence, by \cref{def:wick-ordering},
	\begin{equation}
		\label{eq:ideal-normal-determinant}
		\begin{aligned}
			F_{E_R}(G)
			&=
			\normalord{\sandwich{G_1 \wedge \cdots \wedge G_\np}{E_R}{G_1 \wedge \cdots \wedge G_\np}} \\
			&=
			\normalord{\abs{\braket{R}{G_1 \wedge \cdots \wedge G_\np}}^2} \\
			&=
			\normalord{\abs{\det G_{R, R}}^2} \\
			&=
			\e^{-\Delta} \abs{\det G_{R, R}}^2 \\
			&=
			\sum_{k = 0}^\np \frac{(-1)^k}{k!} \Delta^k \abs{\det G_{R, R}}^2 \\
			&=
			\sum_{k = 0}^\np (-1)^k k! \sum_{\substack{I \subseteq R,\ J \subseteq R \\ |I| = |J| = \np - k}} \abs{\det G_{I, J}}^2 \\
			&=
			\sum_{k = 0}^\np (-1)^k k! \, e_{\np - k}(G_{R, R}^\ad G_{R, R}) \\
			&=
			\sum_{\ell = 0}^\np (-1)^{\np - \ell} (\np - \ell)! \, e_\ell(G_{R, R}^\ad G_{R, R}).
		\end{aligned}
	\end{equation}
	The second to last step follows from \cref{eq:elementary-symmetric-gram-minors}.
	The third-to-last step follows from \cref{eq:ideal-determinant-laplacian-minors}.
	Therefore,
	\begin{equation}
		\label{eq:ideal-gaussian-fidelity-estimator-final}
		\Tr[E_R \frameop^{-1}(\omega(g)^\ad(E_Z))]
		=
		\frac{1}{\np!} \EE_* F_{E_R}((g^\ad)_{[\nm], Z} W_*^{1/2}) \,.
	\end{equation}	
	The proof of the assertion is now easy.
	Let $\ket{\phi} = \tau(g_\phi)\ket{R}$ for $g_\phi \in \U(\nm)$.
	Note that $h_\phi(G) = h_R(g_\phi^\ad G)$, cf.~\cref{eq:h-overlap-poly}.
	Since $\Delta$ is invariant under $G \mapsto g_\phi^\ad G$, \cref{eq:ideal-wick-operator} implies $F_{E_\phi}(G) = F_{E_R}(g_\phi^\ad G)$.
	Moreover, as $\frameop^{-1}$ commutes with $\omega(g_\phi)^\ad$, we have $\osandwich{E_\phi}{\frameop^{-1} \omega(g)^\ad}{E_Z} = \osandwich{E_R}{\frameop^{-1} \omega(g g_\phi)^\ad}{E_Z}$.
	Hence, we can use \cref{eq:ideal-gaussian-fidelity-estimator-final} at the snapshot $(g g_\phi, Z)$, with $((g g_\phi)^\ad)_{[\nm], Z} = g_\phi^\ad (g^\ad)_{[\nm], Z}$, to see that \cref{eq:ideal-gaussian-operator-estimator} holds for $O = E_\phi$.
	Finally, observe that $\{E_\phi\}$ spans $\End(\focksec{\nm}{\np})$ since $\ran \frameop \subseteq \linspan\{E_\phi\}$ and $\frameop$ is invertible.
	Therefore, \cref{eq:ideal-gaussian-fidelity-estimator-final} extends to any operator $O \in \End(\focksec{\nm}{\np})$, and the assertion follows.
\end{proof}

%%% =======================================================
\section{Particle-preserving fermionic shadows}
\label{sec:shadows_passive_fermions}
%%% =======================================================

We use the shadow protocol and measurement channel introduced in \cref{sec:shadows,eq:measurement-channel}, with the notation of the main text and the identities collected in \cref{sec:elementary-symmetric-polynomials}.
Recall that $\omega(g) \equiv \omega_\np^\nm(g) \coloneqq \tau(g) (\cdot) \tau(g)^\ad$ denotes the reference representation acting on $\End(\focksec{\nm}{\np})$.
By the antisymmetric Pieri rule \cite[Sec.~8.3]{Fulton1997YoungTableaux}, we have the \ac{irrep} decomposition
\begin{equation}
	\label{eq:refr_repr_spin-free-methods}
	\omega
	\cong
	\bigoplus_{k = 0}^{\min(\np, \nm - \np)} \lambda_k \, ,
\end{equation}
where $\lambda_k$ denotes the $\U(\nm)$ \ac{irrep} with highest weight $\left(\underbrace{1, \ldots, 1}_{k}, \underbrace{0, \ldots, 0}_{\nm - 2 k}, \underbrace{-1, \ldots, -1}_{k}\right)$.
Let $\mathcal P_k$ be the orthogonal projector onto $\lambda_k$.
By Haar invariance, $\frameop$, introduced in \cref{eq:measurement-channel}, commutes with $\omega(g)$ for every $g \in \U(\nm)$.
Hence, by Schur's lemma we have the decomposition 
\begin{equation}
	\label{eq:frameop_passive_fermions}
	\frameop
	=
	\sum_{k = 0}^{\min(\np, \nm - \np)} s_k \mathcal P_k,
	\qquad
	s_k
	\coloneqq
	\frac{1}{d_k} \sum_{Z \in \occset{\nm}{\np}} \osandwich{E_Z}{\mathcal P_k}{E_Z} \,,
\end{equation}
with $d_k \equiv \dim \lambda_k = \Tr \mathcal P_k$.
In particular, $s_k = \binom{\nm + 1}{k}^{-1}$ \cite{lowClassicalShadowsFermions2024}.
For an introduction to the role of \acp{irrep} of $\U(\nm)$ in computing the eigenvalues of measurement channels, see, for instance, \cite[Secs.~TI and TII]{Arienzo25BosonicRB}.

%%% ===================================
\subsection{Estimation of complex overlaps with Slater determinants}
\label{sec:slater_determinants_overlaps}
%%% ===================================

In this section, we show how to efficiently compute complex overlaps with Slater determinants.
Let $\ket{\phi}$ be a Slater determinant.
\citet[Thm~3]{west2026particlepreservingfermionicshadowsmodeindependent} gave a classical algorithm to estimate $\Tr[E_\phi \rho]$, with $E_\phi \equiv \ketbra{\phi}{\phi}$.
In particular, their single-shot estimator can be rewritten as a linear combination of elementary symmetric polynomials, which ensures it can be computed in time $\LandauO(\nm \np^2)$.
Here, we extend the construction to complex overlaps, i.e.,
we estimate $\Tr[\ketbra{R}{\phi} \rho]$, as described in \cref{sec:shadows}.
For this purpose, we recall that the action of $\U(\nm)$ on the space of Slater determinants is transitive.
Hence, there exist $g_\phi\in \U(\nm)$ such that $\ket{\phi} = \tau(g_\phi) \ket{R}$.
Then, choose $g_Z \in \U(\nm)$ such that $g_Z \ket{j} = \ket{z_j}$ for every $j \in R$, so that $\ket{Z} = \tau(g_Z)\ket{R}$
In the following, we set $C_\phi \equiv (g_\phi^\ad)_{R, R}$ and $X_\phi(w) \equiv (w g_\phi)_{R, R}^\ad w_{R, R}$ and, for a formal variable $a$, we define the generating polynomial
\begin{equation}
	\label{eq:generating-poly-Q_phi}
	Q_\phi(w, a)
	\coloneqq
	\sandwich{\phi}{\tau(w)^\ad a^{N_R} \tau(w)}{R} \,,
\end{equation}
where $N_R = \sum_{i \in R} \create_i \annihi_i$.
The following lemma will be useful to obtain polynomial expansions of the single-shot estimators considered in this manuscript:
\begin{lemma}
	\label{lem:slater-generating-polynomial}
	Let $\ket{\phi} = \tau(g_\phi) \ket{R}$ with $g_\phi \in \U(\nm)$, and let $w \in \U(\nm)$.
	Let $C_\phi, X_\phi(w)$ be defined as above.
	Then,
	\begin{equation}
		\label{eq:slater-generating-determinant}
		\begin{aligned}
			Q_\phi(w, a)
			&=
			\det\!\left(C_\phi + (a - 1) X_\phi(w)\right).
		\end{aligned}
	\end{equation}
	Moreover, for every $0 \leq \ell \leq \np$,
	\begin{equation}
		\label{eq:gen-function-mixed-det-coeffs}
		\sandwich{\phi}{\omega(w)^\ad \left( \binom{N_R}{\ell} \right)}{R}
		=
		d_\ell(C_\phi, X_\phi(w)),
	\end{equation}
	where $d_\ell$ is the mixed determinant coefficient of \cref{def:mixed-determinant-coefficients}.
\end{lemma}
\begin{proof}
	For every $Y \in \occset{\nm}{\np}$, note that $N_R \ket{Y} = \abs{Y \cap R} \ket{Y}$.
	Hence, writing $\1 = \sum_{Y \in \occset{\nm}{\np}} \ketbra{Y}{Y}$ and by \cref{eq:exterior-power-matrix-entries}, we have
	\begin{equation}
		\begin{aligned}
			Q_\phi(w, a)
			&=
			\sum_{Y \in \occset{\nm}{\np}} a^{\abs{Y \cap R}} \sandwich{\phi}{\tau(w)^\ad}{Y} \sandwich{Y}{\tau(w)}{R}
			=
			\sum_{Y \in \occset{\nm}{\np}} a^{\abs{Y \cap R}} \overline{\det (w g_\phi)_{Y, R}} \det w_{Y, R}.
		\end{aligned}
	\end{equation}
	Let $\1_R \coloneqq \sum_{j \in R} \ketbra{j}{j}$ be the one-particle projector onto the reference occupied modes and set $D_R(a) = \1_\nm + (a - 1) \1_R$.
	Note that $(D_R(a)w)_{Y,R} = (D_R(a))_{Y,Y}\,w_{Y,R}$ since $D_R(a)$ is diagonal.
	Hence, $\det \left((D_R(a) w)_{Y, R}\right) = a^{\abs{Y \cap R}} \det w_{Y, R}$.
	Therefore, Cauchy--Binet's identity \eqref{eq:cauchy-binet-minors} yields
	\begin{equation}
		\begin{aligned}
			Q_\phi(w, a)
			&=
			\det\!\left(\bigl((w g_\phi)^\ad D_R(a) w\bigr)_{R, R}\right) \\
			&=
			\det\!\left((g_\phi^\ad w^\ad w)_{R, R} + (a - 1) (w g_\phi)_{R, R}^\ad w_{R, R}\right) \\
			&=
			\det\!\left(C_\phi + (a - 1) X_\phi(w)\right).
		\end{aligned}
	\end{equation}
	Next, note that, by \cref{eq:elementary-symmetric-number-generating},
	\begin{equation}
		\begin{aligned}
			Q_\phi(w, 1 + t)
			&=
			\sandwich{\phi}{\tau(w)^\ad (1 + t)^{N_R} \tau(w)}{R}
			=
			\sandwich{\phi}{\tau(w)^\ad \left[\sum_{\ell = 0}^\np t^\ell \binom{N_R}{\ell}\right] \tau(w)}{R}
			=
			\sum_{\ell = 0}^\np t^\ell \sandwich{\phi}{\tau(w)^\ad \binom{N_R}{\ell} \tau(w)}{R}.
		\end{aligned}
	\end{equation}
	Then \cref{eq:slater-generating-determinant}, together with \cref{def:mixed-determinant-coefficients}, gives $Q_\phi(w, 1 + t) = \sum_{\ell = 0}^\np t^\ell d_\ell(C_\phi, X_\phi(w))$.
	Hence, the statement follows by comparison between coefficients of $t^\ell$.
\end{proof}

\begin{theorem}[Restatement of \cref{thm:shadow-estimator-spinless-methods}]
	\label{thm:overlap-spinless-ideal-app}
	Let $\ket{\phi} = \tau(g_\phi) \ket{R}$  and $g_Z \in \U(\nm)$ as above.
	For $w \in \U(\nm)$, define the $\np \times \np$ matrices $C_\phi \equiv (g_\phi^\ad)_{R, R}$ and $X_\phi(w) \equiv (w g_\phi)_{R, R}^\ad w_{R, R}$.
	Then, the single-shot shadow estimator admits the polynomial expansion
	\begin{equation}
		\label{eq:offdiag-slater-estimator}
		E_{\phi, R}(g, Z)
		=
		\sum_{r = 0}^{\np} (-1)^{\np - r} \frac{\binom{\nm + 1}{r}}{\binom{\np}{r}} d_r\!\left(C_\phi, X_\phi(g_Z^\ad g)\right) \, ,
	\end{equation}
	where $d_r$ is the $r$th mixed determinant coefficient defined in \cref{def:mixed-determinant-coefficients}.
\end{theorem}
\begin{proof}
	Let $d(X, Y) \equiv \np - \abs{X \cap Y}$ denote the Johnson distance on Fock states.
	For $0 \leq t \leq \np$, consider
	\begin{equation}
		\Pi_{R, t}
		\coloneqq
		\sum_{\substack{Y \in \occset{\nm}{\np} \\ d(Y, R) = t}} E_Y \,,
	\end{equation}
	which is a projector onto the states $Y \in \occset{\nm}{\np}$ such that $d(Y, R) = t$.
	Note that, for $0 \leq t \leq \min(\np, \nm - \np)$, $\Pi_{R, t}$ is the orthogonal projector onto the $j = (\np - t)$th term of \cref{eq:passive-stabilizer-decomposition} since, for every $Y \in \occset{\nm}{\np}$, $d(Y, R) = t \iff \abs{Y \cap R} = \np - t$.
	The measurement channel $\frameop$ is such that \cite{lowClassicalShadowsFermions2024,west2026particlepreservingfermionicshadowsmodeindependent}
	\begin{equation}
		\label{eq:inverse-frame-reference}
		\frameop^{-1}(E_R)
		=
		\sum_{t = 0}^{\np} \beta_t \Pi_{R, t},
		\qquad
		\beta_t
		\equiv
		(-1)^t \frac{\binom{\nm - t}{\np - t}}{\binom{\np}{t}} \,.
	\end{equation}
	Setting $w \equiv g_Z^\dagger g$, we have
	\begin{equation}
		\begin{aligned}
			E_{\phi, R} (g, Z)
			&\coloneqq
			\Tr[\ketbra{R}{\phi} \frameop^{-1} \circ \omega(g)^\ad (E_{Z})] \\
			&=			\Tr[\ketbra{R}{\phi} \omega(g_{Z}^\ad g)^\ad \circ \frameop^{-1} (E_{R})] \\
			&=
			\Tr[E_{R} \tau(g_\phi)^\ad \left[ \omega(g_{Z}^\ad g)^\ad \circ \frameop^{-1} \right] (E_{R})] \\
			&=
			\Tr \left[E_R \tau(g_\phi)^\ad \tau(w)^\dagger \frameop^{-1}(E_R) \tau(w) \right] \\
			&=
			\sandwich{\phi}{\tau(w)^\ad \frameop^{-1}(E_R) \tau(w)}{R} \\
			&=
			\sum_{t = 0}^\np \beta_t q_t^{(\phi)} (w) \,,
		\end{aligned}
	\end{equation}
	where
	\begin{equation}
		\label{eq:offdiag-shell-amplitudes}
		\begin{aligned}
			q_t^{(\phi)} (w)
			&\coloneqq
			\sandwich{\phi}{\tau(w)^\ad \Pi_{R, t} \tau(w)}{R}
			=
			\sum_{\substack{Y \in \occset{\nm}{\np} \\ d(Y, R) = t}} \sandwich{\phi}{\tau(w)^\dagger}{Y} \sandwich{Y}{\tau(w)}{R} \,.
		\end{aligned}
	\end{equation}
	Next, note that
	\begin{equation}
		\begin{aligned}
			a^{N_R} \sum_{Y \in \occset{\nm}{\np}} E_Y
			=
			\sum_{Y \in \occset{\nm}{\np}} a^{\abs{Y \cap R}} E_Y
			=
			\sum_{t = 0}^\np a^{\np - t} \sum_{\substack{Y \in \occset{\nm}{\np} \\ d(Y, R) = t}} E_Y
			=
			\sum_{t = 0}^\np a^{\np - t} \Pi_{R, t}.
		\end{aligned}
	\end{equation}
	Substituting this identity into \cref{eq:generating-poly-Q_phi} and using \cref{eq:offdiag-shell-amplitudes}, we obtain
	\begin{equation}
	\label{eq:generating_mat_def}
		\begin{aligned}
			Q_\phi (w, a)
			&=
			\sandwich{\phi}{\tau(w)^\ad a^{N_R} \tau(w)}{R}
			=
			\sum_{t = 0}^\np q_t^{(\phi)} (w) a^{\np - t} \,.
		\end{aligned}
	\end{equation}
	By \cref{lem:slater-generating-polynomial,def:mixed-determinant-coefficients}, it follows that
	\begin{equation}
		\label{eq:mixed-determinant-coefficients}
		Q_\phi(w, a)
		=
		\sum_{r = 0}^{\np} d_r(C_\phi, X_\phi(w)) (a - 1)^r \,.
	\end{equation}
	Expanding $(a - 1)^r$ in the latter expression yields
	\begin{equation}
		\begin{aligned}
			Q_\phi(w, a)
			&=
			\sum_{r = 0}^{\np} d_r(C_\phi, X_\phi(w)) \sum_{k = 0}^r \binom{r}{k} (-1)^{r - k} a^k
			=
			\sum_{k = 0}^{\np} \left(\sum_{r = k}^{\np} (-1)^{r - k} \binom{r}{k} d_r(C_\phi, X_\phi(w))\right) a^k \,.
		\end{aligned}
	\end{equation}
	Hence, comparing the coefficient of $a^{\np - t}$ with \cref{eq:generating_mat_def} yields
	\begin{equation}
		\label{eq:offdiag-shell-amplitudes-mixed-coefficients}
		q_t^{(\phi)}(w)
		=
		\sum_{r = \np - t}^{\np} (-1)^{r - \np + t} \binom{r}{\np - t} d_r(C_\phi, X_\phi(w)) \,.
	\end{equation}
	Finally, we substitute the latter and the coefficients \eqref{eq:inverse-frame-reference} into the estimator to get
	\begin{equation}
		\begin{aligned}
			E_{\phi, R}(g, Z)
			&=
			\sum_{t = 0}^{\np} (-1)^t \frac{\binom{\nm - t}{\np - t}}{\binom{\np}{t}} \sum_{r = \np - t}^{\np} (-1)^{r - \np + t} \binom{r}{\np - t} d_r(C_\phi, X_\phi(w)) \\
			&=
			\sum_{s = 0}^{\np} \sum_{r = s}^{\np} (-1)^{\np - r} \binom{\nm - \np + s}{s} \frac{\binom{r}{s}}{\binom{\np}{s}} d_r(C_\phi, X_\phi(w)) \\
			&=
			\sum_{r = 0}^{\np} \frac{(-1)^{\np - r} d_r(C_\phi, X_\phi(w))}{\binom{\np}{r}} \sum_{s = 0}^{r} \binom{\nm - \np + s}{s} \binom{\np - s}{\np - r} \,.
		\end{aligned}
	\end{equation}
	In the second equality, we set $s \equiv \np - t$.
	In the third equality, we exchanged the summation order and used $\frac{\binom{r}{s}}{\binom{\np}{s}} = \frac{\binom{\np - s}{\np - r}}{\binom{\np}{r}}$.
	Recalling the identity \cite[Eq.~(A36)]{west2026particlepreservingfermionicshadowsmodeindependent}
	\begin{equation}
		\sum_{s = 0}^{r} \binom{\nm - \np + s}{s} \binom{\np - s}{\np - r}
		=
		\binom{\nm + 1}{r} \,,
	\end{equation}
	the assertion follows.
\end{proof}
\begin{corollary}
	\label{cor:runtime-shadow-estimator}
	The single-shot estimator $E_{\phi, R}(g, Z)$ can be computed in time $\LandauO(\nm \np^2)$.
\end{corollary}
\begin{proof}
	Choose $g_Z \in \U(\nm)$ such that $g_Z \ket{j} = \ket{z_j}$ for $j \in R$.
	Then, $(g_Z^\ad g)_{R, R} = g_{Z, R}$ and $(g_Z^\ad g g_\phi)_{R, R} = (g g_\phi)_{Z, R}$.
	Hence, $X_\phi$, as defined before, becomes $X_\phi(g_Z^\ad g) = (g g_\phi)_{Z, R}^\ad g_{Z, R}$.
	Next, note that $(g g_\phi)_{Z, R} = g_{Z, [\nm]} (g_\phi)_{[\nm], R}$ can be computed in $\LandauO(\nm \np^2)$ time, and the remaining matrix product requires $\LandauO(\np^3)$ operations.
	By \cref{prop:mixed-determinant-computation}, the coefficients $d_r(C_\phi, X_\phi(g_Z^\ad g))$ can be computed simultaneously in $\LandauO(\np^3)$ time, and the weighted sum in \cref{eq:offdiag-slater-estimator} costs at most $\LandauO(\np^2)$ operations.
	Therefore, the assertion follows, as $\np \leq \nm$.
\end{proof}

%%% =======================================
\subsection{Variance bound}
\label{sec:second-moment-overlap}

We now bound the second moment of the single-shot estimator discussed in \cref{thm:overlap-spinless-ideal-app}, which controls the sampling complexity by Chebyshev inequality since $\Var(E_{\phi, R}) \coloneqq \EE \abs{E_{\phi, R} - \EE E_{\phi, R}}^2 \leq \EE \abs{E_{\phi, R}}^2$.
For $o(g, Z) = \osandwich{O^\ad}{\frameop^{-1} \omega(g)^\ad}{E_Z}$, it will be useful to bound the positive operator
\begin{equation}
	\label{eq:ideal-moment-operator-gamma0}
	\Gamma_0(O)
	\coloneqq
	\binom{\nm}{\np} \int_{\U(\nm)} du \, \abs{o(u, R)}^2 \omega(u)^\ad (E_R) \,.
\end{equation}
Since, by Haar invariance,
\begin{equation}
	\label{eq:unrestricted-ideal-second-moment}
	\begin{aligned}
		\EE \abs{o(g, Z)}^2
		&=
		\sum_{Z \in \occset{\nm}{\np}} \int_{\U(\nm)} dg \, \abs{o(g, Z)}^2 \Tr[\rho \, \omega(g)^\ad(E_Z)] \\
		&=
		\binom{\nm}{\np}
		\int_{\U(\nm)} dg\, \abs{o(g, R)}^2 \Tr[\rho \, \omega(g^\ad)(E_R)] \\
		&=
		\Tr[\rho \, \Gamma_0(O)],
	\end{aligned}
\end{equation}
it is enough to bound $\Gamma_0$ to bound the second moment:
\begin{lemma}
	\label{lem:ideal-moment-reduction}
	Let $G \in \GRM(\nm, \np, 1)$ and let $\gamma_j$ be the map defined in \cref{eq:gamma-reduction-def}.
	For every $O \in \End(\focksec{\nm}{\np})$ and every unit vector $\ket{\psi} \in \focksec{\nm}{\np}$,
	\begin{equation}
		\label{eq:unrestricted-ideal-moment-reduction}
		\begin{aligned}
			\sandwich{\psi}{\Gamma_0(O)}{\psi}
			&\leq
			\frac{\norm{h_\psi F_O}_{G, 2}^2}{(\np!)^3}
			\leq
			(\np + 1) \sum_{j = 0}^\np \frac{\norm{\gamma_j(O O^\ad)}_{\mathrm{op}}}{j + 1}.
		\end{aligned}
	\end{equation}
	In particular,
	\begin{equation}
		\label{eq:moment-general-bound}
		\Gamma_0(O)
		\leq
		(\np + 1) \sum_{j = 0}^\np \frac{\norm{\gamma_j(O O^\ad)}_{\mathrm{op}}}{j + 1} \, \1 .
	\end{equation}
\end{lemma}
\begin{proof}
	For $u \in \U(\nm)$, consider the submatrix\ $u_{[\nm], R} \in \CC^{\nm \times \np}$.
	Let $H \in \GRM(\nm + 1, \np, 1)$, set $W_* = H^\ad H \in \CC^{\np \times \np}$, and write $\EE_*$ for expectation with respect to $W_*$.
	Then, note that $\sandwich{\psi}{\omega(u)(E_R)}{\psi} = \abs{h_\psi(u_{[\nm], R})}^2$.
	Hence, \cref{lem:ideal-gaussian-estimator} gives $o(u^\ad, R) = \frac{1}{\np!} \EE_* F_O(u_{[\nm], R} W_*^{1/2})$.
	By Jensen's inequality~\cite[Thm.~1.6.2]{durrett2019probability} applied to the real and imaginary parts of $F_O(u_{[\nm], R} W_*^{1/2})$, followed by \cref{prop:ideal-weighted-gaussian-transfer}, we obtain
	\begin{equation}
		\begin{aligned}
			\sandwich{\psi}{\Gamma_0(O)}{\psi}
			&=
			\frac{1}{(\np!)^2} \binom{\nm}{\np} \int_{\U(\nm)} du \, \abs{h_\psi(u_{[\nm], R})}^2 \abs{\EE_* F_O(u_{[\nm], R} W_*^{1/2})}^2 \\
			&\leq
			\frac{1}{(\np!)^2} \binom{\nm}{\np} \int_{\U(\nm)} du \, \abs{h_\psi(u_{[\nm], R})}^2 \EE_* \abs{F_O(u_{[\nm], R} W_*^{1/2})}^2 \\
			&=
			\frac{1}{(\np!)^3} \, \EE_G \abs{h_\psi(G) F_O(G)}^2 .
		\end{aligned}
	\end{equation}
	Then, \cref{eq:unrestricted-ideal-moment-reduction} follows from \cref{lem:unrestricted-weighted-wick}.
	Lastly, \cref{eq:moment-general-bound} can be obtained by taking the supremum over unit vectors, and the assertion is proved.
\end{proof}
Let $H_k = \sum_{q = 1}^k q^{-1}$ denote the $k$th harmonic number.
\begin{theorem}[Restatement of \cref{thm:shadow-variance}]
	\label{thm:ideal-overlap-variance}
	For every Slater determinant $\ket\phi$ and every input state $\rho$ on $\focksec{\nm}{\np}$, we have
	\begin{equation}
		\label{eq:overlap-bound-ideal}
		\EE \abs{E_{\phi, R}}^2
		\leq
		(\np + 1) H_{\np + 1} \,.
	\end{equation}
\end{theorem}
\begin{proof}
	Since $\norm{\rho}_1 = 1$, by \cref{eq:unrestricted-ideal-second-moment}, we have
	\begin{equation}
	\label{eq:mixture-moment-ideal}
		\begin{aligned}
			\EE \abs{E_{\phi, R}}^2
			&=
			\Tr[\rho \, \Gamma_0(\ketbra{R}{\phi})]
			\leq
			\norm{\Gamma_0(\ketbra{R}{\phi})}_{\mathrm{op}}.
		\end{aligned}
	\end{equation}
	Next, note that $\ket{R}\braket{\phi}{\phi}\bra{R} = E_R$.
	By \cref{eq:gamma-occupation-projector}, $\gamma_j(E_R)$ is a nonzero orthogonal projector for every $0 \leq j \leq \np$.
	Thus $\norm{\gamma_j(E_R)}_{\mathrm{op}} = 1$, and the claim follows from \cref{lem:ideal-moment-reduction}.
\end{proof}

%%%=============================================
\section{Spin-separated shadows}
\label{sec:spin-shadows}
%%%=============================================

In case of spin symmetries, number-conserving passive Gaussian operations can be block-diagonalized according to the spin sectors.
Without loss of generality, for $\nso = \nm/2$ spatial orbitals, we use the modes $1, \dots, \nso$ to label spin-up orbitals, and modes $\nso + 1, \dots, \nm$ to label spin-down orbitals (equivalently, $\annihi_i \equiv \annihi_{i, \uparrow}$ and $\annihi_{i + \nso} \equiv \annihi_{i, \downarrow}$).
We consider passive Gaussian unitaries obeying the \emph{spin-separated symmetry}, namely the subgroup of unitaries $g \in \U(\nm)$ such that $[\tau(g), N_\uparrow] = [\tau(g), N_\downarrow] = 0$,
where $N_\uparrow \coloneqq \sum_{i=1}^\nso \create_i \annihi_i$ and $N_\downarrow \coloneqq \sum_{i=\nso+1}^{\nm} \create_i \annihi_i$.
We have the following characterization:
\begin{lemma}
	\label{lem:spin-preserving-group}
	The group of spin-separated passive Gaussian unitaries is isomorphic to $\U(\nso) \times \U(\nso)$.
\end{lemma}
\begin{proof}
	Let $\tau(g)$ acts on $\fock_{\nm} = \bigoplus_{k=0}^{\nm} \focksec{\nm}{k}$.
	For $g \in \U(\nm)$ and $i \in [\nm]$, recall
	\begin{equation}
		\begin{aligned}
			\tau(g)\create_i\tau(g)^\ad
			=
			\sum_{j=1}^{\nm}g_{j,i}\create_j \,, \qquad
			\tau(g)^\ad\create_i\tau(g)
			=
			\sum_{j=1}^{\nm}\overline{g_{i,j}}\create_j \,.
		\end{aligned}
	\end{equation}
	Then, the conservation of $N_\uparrow$ implies
	\begin{equation}
		\begin{aligned}
			\tau(g) N_\uparrow
			&=
			\tau(g) \sum_{i = 1}^\nso \create_i \annihi_i
			=
			\sum_{i = 1}^\nso \left( \sum_{j = 1}^{\nm} g_{j, i} \create_j \right) \left( \sum_{k = 1}^{\nm} \overline{g_{k, i}} \annihi_k \right) \tau(g)
			=
			\sum_{j, k = 1}^{\nm} \left( \sum_{i = 1}^\nso g_{j, i} \overline{g_{k, i}} \right) \create_j \annihi_k \tau(g) \,.
		\end{aligned}
	\end{equation}
	Then, $\tau(g) N_\uparrow = N_\uparrow \tau(g)$ iff
	\begin{equation}
		\label{eq:alpha-symm}
		\sum_{i = 1}^\nso g_{j, i} \overline{g_{k, i}}
		=
		\begin{cases}
			\delta_{jk} \quad & 1 \leq j, k \leq \nso \,, \\
			0 \quad & j > \nso \vee k > \nso \,.
		\end{cases}
	\end{equation}
	Similarly, $\tau(g) N_\downarrow = N_\downarrow \tau(g)$ iff
	\begin{equation}
		\label{eq:beta-symm}
		\sum_{i = \nso + 1}^{\nm} g_{j, i} \overline{g_{k, i}}
		=
		\begin{cases}
			\delta_{jk} \quad & \nso + 1 \leq j, k \leq \nm \,, \\
			0 \quad & j \leq \nso \vee k \leq \nso \,.
		\end{cases}
	\end{equation}
	By writing $g = \begin{pmatrix} A & B \\ C & D \end{pmatrix}$,
	\cref{eq:alpha-symm,eq:beta-symm} are equivalent to the following relations:
	\begin{align}
		A A^\ad
		=
		\1 \,, \quad A C^\ad
		=
		0 \,, \quad B B^\ad
		=
		0 \,, \\
		D D^\ad
		=
		\1 \,, \quad B D^\ad
		=
		0 \,, \quad C C^\ad
		=
		0 \,.
	\end{align}
	In particular, it follows that $B, C = 0$ and $A, D \in \U(\nso)$.
\end{proof}
Next, set $\H_{\uparrow, \downarrow} \equiv \focksec{\nso}{\np_\uparrow} \otimes \focksec{\nso}{\np_\downarrow}$ and consider the representation
\begin{equation}
	\label{eq:outer_tensor_fermions}
	\tau_{\uparrow, \downarrow}^{\nm}
	\equiv
	\tau_\uparrow \boxtimes \tau_\downarrow \colon \U(\nso) \times \U(\nso)
	\rightarrow
	\U \left( \H_{\uparrow, \downarrow} \right)
\end{equation}
defined by the relation $\tau_\uparrow \boxtimes \tau_\downarrow (g_1, g_2) \coloneqq \tau_\uparrow (g_1) \otimes \tau_\downarrow (g_2)$, where $\tau_\uparrow$ ($\tau_\downarrow$, respectively) is the \ac{irrep} of $\U(\nso)$ on $\focksec{\nso}{\np_\uparrow}$ ($\focksec{\nso}{\np_\downarrow}$, respectively).
Note that $\tau_{\uparrow, \downarrow}^{\nm}$ is irreducible since it is the tensor product of two \acp{irrep}.
Then, the action of a spin-separated passive unitary on the space $\End(\H_{\uparrow, \downarrow})$ is given by the reference representation $\omega_{\uparrow, \downarrow}^{\nm} \coloneqq \tau_{\uparrow, \downarrow}^{\nm} ( \cdot ) \bigl(\tau_{\uparrow, \downarrow}^{\nm}\bigr)^\ad \cong \omega_\uparrow \boxtimes \omega_\downarrow$,
where, for $\sigma \in \{\uparrow, \downarrow \}$, $\omega_\sigma \coloneqq \tau_\sigma ( \cdot ) \tau_\sigma^\ad$ is the (spin-fixed) reference representation of $\U(\nso)$ defined as in \cref{sec:shadows_passive_fermions}.
Hence, we can apply \cref{eq:refr_repr_spin-free-methods} to each spin sector to obtain
\begin{equation}
	\omega_{\uparrow, \downarrow}^{\nm}
	\cong
	\bigoplus_{k = 0}^{\min \{\np_\uparrow, \nso - \np_\uparrow \}} \bigoplus_{l = 0}^{\min \{\np_\downarrow, \nso - \np_\downarrow \}} \lambda_k \boxtimes \lambda_l \,.
\end{equation}
As we draw $g_\uparrow$ and $g_\downarrow$ independently from the Haar measure on $\U(\nso)$, for fixed $g = g_\uparrow \oplus g_\downarrow$, the \ac{POVM} elements are of the form $\omega_\uparrow(g_\uparrow)^\ad(E_{Z_\uparrow}) \otimes \omega_\downarrow(g_\downarrow)^\ad(E_{Z_\downarrow})$.
Hence, the spin-separated measurement channel splits in a similar fashion:
\begin{proposition}
	Let $\frameop_{\uparrow,\downarrow}$ be the measurement channel defined in \cref{eq:measurement-channel} with unitaries drawn from $\U(\nso) \times \U(\nso)$.
	Then, $\frameop_{\uparrow,\downarrow} = \frameop_\uparrow \otimes \frameop_\downarrow$, where
	\begin{align}
		\frameop_\uparrow
		&\coloneqq
		\sum_{Z_\uparrow \in \occset{\nso}{\np_\uparrow}} \int_{\U(\nso)} d g \, \omega_\uparrow (g)^\ad \oketbra{E_{Z_\uparrow}}{E_{Z_\uparrow}} \omega_\uparrow (g)
		=
		\sum_{k = 0}^{\min(\np_\uparrow, \nso - \np_\uparrow)} s_k \mathcal P_k \,, \\
		\frameop_\downarrow
		&\coloneqq
		\sum_{Z_\downarrow \in \occset{\nso}{\np_\downarrow}} \int_{\U(\nso)} d g \, \omega_\downarrow (g)^\ad \oketbra{E_{Z_\downarrow}}{E_{Z_\downarrow}} \omega_\downarrow (g)
		=
		\sum_{l = 0}^{\min(\np_\downarrow, \nso - \np_\downarrow)} s_l \mathcal P_l \,,
	\end{align}
	where $E_{Z} \equiv \ketbra{Z}{Z}$.
	Lastly, $\frameop_{\uparrow, \downarrow}$ is invertible on $\End(\H_{\uparrow, \downarrow})$.
\end{proposition}
\begin{proof}
	Set $\mathcal D_M = \sum_{Z_\uparrow} \oketbra{E_{Z_\uparrow}}{E_{Z_\uparrow}} \otimes \sum_{Z_\downarrow} \oketbra{E_{Z_\downarrow}}{E_{Z_\downarrow}}$.
	By definition of $\omega_{\uparrow, \downarrow}^{\nm}$,
	\begin{equation}
		\begin{aligned}
			\frameop_{\uparrow,\downarrow}
			&=
			\int_{\U(\nso) \times \U(\nso)} d g_1 d g_2 \, \omega_{\uparrow, \downarrow}^{\nm} (g_1, g_2)^\ad \mathcal D_M \omega_{\uparrow, \downarrow}^{\nm} (g_1, g_2) \\
			&=
			\int_{\U(\nso) \times \U(\nso)} d g_1 d g_2 \, (\omega_\uparrow \boxtimes \omega_\downarrow)(g_1, g_2)^\ad \mathcal D_M (\omega_\uparrow \boxtimes \omega_\downarrow)(g_1, g_2) \\
			&=
			\int_{\U(\nso) \times \U(\nso)} d g_1 d g_2 \, \bigl(\omega_\uparrow (g_1)^\ad \otimes \omega_\downarrow (g_2)^\ad\bigr) \mathcal D_M \bigl(\omega_\uparrow (g_1) \otimes \omega_\downarrow (g_2)\bigr) \,.
		\end{aligned}
	\end{equation}
	Hence, since $\int_{\U(\nso) \times \U(\nso)} d g_1 d g_2 = \int_{\U(\nso)} d g_1 \int_{\U(\nso)} d g_2$, we have $\frameop_{\uparrow,\downarrow} = \frameop_\uparrow \otimes \frameop_\downarrow$.
	Recall now that $\frameop_\uparrow$ is the projection of $\mathcal D_{M, \uparrow} \equiv \sum_{Z_\uparrow} \oketbra{E_{Z_\uparrow}}{E_{Z_\uparrow}}$ onto the commutant of $\omega_\uparrow = \bigoplus_{k = 0}^{\min(\np_\uparrow, \nso - \np_\uparrow)} \lambda_k$.
	Then, Schur's lemma implies
	\begin{equation}
		\frameop_\uparrow
		=
		\sum_{k = 0}^{\min(\np_\uparrow, \nso - \np_\uparrow)} s_k \mathcal P_k \,,
	\end{equation}
	where $s_k \coloneqq d_k^{-1} \Tr[ \mathcal P_k \mathcal D_{M, \uparrow}]$, with $\mathcal P_k$ being the projector onto $\lambda_k$ and $d_k = \dim \lambda_k$.
	Since $s_k = \binom{\nso + 1}{k}^{-1}> 0$ for each $k$, $\frameop_{\uparrow,\downarrow}$ is invertible.
\end{proof}
The previous discussion implies that, for input states and reference states that factorize on the spin sectors, we can treat each spin sector as an independent spinless subsystem.
Hence, we can compute the estimator as in \cref{sec:shadows_passive_fermions}.
The sampling complexity can be bounded using Chebyshev inequality and the following
\begin{corollary}[Restatement of \cref{cor:spin-separated-second-moment}]
	For each $\sigma \in \{\uparrow, \downarrow\}$, let $\ket{\phi_\sigma}$ be a normalized Slater determinant and $\ket{R_\sigma}$ an occupation-number reference state in $\focksec{\nso}{\np_\sigma}$, and consider the estimators defined in \cref{eq:overlap-estimator} on each spin sector.
	Then, we have
	\begin{equation}
		\label{eq:spin-separated-second-moment}
		\EE \abs{E_{\phi_\uparrow, R_\uparrow}(g_\uparrow, Z_\uparrow) E_{\phi_\downarrow, R_\downarrow}(g_\downarrow, Z_\downarrow)}^2
		\leq
		(\np_\uparrow + 1) H_{\np_\uparrow + 1} (\np_\downarrow + 1) H_{\np_\downarrow + 1} \,.
	\end{equation}
\end{corollary}
\begin{proof}
	Assume for simplicity $\np_\uparrow, \np_\downarrow \leq \nso/2$ (the dual case follows from particle-hole symmetry).
	To bound the variance, let $\rho$ be the measured state with fixed particle numbers $\np_\uparrow, \np_\downarrow$, and independently draw $g_\uparrow$ and $g_\downarrow$ from the normalized Haar measure on the passive Gaussian unitaries $\U(\nso)$.
	Write $g \coloneqq g_\uparrow \oplus g_\downarrow$ and $\ket{Z} \coloneqq \ket{Z_\uparrow} \otimes \ket{Z_\downarrow}$.
	Let $\rho_\downarrow \coloneqq \Tr_\uparrow [\rho]$.
	For a spin-down outcome with positive Born probability, the conditional spin-up state is
	\begin{equation}
		\rho_{\uparrow \mid g_\downarrow, Z_\downarrow}
		=
		\frac{\sandwich{Z_\downarrow}{(\id \otimes \omega_\downarrow(g_\downarrow))(\rho)}{Z_\downarrow}}
		{\sandwich{Z_\downarrow}{\omega_\downarrow(g_\downarrow)(\rho_\downarrow)}{Z_\downarrow}} \,.
	\end{equation}
	In particular,
	\begin{equation}
		\begin{aligned}
			\sandwich{Z_\uparrow, Z_\downarrow}{(\omega_\uparrow(g_\uparrow) \otimes \omega_\downarrow(g_\downarrow))(\rho)}{Z_\uparrow, Z_\downarrow}
			=
			\sandwich{Z_\downarrow}{\omega_\downarrow(g_\downarrow)(\rho_\downarrow)}{Z_\downarrow}
			\sandwich{Z_\uparrow}{\omega_\uparrow(g_\uparrow)(\rho_{\uparrow \mid g_\downarrow, Z_\downarrow})}{Z_\uparrow} \,.
		\end{aligned}
	\end{equation}
	Therefore, by \cref{thm:ideal-overlap-variance},
	\begin{equation}
		\begin{aligned}
			\EE\bigl[\abs{E_{\phi_\uparrow, R_\uparrow}}^2 \mid g_\downarrow, Z_\downarrow\bigr]
			=
			\int dg_\uparrow \sum_{Z_\uparrow} \abs{E_{\phi_\uparrow, R_\uparrow}}^2
			\sandwich{Z_\uparrow}{\omega_\uparrow(g_\uparrow)(\rho_{\uparrow \mid g_\downarrow, Z_\downarrow})}{Z_\uparrow}
			\leq
			(\np_\uparrow + 1) H_{\np_\uparrow + 1} \,.
		\end{aligned}
	\end{equation}
	Thus,
	\begin{equation}
		\begin{aligned}
			\EE\abs{E_{\phi_\uparrow, R_\uparrow} E_{\phi_\downarrow, R_\downarrow}}^2
			&=
			\int dg_\uparrow\,dg_\downarrow \sum_{Z_\uparrow, Z_\downarrow}
			\abs{E_{\phi_\uparrow, R_\uparrow} E_{\phi_\downarrow, R_\downarrow}}^2 \sandwich{Z}{\omega(g)(\rho)}{Z} \\
			&\quad =
			\EE\Bigl[\abs{E_{\phi_\downarrow, R_\downarrow}}^2
			\EE\bigl[\abs{E_{\phi_\uparrow, R_\uparrow}}^2 \mid g_\downarrow, Z_\downarrow\bigr]\Bigr] \\
			&\quad \leq
			(\np_\uparrow + 1) H_{\np_\uparrow + 1} \EE\abs{E_{\phi_\downarrow, R_\downarrow}}^2 \\
			&\quad \leq
			(\np_\uparrow + 1) H_{\np_\uparrow + 1} (\np_\downarrow + 1) H_{\np_\downarrow + 1} \,.
		\end{aligned}
	\end{equation}
	The second equality uses the law of iterated expectations and the fact that $E_{\phi_\downarrow, R_\downarrow}$ is fixed by the spin-down snapshot.
	The last inequality applies \cref{thm:ideal-overlap-variance} to the marginal state $\rho_\downarrow$.
\end{proof}

%%% =======================================
\section{Robust particle-preserving shadows}
\label{sec:robust_shadows}
%%% =======================================

In this section, we extend the robust shadows framework developed in \cite{Chen21RobustShadowEstimation} to the particle-preserving setting.
We derive explicit formulas for the calibration estimator in \eqref{eq:calibration-function-def-methods} and the robust overlap
estimator in \eqref{eq:robust-estimator-methods}.
The second-moment bounds used in \cref{thm:robust-sampling-methods} --which we prove in \cref{sec:proof-robust-sampling}-- are proved in \cref{sec:calibration-second-moment,sec:second-moment-robust}.

Lastly, in \cref{sec:noisy-reference-preparation}, we discuss the modification in the case of noisy input states in the calibration stage.

%%% =======================================
\subsection{Calibration}
\label{sec:calibration}
%%% =======================================

Let us briefly review the notation.
Under the \ac{GTM} assumption, the noisy measurement channel becomes, by Schur's lemma, 
\begin{equation}
	\label{eq:noisy-measurement-channel-decomposition}
	\widetilde \frameop
	=
	\sum_{Z \in \occset{\nm}{\np}} \int_{\U(\nm)} dg\, \omega(g)^\ad \oketbra{E_Z}{E_Z} \Lambda \omega(g)
	=
	\sum_{k = 0}^{\min(\np, \nm - \np)} f_k \mathcal P_k \,,
\end{equation}
where $f_k \equiv \frac{1}{d_k} \sum_{Z \in \occset{\nm}{\np}} \osandwich{E_Z}{\Lambda \mathcal P_k}{E_Z}$ are the eigenvalues of $\widetilde \frameop$.
We assume the implementation of the reference state $\ket{R}$ is ideal.
Then, we consider the single-shot estimator of $f_k$ defined as
\begin{equation}
	\label{eq:estimator_calibration_Q_k}
	\tilde s_k (g, Z)
	\coloneqq
	\frac{\osandwich{E_R}{\mathcal P_k \circ \omega(g)^\ad}{E_Z}}{\obraket{E_R}{\mathcal P_k(E_R)}}
	\equiv
	\frac{\osandwich{\mathcal P_k(E_R)}{\omega(g)^\ad}{E_Z}}{\norm{ \mathcal P_k(E_R) }_2^2} \,,
\end{equation}
with
\begin{equation}
	\label{eq:estimator_calibration_normalization}
	\norm{ \mathcal P_k(E_R) }_2^2
	\equiv
	\osandwich{E_R}{\mathcal P_k}{E_R}
	=
	\binom{\nm}{\np}^{-1} d_k s_k
	=
	\frac{\binom{\nm}{k} - \binom{\nm}{k - 1}}{\binom{\nm}{\np}}
	\,,
\end{equation}
where $d_k \equiv \Tr \mathcal P_k = \binom{\nm}{k}^{2}-\binom{\nm}{k-1}^{2}$ \cite{west2026classicalshadowsarbitrarygroup}, and $s_k = \binom{\nm + 1}{k}^{-1}$ \cite{lowClassicalShadowsFermions2024}.
This estimator is unbiased.
In fact, denoting with $\EE_{\mathrm{noisy}}$ the expectation with respect to the noisy distribution $\tilde p(g, Z) \coloneqq \Tr[ E_Z \Lambda \circ \omega(g)(E_R) ]$, we have
\begin{equation}
	\begin{aligned}
		\EE_\mathrm{noisy}[\tilde s_k]
		&=
		\frac{1}{\norm{ \mathcal P_k(E_R) }_2^2} \int d g \sum_{Z \in \occset{\nm}{\np}} \tilde p(g, Z) \Tr[E_R \mathcal P_k \circ \omega(g)^\ad(E_Z)]
		=
		\frac{1}{\norm{ \mathcal P_k(E_R) }_2^2} \Tr[E_R \mathcal P_k \circ \widetilde\frameop(E_R)]
		=
		f_k.
	\end{aligned}
\end{equation}
In particular, note that $\tilde s_k(g, Z)$ depends on the noise $\Lambda$ via the classical snapshots $(g, Z)$.
Also note that, up to renormalization, $\tilde s_k(g, Z)$ corresponds to the filter function appearing in \cite{heinrich2023randomizedbenchmarking}.
The main purpose of this section is to provide an efficiently computable expression for $\tilde s_k(g, Z)$.
We will need the following simple observation:
\begin{lemma}
	\label{lem:calibration-span-equality}
	For every $0 \leq k \leq \np$, $\linspan \left\{ \binom{N_R}{\ell} \right\}_{\ell = 0}^{k} = \linspan \left\{ \mathcal P_j(E_R) \right\}_{j = 0}^{k}$.
\end{lemma}
\begin{proof}
	Let $0 \leq \ell \leq \np$,
	and recall that $\gamma_\ell^\ad$ is $\U(\nm)$-equivariant, cf.~\cref{eq:gamma-equivariance}.
	Given the decomposition of $\omega_\ell^\nm$ into the \acp{irrep} $\lambda_0, \ldots, \lambda_\ell$, Schur's lemma implies $\gamma_\ell^\ad\bigl(\End(\focksec{\nm}{\ell})\bigr) \subseteq \bigoplus_{j = 0}^{\ell} \ran(\mathcal P_j)$.
	In particular, $\binom{N_R}{\ell} \in \bigoplus_{j = 0}^{\ell} \ran(\mathcal P_j)$, cf.~\cref{eq:gamma-adjoint-number,}.
	Moreover, by \eqref{eq:gamma-equivariance}, Schur's lemma implies that $\gamma_\ell^\ad \circ \gamma_\ell$ acts as a scalar on $\ran(\mathcal P_j)$.
	Hence, $\linspan \left\{ \binom{N_R}{\ell} \right\}_{\ell = 0}^{k} \subseteq \linspan \left\{ \mathcal P_j(E_R) \right\}_{j = 0}^{k}$.
	Note that the reverse inclusion holds as well since $N_R$ has distinct eigenvalues $0, \dots, \np$ and the operators $\binom{N_R}{\ell}$ are linearly independent, as these are polynomials of degree $\ell = 0, \dots, k$.
\end{proof}
We will also need the following combinatorial result:
\begin{lemma}
	\label{lem:number-operator-moments}
	For $0 \leq \ell, s \leq \np$, we have
	\begin{equation}
		\label{eq:number-operator-moments}
		\Tr\!\left[\binom{N_R}{\ell} \binom{\np \1 - N_R}{s}\right]
		=
		\binom{\np}{\ell} \binom{\np - \ell}{s} \binom{\nm - \ell - s}{\np - \ell} \,,
	\end{equation}
	where the binomial coefficients are intended to be zero outside the usual domain of definition.
\end{lemma}
\begin{proof}
	For every $Y \in \occset{\nm}{\np}$, we have $N_R\ket{Y} = \abs{Y \cap R}\ket{Y}$.
	If $\ell + s > \np$, then $\binom{\abs{Y \cap R}}{\ell}\binom{\np - \abs{Y \cap R}}{s} = 0$ for every $Y$, and both sides of \cref{eq:number-operator-moments} vanish.
	For $\ell + s \leq \np$, grouping the occupation sets by $k = \abs{Y \cap R}$ gives
	\begin{equation}
		\begin{aligned}
			\Tr\!\left[\binom{N_R}{\ell} \binom{\np \1 - N_R}{s}\right]
			&=
			\sum_{Y \in \occset{\nm}{\np}} \sandwich{Y}{\binom{N_R}{\ell} \binom{\np \1 - N_R}{s}}{Y} \\
			&=
			\sum_{Y \in \occset{\nm}{\np}} \binom{\abs{Y \cap R}}{\ell} \binom{\np - \abs{Y \cap R}}{s} \\
			&=
			\sum_{k = \ell}^{\np - s} \binom{\np}{k} \binom{\nm - \np}{\np - k} \binom{k}{\ell} \binom{\np - k}{s} \\
			&=
			\binom{\np}{\ell}\binom{\np - \ell}{s} \sum_{k = \ell}^{\np - s} \binom{\np - \ell - s}{k - \ell} \binom{\nm - \np}{\np - k} \\
			&=
			\binom{\np}{\ell}\binom{\np - \ell}{s} \sum_{j = 0}^{\np - \ell - s} \binom{\np - \ell - s}{j} \binom{\nm - \np}{\np - \ell - j} \\
			&=
			\binom{\np}{\ell}\binom{\np - \ell}{s}\binom{\nm - \ell - s}{\np - \ell}.
		\end{aligned}
	\end{equation}
	The third equality counts the $\binom{\np}{k}\binom{\nm - \np}{\np - k}$ occupation sets with $\abs{Y \cap R} = k$.
	The fourth equality follows from the identity $\binom{\np}{k} \binom{k}{\ell} \binom{\np - k}{s} = \binom{\np}{\ell} \binom{\np - \ell}{s} \binom{\np - \ell - s}{k - \ell}$,	and the last uses Vandermonde's identity.
\end{proof}
Note that $\binom{\np \1 - N_R}{s}$ is a polynomial of degree at most $s$, hence, $\binom{\np \1 - N_R}{s} \in \linspan \left\{ \binom{N_R}{\ell} \right\}_{\ell = 0}^{s}$ for $0 \leq s \leq \np$.
Then, $\norm{ \mathcal P_k(E_R) }_2^{-2} \mathcal P_k (E_R)$ can be expressed as follows:
\begin{proposition}
	\label{prop:Qk-expansion}
	For any $0 \leq k \leq \np$, we have
	\begin{equation}
		\label{eq:Qk-expansion}
		\frac{\mathcal P_k(E_R)}{\norm{ \mathcal P_k(E_R) }_2^2}
		=
		\sum_{\ell = 0}^{k} \frac{(-1)^{k - \ell} \binom{\np - \ell}{k - \ell} \binom{\nm - k + 1}{\ell}}{\binom{\nm - \np}{k} \binom{\np}{\ell}} \binom{N_R}{\ell} \,
		.
	\end{equation}
\end{proposition}
\begin{proof}
	By \cref{lem:calibration-span-equality}, $\mathcal P_k(E_R)/\norm{ \mathcal P_k(E_R) }_2^2 = \sum_{\ell = 0}^{k} c_{k \ell} \binom{N_R}{\ell}$ for $c_{k \ell} \in \RR$.
	In particular, we have, cf.~\cref{eq:estimator_calibration_Q_k},
	\begin{equation}
		\label{eq:normalization-Q_k-prop}
		\sum_{\ell = 0}^{k} c_{k \ell} \binom{\np}{\ell}
		=
		\sum_{\ell = 0}^{k} c_{k \ell} \sandwich{R}{\binom{N_R}{\ell}}{R}
		=
		1 \,.
	\end{equation}
	Next, recall that
	$\binom{\np \1 - N_R}{j}$ and $\binom{N_R}{j}$ are both polynomials of degree $j$ in $N_R$.
	Hence, $\linspan \left\{ \binom{\np \1 - N_R}{j} \right\}_{j = 0}^{s} = \linspan \left\{ \binom{N_R}{j} \right\}_{j = 0}^{s}$ for $0 \leq s < k$.
	This also implies that $\mathcal P_k(E_R)$ is orthogonal to $\binom{\np \1 - N_R}{s}$ for $s < k$, i.e., by \cref{lem:number-operator-moments},
	\begin{equation}
		\begin{aligned}
			\Tr\!\left[\binom{\np \1 - N_R}{s} \mathcal P_k(E_R)\right]
			&\propto
			\sum_{\ell = 0}^{k} c_{k \ell} \Tr\!\left[\binom{\np \1 - N_R}{s} \binom{N_R}{\ell}\right] \\
			&=
			\sum_{\ell = 0}^{k} c_{k\ell} \binom{\np}{\ell} \binom{\np - \ell}{s} \binom{\nm - \ell - s}{\np - \ell} \\
			&=
			0 \,.
		\end{aligned}
	\end{equation}
	For $k = 0$, the normalization gives $c_{00} = 1$, in agreement with \cref{eq:Qk-expansion}.
	For $1 \leq k \leq \np$, we show that the $k$ orthogonality relations determine $c_{k0}, \ldots, c_{kk}$ up to a common factor, which we fix using the normalization of the coefficients.
	To this end, define the polynomials $p_s(x) \coloneqq \binom{\np - x}{s} \binom{\nm - x - s}{k - 1 - s}$
	and observe that
	\begin{equation}
		\binom{\np - \ell}{s}
		\binom{\nm - \ell - s}{\np - \ell}
		=
		\frac{(k - 1 - s)!}{(\nm - \np - s)!}
		\frac{(\nm - k + 1 - \ell)!}{(\np - \ell)!}
		p_s(\ell).
	\end{equation}
	Moreover, note that
	\begin{equation}
		\begin{aligned}
			p_s(\np - j)
			&=
			\binom{j}{s} \binom{\nm - \np + j - s}{k - 1 - s}
			=
			\begin{cases}
				0 \,, & j < s \,, \\
				\binom{\nm - \np}{k - 1 - s} \,, & j = s \,,
			\end{cases}
		\end{aligned}
	\end{equation}
	which implies the matrix $\big( p_s(\np - j) \big)_{j, s = 0}^{k - 1}$ is triangular with nonzero diagonal.
	Hence, the polynomials $p_0, \ldots, p_{k - 1}$ --each of degree $k - 1$-- form a basis of the polynomials of degree less than $k$.
	Then, the orthogonality relations above become
	\begin{equation}
		\label{eq:Qk-binomial-orthogonality}
		\sum_{\ell = 0}^{k} c_{k \ell} \frac{(\nm - k + 1 - \ell)!}{(\np - \ell)!} \binom{\np}{\ell} p(\ell)
		=
		0
	\end{equation}
	for every polynomial $p$ of degree less than $k$.
	In particular, let us choose $p(x) = \binom{x}{j}$ with $0 \leq j < k$.
	Since $\binom{\ell}{j} = 0$ for $\ell < j$ and $\frac{(\nm - k + 1 - j)!}{(\np - j)!} \binom{\np}{j} > 0$ for $\ell = j$, this system has rank $k$. Its solutions therefore form a one-dimensional space.
	Since the latter system is triangular, each solution is determined by $c_{kk}$.
	In fact, observe that
	\begin{equation}
		\begin{aligned}
			\sum_{\ell = j}^{k} (-1)^{k - \ell} \binom{\ell}{j} \binom{k}{\ell}
			&=
			\binom{k}{j} \sum_{\ell = j}^{k} (-1)^{k - \ell} \binom{k - j}{\ell - j}
			=
			\binom{k}{j} (1 - 1)^{k - j}
			=
			0 \,.
		\end{aligned}
	\end{equation}
	Hence, $\frac{(m-k+1-\ell)!}{(\eta-\ell)!}\binom{\eta}{\ell}c_{k\ell} = \alpha  (-1)^{k-\ell}\binom{k}{\ell}$ is the general solution for \cref{eq:Qk-binomial-orthogonality}, for $0 \leq \ell \leq k$ and for some $\alpha \in \RR$.
	In particular, $c_{kk} = \frac{(\np - k)!}{(\nm - 2k + 1)!} \binom{\np}{k}^{-1} \alpha$, so we have
	\begin{equation}
		\label{eq:Qk-coefficients-before-normalization}
		\begin{aligned}
			\binom{\np}{\ell} c_{k \ell}
			=
			(-1)^{k - \ell} \binom{\np}{k} \binom{k}{\ell} \frac{(\nm - 2 k + 1)! (\np - \ell)!}{(\np - k)! (\nm - k + 1 - \ell)!} c_{kk}
			=
			(-1)^{k - \ell} \binom{\nm - k + 1}{k}^{-1} \binom{\np}{k} \binom{\np - \ell}{k - \ell} \binom{\nm - k + 1}{\ell} c_{kk} \,.
		\end{aligned}
	\end{equation}
	Next, for a formal variable $t$, denote with $[t^j]$ the coefficient of $t^j$ in a formal power series.
	Then, \cite[Sec.~1.2, Eq.~(1.20)]{stanley2012enumerative} gives
	\begin{equation}
		\begin{aligned}
			[t^{k - \ell}] (1 - t)^{k - \np - 1}
			=
			[t^{k - \ell}] \sum_{j = 0}^{\infty} \binom{\np - k + j}{j} t^j
			=
			\binom{\np - \ell}{k - \ell} > 0 \,,
		\end{aligned}
	\end{equation}
	for $0 \leq \ell \leq k$.
	Hence, 
	\begin{equation}
		\begin{aligned}
			\sum_{\ell = 0}^{k} (-1)^{k - \ell} \binom{\np - \ell}{k - \ell} \binom{\nm - k + 1}{\ell}
			&=
			(-1)^k [t^k] (1 - t)^{\nm - k + 1} (1 - t)^{k - \np - 1} \\
			&=
			(-1)^k [t^k] (1 - t)^{\nm - \np} \\
			&=
			\binom{\nm - \np}{k} \,.
		\end{aligned}
	\end{equation}
	Lastly, by \cref{eq:normalization-Q_k-prop,eq:Qk-coefficients-before-normalization},
	\begin{equation}
		\begin{aligned}
			1
			=
			\sum_{\ell = 0}^{k} \binom{\np}{\ell} c_{k \ell}
			=
			\binom{\nm - k + 1}{k}^{-1} \binom{\np}{k} \binom{\nm - \np}{k} c_{kk} \,,
		\end{aligned}
	\end{equation}
	i.e., $c_{kk} = \binom{\np}{k}^{-1} \binom{\nm - \np}{k}^{-1} \binom{\nm - k + 1}{k}$, and the assertion follows by plugging this expression for $c_{kk}$ into \cref{eq:Qk-coefficients-before-normalization}.
\end{proof}
We can now express the estimator \eqref{eq:estimator_calibration_Q_k} in terms of elementary symmetric polynomials.
\begin{theorem}
	\label{thm:calibration-estimator-appendix}
	Let $g \in \U(\nm)$ and define $X_{Z, g, R} \equiv g_{Z, R} g_{Z, R}^\ad$.
	Then, \cref{eq:estimator_calibration_Q_k} admits the following polynomial expansion:
	\begin{equation}
		\label{eq:estimator_noisy_eigenvalues-appendix}
		\tilde s_k (g, Z)
		=
		\frac{1}{\binom{\nm - \np}{k}} \sum_{\ell = 0}^k (-1)^{k - \ell} \frac{\binom{\np - \ell}{k - \ell} \binom{\nm - k + 1}{\ell}}{\binom{\np}{\ell}} e_\ell (X_{Z, g, R}) \,,
	\end{equation}
	where $e_\ell (X)$ denotes the $\ell$th elementary symmetric polynomial.
\end{theorem}
\begin{proof}
	As in \cref{thm:overlap-spinless-ideal-app}, choose $g_Z$ such that $g_Z \ket{j} = \ket{z_j}$ for $j \in R$ and set $w \equiv g_Z^\ad g$, so that $w_{R, R} = g_{Z, R}$.
	Then, by \cref{prop:Qk-expansion}, we have
	\begin{equation}
		\begin{aligned}
			\tilde s_k(g, Z)
			&=
			\frac{\osandwich{\mathcal P_k(E_R)}{\omega(g)^\ad}{E_Z}}{\norm{ \mathcal P_k(E_R) }_2^2}
			=
			\sum_{\ell = 0}^{k} c_{k \ell} \Tr \left[ \binom{N_R}{\ell} \omega(g)^\ad(E_Z)  \right]
			=
			\sum_{\ell = 0}^{k} c_{k \ell} \sandwich{R}{\tau(w) \binom{N_R}{\ell} \tau(w)^\ad}{R} \,,
		\end{aligned}
	\end{equation}
	where the coefficients $c_{k \ell}$ are given in \cref{eq:Qk-expansion}.
	Then, by \cref{lem:slater-generating-polynomial}, we have $\sandwich{R}{\tau(w) \binom{N_R}{\ell} \tau(w)^\ad}{R} = d_\ell(\1_\np, X_{Z, g, R})$.
	Therefore, the assertion follows since $d_\ell(\1_\np, X_{Z, g, R}) = e_\ell(X_{Z, g, R})$.
\end{proof}
Then, the single-shot estimator $\tilde s_k(g, Z)$ can be computed using the strategy described by \citet[Thm.~3]{west2026particlepreservingfermionicshadowsmodeindependent}, as the elementary symmetric polynomials $e_\ell(X_{Z,g,R})$ can be computed once per snapshot from the $\np \times \np$ matrix $X_{Z, g, R}$ in time $\LandauO(\np^3)$.

%%%=============================================
\subsection{Robust estimators}
\label{sec:robust_estimators}
%%%=============================================

Let $\{(g_a, Z_a) \}_{a = 1}^{\ncal}$ be the classical snapshots obtained from the calibration experiment on $E_R$ and consider the empirical average, cf.~\cref{eq:calibrated-frame-methods},
\begin{equation}
	\label{eq:calibrated-frame-appendix}
	\hat f_k
	\coloneqq
	\frac{1}{\ncal} \sum_{a = 1}^{\ncal} \tilde s_k (g_a, Z_a) \,, \qquad \widehat \frameop
	\coloneqq
	\sum_{k = 0}^\np \hat f_k \mathcal P_k \,,
\end{equation}
where $\tilde s_k$ is the single-shot estimator \eqref{eq:estimator_calibration_Q_k}.
$\widehat \frameop$ is the estimated noisy measurement channel that we use now to construct the robust estimator, defined as $E_{\phi, R}^\mathrm{rob} (g, Z) \coloneqq \Tr[\ketbra{R}{\phi} \widehat \frameop^{-1} \circ \omega(g)^\ad E_{Z}]$, cf.~\cref{eq:robust-estimator-methods}.
Recall that, ideally, $s_k = \frac{1}{d_k} \sum_{Z \in \occset{\nm}{\np}} \osandwich{E_Z}{\mathcal P_k}{E_Z}$ \cite{heinrich2023randomizedbenchmarking}, and $\norm{ \mathcal P_k(E_R) }_2^2 = \binom{\nm}{\np}^{-1} d_k s_k$, cf.~\cref{eq:estimator_calibration_normalization}.
Now, \cref{prop:Qk-expansion} gives
\begin{equation}
	\label{eq:robust-reference-inverse}
	\begin{aligned}
		\widehat \frameop^{-1} (E_R)
		&=
		\sum_{k = 0}^\np \frac{\mathcal P_k(E_R)}{\hat f_k} \\
		&=
		\sum_{k = 0}^\np \sum_{\ell = 0}^k \frac{\norm{ \mathcal P_k(E_R) }_2^2}{\hat f_k} c_{k \ell} \binom{N_R}{\ell} \\
		&=
		\sum_{\ell = 0}^\np \left( \sum_{k = \ell}^\np \frac{\norm{ \mathcal P_k(E_R) }_2^2}{\hat f_k} c_{k \ell} \right) \binom{N_R}{\ell} \\
		&=
		\sum_{\ell = 0}^\np c_\ell \binom{N_R}{\ell} \,,
	\end{aligned}
\end{equation}
where $c_\ell \equiv \sum_{k = \ell}^\np \frac{\norm{ \mathcal P_k(E_R) }_2^2}{\hat f_k} c_{k \ell}$ depends only on the calibration, $\np$, and $\nm$.
They can be computed once and used for all subsequent classical snapshots and target Slater determinants.
The following result applies on the event that $\widehat{\frameop}$ is invertible, which holds with high probability under the assumptions of \cref{thm:robust-sampling-methods}:
\begin{theorem}
	\label{thm:robust-slater-estimators-appendix}
	Let $\ket{\phi} = \tau(g_\phi)\ket{R}$ be a Slater determinant and set $C_\phi = (g_\phi^\ad)_{R, R}$.
	Let $(g, Z)$ be a classical snapshot, and let $g_Z \in \U(\nm)$ such that $g_Z\ket{j} = \ket{z_j}$ for all $j \in R$. 
	Set $X_\phi(g_Z^\ad g) = (g g_\phi)_{Z, R}^\ad g_{Z, R}$, and assume $\widehat \frameop$ is invertible.
	Then, \cref{eq:robust-estimator-methods} admits the following polynomial expansion:
	\begin{equation}
		\label{eq:robust-slater-estimator-overlap}
		E_{\phi, R}^{\mathrm{rob}} (g, Z)
		=
		\sum_{\ell = 0}^\np c_\ell d_\ell (C_\phi, X_\phi(g_Z^\ad g)) \,,
	\end{equation}
	where $d_\ell$ are the mixed determinant coefficients introduced in \cref{def:mixed-determinant-coefficients}.
\end{theorem}
\begin{proof}
	Set $w \coloneqq g_Z^\ad g$.
	Since $\widehat \frameop^{-1}$ is in the commutant of $\omega$, by \cref{eq:robust-reference-inverse}, we have
	\begin{equation}
		\label{eq:robust-transition-moments}
		\begin{aligned}
			E_{\phi, R}^{\mathrm{rob}}(g, Z)
			&=
			\sandwich{\phi}{\bigl(\widehat{\frameop}^{-1} \circ \omega(g)^\ad\bigr)(E_Z)}{R} \\
			&=
			\sandwich{\phi}{\bigl(\omega(w)^\ad \circ \widehat{\frameop}^{-1}\bigr)(E_R)}{R} \\
			&=
			\sum_{\ell = 0}^\np c_\ell \sandwich*{\phi}{\omega(w)^\ad\!\left(\binom{N_R}{\ell}\right)}{R} \\
			&=
			\sum_{\ell = 0}^\np c_\ell \sandwich*{\phi}{\tau(w)^\ad \binom{N_R}{\ell} \tau(w)}{R} \,.
		\end{aligned}
	\end{equation}
	Therefore, the assertion follows by \cref{lem:slater-generating-polynomial}.
\end{proof}
Lastly, we remark that \cref{eq:robust-slater-estimator-overlap} can be computed in time $\LandauO(\nm \np^2)$ thanks to \cref{prop:mixed-determinant-computation}, cf.~\cref{cor:runtime-shadow-estimator}.

%%% =========================
\subsection{Second moment bound for calibration}
\label{sec:calibration-second-moment}

We assume $\np \leq \nm / 2$.
For the single-shot estimator $\tilde s_k(g, Z)$ \eqref{eq:estimator_calibration_Q_k}, we use the following notation for the second moment with respect to the ideal distribution:
\begin{equation}
	\EE_\mathrm{ideal} \left[ \tilde s_k^2 \right]
	\coloneqq
	\sum_{Z \in \occset{\nm}{\np}} \int_{\U(\nm)} dg\, 
	\tilde s_k(g, Z)^2 \osandwich{E_Z}{\omega(g)}{E_R}
	\,.
\end{equation}
(compare with average with respect to noisy distribution, cf.~\cref{sec:calibration}).
To bound the noisy second moment, it is useful to introduce the following:
For $\alpha, \beta > -1$, the Jacobi polynomials $P_j^{(\alpha, \beta)}$ of degree $j \geq 0$ form an orthogonal basis of $\L^2([-1, 1], (1 - x)^\alpha (1 + x)^\beta \, dx)$ \cite[\S18.2]{NIST:DLMF}, with normalization $P_j^{(\alpha, \beta)}(1) = \binom{j + \alpha}{j}$ \cite[Table~18.6.1]{NIST:DLMF}.
For $\beta = 0, 1$, we consider the shifted Jacobi polynomials $p_j^{(\beta)}$, which form an orthonormal basis of $\L^2([0, 1], t^\beta (1 - t)^{\nm - 2 \np} \, dt)$.
They admit the following explicit expressions \cite[Table~18.3.1]{NIST:DLMF}
\begin{equation}
	\begin{aligned}
		p_j^{(0)}(t)
		&=
		\sqrt{\nm - 2 \np + 2 j + 1} \, P_j^{(\nm - 2 \np, 0)}(2 t - 1), \\
		p_j^{(1)}(t)
		&=
		\sqrt{\frac{(\nm - 2 \np + 2 j + 2)(\nm - 2 \np + j + 1)}{j + 1}} \, P_j^{(\nm - 2 \np, 1)}(2 t - 1).
	\end{aligned}
\end{equation}
The following proposition summarizes the properties we will need.
\begin{proposition}
	The shifted Jacobi polynomials defined above satisfy the following properties:
	\begin{enumerate}
		\item
		For $j \geq 0$, $p_j^{(0)}$ has the monomial expansion
		\begin{equation}
			\label{eq:calibration-jacobi-monomial-expansion}
			p_j^{(0)}(t)
			=
			\sum_{\ell = 0}^j a_{j\ell} t^\ell,
		\end{equation}
		where $a_{jj} > 0$ and we set $a_{j\ell} = 0$ for $\ell > j$.
		\item
		For $\beta = 0, 1$ and $i, j \geq 0$, 
		\begin{equation}
			\label{eq:calibration-jacobi-orthonormality}
			\int_0^1 p_i^{(\beta)}(t) p_j^{(\beta)}(t) \, t^\beta (1 - t)^{\nm - 2 \np} \, dt
			=
			\delta_{ij}.
		\end{equation}
		\item
		For $j \geq 0$, 
		\begin{equation}
			\label{eq:calibration-jacobi-connection-main}
			p_j^{(1)}(t)
			=
			\sum_{i = 0}^j (-1)^{j - i} \sqrt{\frac{(\nm - 2 \np + 2 i + 1)(\nm - 2 \np + 2 j + 2)}{(j + 1)(\nm - 2 \np + j + 1)}} \, p_i^{(0)}(t).
		\end{equation}
	\end{enumerate}
\end{proposition}
The first two properties follow from the leading coefficient and squared norm in  \cite[Table~18.3.1]{NIST:DLMF}, with $x = 2 t - 1$ and the positive normalization factors in the definition of $p_j^{(\beta)}$.
For $j \geq 1$, the recurrence relation \cite[Eq.~(18.9.5)]{NIST:DLMF} at $\beta = 0$ gives
\begin{equation}
	\begin{aligned}
		(\nm - 2 \np + j + 1) P_j^{(\nm - 2 \np, 1)}(2 t - 1)
		&=
		(2 j + \nm - 2 \np + 1) P_j^{(\nm - 2 \np, 0)}(2 t - 1) - (\nm - 2 \np + j) P_{j - 1}^{(\nm - 2 \np, 1)}(2 t - 1) \\
		&=
		\sum_{i = 0}^{j} (-1)^{j - i} (2 i + \nm - 2 \np + 1) P_i^{(\nm - 2 \np, 0)}(2 t - 1).
	\end{aligned}
\end{equation}
The second equality follows by iteration of the previous line, with $P_0^{(\nm - 2 \np, 0)} = P_0^{(\nm - 2 \np, 1)} = 1$, which also gives the identity for $j = 0$.
The normalization factors in the definition of $p_j^{(\beta)}$ then give \cref{eq:calibration-jacobi-connection-main}.

We will need the following technical result about $\tilde s_k(g, Z)$, which we prove by adapting the strategy employed by \cite[Lemma~7]{west2026particlepreservingfermionicshadowsmodeindependent} to evaluate the second moment of the fidelity estimator:
\begin{lemma}
	\label{lem:calibration-jacobi-second-moment-main}
	For $0 \leq k \leq \np$, we have
	\begin{equation}
		\label{eq:calibration-jacobi-second-moment-main}
		\EE_\mathrm{ideal}[\tilde s_k^{\,2}]
		=
		s_k^2 \frac{(\np + 1)(\nm - \np + 1)}{\nm + 2} \sum_{\ell = 0}^k \left(\frac{1}{\np + 1 - \ell} + \frac{1}{\nm - \np + 1 - \ell}\right) 
		\leq 
		s_k^2 (k + 1) H_{k + 1} \,.
	\end{equation}
\end{lemma}
\begin{proof}
	Set $X_{R, g, R} = g_{R, R} g_{R, R}^\ad$.
	By Haar invariance,
	\begin{equation}
		\label{eq:calibration-ideal-second-moment-haar}
		\begin{aligned}
			\EE_\mathrm{ideal}[\tilde s_k^{\,2}]
			&=
			\sum_{Z \in \occset{\nm}{\np}} \int_{\U(\nm)} dg\,
			\osandwich{E_Z}{\omega(g)}{E_R} \, \tilde s_k(g, Z)^2 \\
			&=
			\binom{\nm}{\np} \int_{\U(\nm)} dg\, \abs{\det g_{R, R}}^2 \, \tilde s_k(g, R)^2 \\
			&=
			\binom{\nm}{\np} \int_{\U(\nm)} dg\, \det X_{R, g, R} \tilde s_k(g, R)^2.
		\end{aligned}
	\end{equation}
	Let $x(g) \coloneqq (x_1(g), \ldots, x_\np(g))$ be the (tuple of) eigenvalues of $X_{R, g, R}$ and let $\Delta(x) = \prod_{i < j}(x_j - x_i)$.
	Then, we have \cite[Eq.~(4.2)]{kieburg2016singular},
	\begin{equation}
		\label{eq:calibration-jacobi-density}
		\begin{aligned}
			\EE_\mathrm{ideal}[\tilde s_k^{\,2}]
			&=
			\binom{\nm}{\np} \int_{\U(\nm)} dg\, \left( \prod_{i=1}^\np x_i(g) \right) \tilde s_k(g, R)^2
			=
			\binom{\nm}{\np} 
			\frac{\displaystyle \int_{[0, 1]^\np} d^\np x \, \Delta(x)^2 \prod_{i = 1}^\np \bigl[x_i (1 - x_i)^{\nm - 2 \np}\bigr] \left(\sum_{\ell = 0}^{k} c_{k\ell}\,e_\ell(x)\right)^2}
			{\displaystyle \int_{[0, 1]^\np} d^\np x \, \Delta(x)^2 \prod_{i = 1}^\np (1 - x_i)^{\nm - 2 \np}} \,,
		\end{aligned}
	\end{equation}
	where we also used \cref{thm:calibration-estimator-appendix}.
	To evaluate the integrals, for $0 \leq k \leq \np$, let $S_k = \{0, \ldots, \np\} \setminus \{\np - k\}$ and define $\Delta_{S_k}(x) \coloneqq \det[x_i^j]_{1 \leq i \leq \np,\, j \in S_k}$ and  $D_k(x) \coloneqq \det[p_j^{(0)}(x_i)]_{1 \leq i \leq \np,\, j \in S_k}$.
	By the identity preceding \cite[Eq.~(A74)]{west2026particlepreservingfermionicshadowsmodeindependent},
	\begin{equation}
		\label{eq:calibration-monomial-alternant}
		e_k(x_1, \ldots, x_\np)
		=
		\frac{\Delta_{S_k}(x)}{\Delta(x)}
		\,.
	\end{equation}
	We now show that $\tilde s_k(g, R) \propto D_k(x) / \Delta(x)$.
	For this purpose, first note that, by \cref{eq:calibration-jacobi-monomial-expansion} and Cauchy--Binet identity \eqref{eq:cauchy-binet-minors},
	\begin{equation}
		\begin{aligned}
			\frac{D_k(x)}{\Delta(x)}
			&=
			\frac{1}{\Delta(x)} \det\!\left[\sum_{r = 0}^\np x_i^r a_{jr}\right]_{1 \leq i \leq \np,\, j \in S_k} \\
			&=
			\sum_{\ell = 0}^\np \det[a_{jr}]_{j \in S_k,\, r \in S_\ell} \frac{\Delta_{S_\ell}(x)}{\Delta(x)} \\
			&=
			\sum_{\ell = 0}^\np \det[a_{jr}]_{j \in S_k,\, r \in S_\ell} \, e_\ell(x) \,.
		\end{aligned}
	\end{equation}
	Then, observe that, for $\ell>k$, $\sum_{r \in S_\ell} r - \sum_{j \in S_k} j = (\np - k) - (\np - \ell) = \ell - k > 0$.
	Thus, every term in $\det[a_{jr}]_{j\in S_k,\,r\in S_\ell}$ contains a factor $a_{jr}$ with $r>j$. Since $[a_{jr}]$ is lower triangular, the determinant vanishes, which implies
	\begin{equation}
		\label{eq:D_k-function-of-el_symm_pol}
		\frac{D_k(x)}{\Delta(x)}
		=
		\sum_{\ell = 0}^k \det[a_{jr}]_{j \in S_k,\, r \in S_\ell} \, e_\ell(x).
	\end{equation}
	Note that the latter relation can be inverted.
	Hence, $e_\ell \in \linspan\{D_0/\Delta, \dots, D_\ell/\Delta\}$.
	Next, for $0 \leq k,k^\prime \leq \np$ with $k^\prime \neq k$, we note that, by \cite[Eq.~(4.2)]{kieburg2016singular}
	\begin{equation}
		\begin{aligned}
			\left(\int_{[0, 1]^\np} \Delta(x)^2 \prod_{i = 1}^\np (1 - x_i)^{\nm - 2 \np} \, d^\np x\right) \int_{\U(\nm)} dg\, \frac{D_k(x(g)) D_{k'}(x(g))}{\Delta(x(g))^2}
			&=
			\int_{[0, 1]^\np} D_k(x) D_{k'}(x) \prod_{i = 1}^\np (1 - x_i)^{\nm - 2 \np} \, d^\np x \\
			&=
			\np! \det\!\left[\int_0^1 p_i^{(0)}(t) p_j^{(0)}(t) (1 - t)^{\nm - 2 \np} \, dt\right]_{i \in S_k,\, j \in S_{k'}} \\
			&=
			\np! \det[\delta_{ij}]_{i \in S_k,\, j \in S_{k'}} \\
			&=
			0 \,,
		\end{aligned}
	\end{equation}
	where the second equality follows from Andr\'eief's identity \cite[Lemma~3.2.3]{anderson2009introduction}.
	The third equality follows from \cref{eq:calibration-jacobi-orthonormality}.
	In the last line, the determinant vanishes, as the $i = (\np - k')$-th row is zero since $i \in S_k$ but $i \notin S_{k'}$.
	
	The latter implies $D_k / \Delta$ and $D_{k'} / \Delta$ are orthogonal in $\L^2(\U(\nm), dg)$.
	Hence, $D_k / \Delta \in \linspan\{e_0, \ldots, e_{k - 1}\}^\perp$.
	By \cref{lem:calibration-span-equality}, we may write $\binom{N_R}{\ell} = \sum_{j = 0}^{\ell} b_{\ell j} \mathcal P_j(E_R)$ for suitable coefficients $b_{\ell,j}$.
	Then, cf.~\cref{eq:gen-function-mixed-det-coeffs},
	\begin{equation}
		\begin{aligned}
			e_\ell(x(g))
			&=
			\Tr\!\left[\binom{N_R}{\ell} \, \omega(g)^\ad(E_R)\right]
			=
			\sum_{j = 0}^{\ell} b_{\ell j} \, \osandwich{\mathcal P_j(E_R)}{\lambda_j(g)}{\mathcal P_j(E_R)}.
		\end{aligned}
	\end{equation}
	As $\tilde s_k(g, R)$ can be viewed as a matrix coefficient of $\lambda_k$, cf.~\cref{eq:estimator_calibration_Q_k}, Schur orthogonality relations yield, for $0 \leq \ell < k \leq \np$,
	\begin{equation}
		\int_{\U(\nm)} dg\,
		\overline{\tilde s_k(g, R)} \,
		e_\ell(X_{R, g, R})
		=
		0 \,, \qquad
		\int_{\U(\nm)} dg\, \tilde s_k(g, R)^2
		=
		\frac{1}{d_k} \,,
	\end{equation}
	which imply $\tilde s_k(g, R) \in \linspan\{e_0, \ldots, e_{k - 1}\}^\perp$.
	Thus, since $\tilde s_k(g, R) = \sum_{\ell = 0}^k c_{k \ell} e_\ell (X_{R, g, R})$ by \cref{thm:calibration-estimator-appendix}, it follows that $\tilde s_k(g, R) = C_k \frac{D_k(x)}{\Delta(x)}$ for some coefficient $C_k \in \RR \setminus \{0\}$.

	Define now the $(\np + 1) \times (\np + 1)$ Gram matrix
	\begin{equation}
		\label{eq:calibration-jacobi-gram-main}
		J_{ij}
		\coloneqq
		\int_0^1 dt\, p_i^{(0)}(t) p_j^{(0)}(t) \, t(1 - t)^{\nm - 2 \np} \,.
	\end{equation}
	Dividing \cref{eq:calibration-ideal-second-moment-haar} by $\binom{\nm}{\np} \int_{\U(\nm)} dg\, \tilde s_k(g, R)^2$, we obtain
	\begin{equation}
		\label{eq:calibration-jacobi-integral-ratio}
		\begin{aligned}
			\binom{\nm}{\np}^{-1} \frac{\EE_\mathrm{ideal}[\tilde s_k^{\,2}]}{\displaystyle \int_{\U(\nm)} dg\, \tilde s_k(g, R)^2}
			&=
			\frac{\displaystyle \int_{\U(\nm)} dg\, \det X_{R, g, R} \left(\frac{D_k(x(g))}{\Delta(x(g))}\right)^2}{\displaystyle \int_{\U(\nm)} dg\, \left(\frac{D_k(x(g))}{\Delta(x(g))}\right)^2} \\
			&=
			\frac{\displaystyle \int_{[0, 1]^\np} d^\np x\, D_k(x)^2 \prod_{i = 1}^\np \bigl[x_i (1 - x_i)^{\nm - 2 \np}\bigr]}{\displaystyle \int_{[0, 1]^\np} d^\np x\, D_k(x)^2 \prod_{i = 1}^\np (1 - x_i)^{\nm - 2 \np}} \\
			&=
			\frac{\np! \det[J_{ij}]_{i, j \in S_k}}{\np! \det[\delta_{ij}]_{i, j \in S_k}} \\
			&=
			\det J_{S_k, S_k} \,.
		\end{aligned}
	\end{equation}
	In the third equality, we used Andr\'eief's identity again.
	Hence, Cramer's rule at the omitted index $\np - k$, yields
	\begin{equation}
		\label{eq:calibration-jacobi-cofactor-main}
		\begin{aligned}
			\EE_\mathrm{ideal}[\tilde s_k^{\,2}]
			&=
			\frac{1}{d_k}\binom{\nm}{\np} \det J_{S_k, S_k}
			=
			\frac{1}{d_k}\binom{\nm}{\np} (\det J) \, (J^{-1})_{\np - k, \np - k} \,.
		\end{aligned}
	\end{equation}
	In particular, since $\tilde s_0 = d_0 = 1$, note that $1 = \EE_{\mathrm{ideal}}[\tilde s_0^2]  = \binom{\nm}{\np} (\det J) (J^{-1})_{\np, \np}$.
	Hence,
	\begin{equation}
	\label{eq:calibration-normalized-cofactor}
		\begin{aligned}
			\EE_{\mathrm{ideal}}[\tilde s_k^2]
			=
			\frac{\EE_{\mathrm{ideal}}[\tilde s_k^2]}{\EE_{\mathrm{ideal}}[\tilde s_0^2]}
			=
			\frac{1}{d_k} \frac{(J^{-1})_{\np - k, \np - k}}{ (J^{-1})_{\np, \np}}.
		\end{aligned}
	\end{equation}
	Let $B$ be the $(\np + 1) \times (\np + 1)$ matrix of coefficients in \cref{eq:calibration-jacobi-connection-main}, namely, $p_j^{(1)} = \sum_{i = 0}^\np B_{ji} p_i^{(0)}$ with $B_{ji} = 0$ for $i > j$.
	Since $p_0^{(1)}, \ldots, p_\np^{(1)}$ are orthonormal in $\L^2([0,1], t (1 - t)^{\nm - 2 \np}dt)$, we have, for $0 \leq j, j' \leq \np$,
	\begin{equation}
		\begin{aligned}
			\delta_{j j'}
			&=
			\int_0^1 dt\, p_j^{(1)}(t) p_{j'}^{(1)}(t) \, t (1 - t)^{\nm - 2 \np}
			=
			\sum_{i, i' = 0}^\np B_{j i} J_{i i'} B_{j' i'}
			=
			(B J B^\top)_{j j'}.
		\end{aligned}
	\end{equation}
	Thus $J^{-1} = B^\top B$.
	In particular, observe that, by \cref{eq:calibration-jacobi-connection-main},
	\begin{equation}
	\label{eq:calibration-jacobi-gram-endpoint}
		\begin{aligned}
			(J^{-1})_{\np, \np}
			&=
			(B^\top B)_{\np, \np}
			=
			B_{\np, \np}^2
			=
			\frac{(\nm + 1)(\nm + 2)}{(\np + 1)(\nm - \np + 1)}\,,
		\end{aligned}
	\end{equation}
	and
	\begin{equation}
		\label{eq:calibration-jacobi-gram-evaluation}
		\begin{aligned}
			(J^{-1})_{\np - k, \np - k}
			=
			\sum_{j = \np - k}^\np B_{j, \np - k}^2
			&=
			(\nm - 2 k + 1) \sum_{j = \np - k}^\np \frac{\nm - 2 \np + 2 j + 2}{(j + 1)(\nm - 2 \np + j + 1)} \\
			&=
			(\nm - 2 k + 1) \sum_{\ell = 0}^k \left(\frac{1}{\np + 1 - \ell} + \frac{1}{\nm - \np + 1 - \ell}\right).
		\end{aligned}
	\end{equation}
	By \cref{eq:estimator_calibration_normalization} and $s_k = \binom{\nm + 1}{k}^{-1}$, we have $d_k s_k^2 = s_k [\binom{\nm}{k} - \binom{\nm}{k - 1}] = (\nm - 2 k + 1) / (\nm + 1)$.
	Then, substituting \cref{eq:calibration-jacobi-gram-evaluation,eq:calibration-jacobi-gram-endpoint} into \cref{eq:calibration-normalized-cofactor}:
	\begin{equation}
		\begin{aligned}
			\EE_{\mathrm{ideal}}[\tilde s_k^{\,2}]
			&=
			\frac{1}{d_k}
			\frac{(\nm - 2 k + 1)(\np + 1)(\nm - \np + 1)}{(\nm + 1)(\nm + 2)}
			\sum_{\ell = 0}^{k} \left(\frac{1}{\np + 1 - \ell} + \frac{1}{\nm - \np + 1 - \ell}\right) \\[4pt]
			&=
			s_k^2 \, \frac{(\np + 1)(\nm - \np + 1)}{\nm + 2}
			\sum_{\ell = 0}^{k} \left(\frac{1}{\np + 1 - \ell} + \frac{1}{\nm - \np + 1 - \ell}\right).
		\end{aligned}
	\end{equation}
	Lastly, note that,  for $0 \leq \ell \leq k$, we have $\np + 1, \nm - \np + 1 \geq k + 1$.
	Thus,
	\begin{equation}
		\begin{aligned}
			\frac{(\np + 1)(\nm - \np + 1)}{\nm + 2} \left(\frac{1}{\np + 1 - \ell} + \frac{1}{\nm - \np + 1 - \ell}\right)
			&=
			\frac{\nm - \np + 1}{\nm + 2} \frac{\np + 1}{\np + 1 - \ell} + \frac{\np + 1}{\nm + 2} \frac{\nm - \np + 1}{\nm - \np + 1 - \ell} \\
			&\leq
			\frac{k + 1}{k + 1 - \ell} \,
		\end{aligned}
	\end{equation}
	and the assertion follows.
\end{proof}
%%%

The following theorem allows us to control the variance of the single-shot estimator of the measurement channel's eigenvalues $f_k$.
\begin{theorem}
	\label{thm:calibration-second-moment-appendix}
	Under \ac{GTM} assumption, for every $0 \leq k \leq \np$, the estimator \eqref{eq:estimator_calibration_Q_k} satisfies
	\begin{equation}
		\label{eq:calibration-second-moment-appendix}
		\EE_{\mathrm{noisy}} \left[ \tilde s_k^2 \right]
		\leq
		\EE_{\mathrm{ideal}} \left[ \tilde s_k^2 \right]
		\leq
		s_k^2 (k + 1) H_{k + 1} \,,
	\end{equation}
	where $s_k = \binom{\nm + 1}{k}^{-1}$ is the $k$th eigenvalue of $\frameop$, and $H_j = \sum_{a = 1}^j a^{-1}$ is the $j$th harmonic number.
\end{theorem}

\begin{proof}
	For any $Z \in \occset{\nm}{\np}$, let $g_Z \in \U(\nm)$ be such that $E_Z = \omega(g_Z)(E_R)$.
	Then, following  the proof of \cite[Prop.~14]{heinrich2023randomizedbenchmarking}, by Haar invariance, we have
	\begin{equation}
		\label{eq:calibration-ideal-contributions}
		\begin{aligned}
			C_{k, j}
			&\coloneqq
			\binom{\nm}{\np} \int_{\U(\nm)} dg\, \tilde s_k(g, R)^2 \osandwich{\mathcal P_j(E_R)}{\omega(g)}{E_R} \\
			&=
			\frac{1}{\norm{ \mathcal P_k(E_R) }_2^4} \binom{\nm}{\np}
			\int_{\U(\nm)} dg\,
			\osandwich{\mathcal P_k(E_R)^{\otimes 2} \otimes \mathcal P_j(E_R)}{\omega(g)^{\otimes 3}}{\mathcal P_k(E_R)^{\otimes 2} \otimes \mathcal P_j(E_R)}
			\\
			&=
			\frac{1}{\norm{ \mathcal P_k(E_R) }_2^4} \binom{\nm}{\np}
			\norm*{\int_{\U(\nm)} dg\, \omega(g)^{\otimes 3}
				\bigl(\mathcal P_k(E_R)^{\otimes 2} \otimes \mathcal P_j(E_R)\bigr)}_{2}^2
			\\
			&\geq
			0 \,.
		\end{aligned}
	\end{equation}
	The last equality follows from the fact that $\int dg\, \omega(g)^{\otimes 3} (\cdot)$ is an orthogonal projection, $\mathcal P_k$ commutes with $\omega$, and $\tilde s_k(g, R) \in \RR$.
	For each $Z \in \occset{\nm}{\np}$, define
	\begin{equation}
		\label{eq:calibration-weighted-orbit}
		\mathcal M_Z
		\coloneqq
		\int_{\U(\nm)} dg\, \tilde s_k(g, Z)^2 \omega(g)(E_R) \,.
	\end{equation}
	In particular, Haar invariance implies $\mathcal M_Z = \omega(g_Z) \mathcal M_R$.
	Note also that, for any $h \in K \equiv \U(\np) \times \U(\nm - \np)$, we have that $\tilde s_k(h^{-1} g, R) = \tilde s_k(g, R)$ since $E_R$ --and $\mathcal P_k(E_R)$ as well-- is stabilized by $K$, cf.~\cref{sec:passive-gaussian-app}.
	Hence, by Haar invariance, $\mathcal M_R$ is invariant under the action of $\omega(h)$:
	\begin{equation}
		\begin{aligned}
			\omega(h)(\mathcal M_R)
			&=
			\int_{\U(\nm)} dg\, \tilde s_k(g, R)^2 \omega(h g)(E_R)
			=
			\int_{\U(\nm)} dg\, \tilde s_k(h^{-1} g, R)^2 \omega(g)(E_R)
			=
			\mathcal M_R \,.
		\end{aligned}
	\end{equation}
	Next, consider $\{\mathcal P_j(E_R)\}_{j=0}^\np$, which form an orthogonal basis of the space of $K$-invariant operators.
	Hence,
	\begin{equation}
		\label{eq:calibration-weighted-orbit-expansion}
		\begin{aligned}
			\mathcal M_Z
			=
			\omega(g_Z) \mathcal M_R
			&=
			\sum_{j = 0}^\np \frac{\osandwich{E_R}{\mathcal P_j}{\mathcal M_R}}{\norm{ \mathcal P_j(E_R) }_2^2} \, \omega(g_Z)(\mathcal P_j(E_R)) \\
			&=
			\binom{\nm}{\np}^{-1} 
			\sum_{j = 0}^\np \frac{C_{k, j}}{\norm{ \mathcal P_j(E_R) }_2^2} \, \mathcal P_j(E_Z) \\
			&=
			\sum_{j = 0}^\np \frac{C_{k, j}}{d_j s_j} \, \mathcal P_j(E_Z),
		\end{aligned}
	\end{equation}
	where in the last step we used $\norm{ \mathcal P_j(E_R) }_2^2 = d_j s_j / \binom{\nm}{\np}$.
	Then, since $f_k = d_k^{-1} \sum_{Z \in \occset{\nm}{\np}} \osandwich{E_Z}{\Lambda \mathcal P_k}{E_Z}$,
	\begin{equation}
		\label{eq:calibration-noisy-contributions}
		\begin{aligned}
			\EE_\mathrm{noisy}[\tilde s_k^{\,2}]
			&=
			\sum_{Z \in \occset{\nm}{\np}} \int_{\U(\nm)} dg\, \tilde s_k(g, Z)^2 \osandwich{E_Z}{\Lambda \omega(g)}{E_R} \\
			&=
			\sum_{Z \in \occset{\nm}{\np}} \osandwich{E_Z}{\Lambda}{\mathcal M_Z} \\
			&=
			\sum_{j = 0}^\np \frac{C_{k, j}}{d_j s_j} \sum_{Z \in \occset{\nm}{\np}} \osandwich{E_Z}{\Lambda \mathcal P_j}{E_Z} \\
			&=
			\sum_{j = 0}^\np \frac{f_j}{s_j} C_{k, j} \,.
		\end{aligned}
	\end{equation}
	Similarly, $\EE_\mathrm{ideal}[\tilde s_k^{\,2}] = \sum_{j = 0}^\np C_{k, j}$.
	It remains to bound $\abs{f_j}$.
	First, note that $\norm{\mathcal P_j(E_Z)}_{2}^2 = \norm{ \mathcal P_j(E_R) }_2^2$.
	Then, Cauchy-Schwarz inequality implies
	\begin{equation}
		\begin{aligned}
			\abs{\osandwich{E_Y}{\mathcal P_j}{E_Z}}
			&=
			\abs{\obraket{\mathcal P_j(E_Y)}{\mathcal P_j(E_Z)}}
			\leq
			\norm{\mathcal P_j(E_Y)}_{2} \, \norm{\mathcal P_j(E_Z)}_{2}
			=
			\norm{ \mathcal P_j(E_R) }_2^2.
		\end{aligned}
	\end{equation}
	By \cref{lem:calibration-span-equality}, $\mathcal P_j(E_R) \in \linspan \left\{ \binom{N_R}{\ell} \right\}_{\ell = 0}^{j}$, and $\binom{N_R}{\ell}$ is diagonal in the occupation basis.
	Moreover,
	\begin{equation}
		\begin{aligned}
			\mathcal P_j(E_Z)
			&=
			\mathcal P_j\bigl(\omega(g_Z)(E_R)\bigr)
			=
			\omega(g_Z)\bigl(\mathcal P_j(E_R)\bigr)
			=
			\sum_{Y \in \occset{\nm}{\np}} \osandwich{E_Y}{\mathcal P_j}{E_Z} E_Y.
		\end{aligned}
	\end{equation}
	Therefore, since $\Lambda$ is CPTP,  $\osandwich{E_Z}{\Lambda}{E_Y} \geq 0$, and we obtain
	\begin{equation}
		\label{eq:calibration-noisy-eigenvalue-bound}
		\begin{aligned}
			\abs{f_j}
			&=
			\frac{1}{d_j} \abs{\sum_{Z \in \occset{\nm}{\np}} \osandwich{E_Z}{\Lambda \mathcal P_j}{E_Z}} \\
			&=
			\frac{1}{d_j} \abs{\sum_{Z, Y \in \occset{\nm}{\np}} \osandwich{E_Z}{\Lambda}{E_Y} \, \osandwich{E_Y}{\mathcal P_j}{E_Z}} \\
			&\leq
			\frac{\norm{ \mathcal P_j(E_R) }_2^2}{d_j} \sum_{Z, Y \in \occset{\nm}{\np}} \osandwich{E_Z}{\Lambda}{E_Y} \\
			&=
			\frac{\norm{ \mathcal P_j(E_R) }_2^2}{d_j} \sum_Y \Tr[\Lambda(E_Y)] \\
			&=
			s_j \,.
		\end{aligned}
	\end{equation}
	Note that $\mathcal P_j(E_Z)$ is Hermitian and $\Lambda$ preserves Hermiticity, which means $\sandwich{Z}{\Lambda(\mathcal P_j(E_Z))}{Z} \in \RR$ for every $Z$, so $f_j \in \RR$.
	Hence, since $f_j / s_j \leq 1$ and $C_{k, j} \geq 0$, it follows that 
	\begin{equation}
		\label{eq:calibration-second-moment-comparison}
		\begin{aligned}
			\EE_\mathrm{noisy} [\tilde s_k^{2}]
			&=
			\sum_{j = 0}^\np \frac{f_j}{s_j} C_{k, j}
			\leq
			\sum_{j = 0}^\np C_{k, j}
			=
			\EE_\mathrm{ideal}[\tilde s_k^{2}] \,.
		\end{aligned}
	\end{equation}
	Therefore, the assertion follows from \cref{lem:calibration-jacobi-second-moment-main}.

\end{proof}

%%% ==================================================
\subsection{Second moment bound for the robust estimator}
\label{sec:second-moment-robust}
%%% ==================================================

We consider the single-shot estimator $E_{\phi, R}^{\mathrm{rob}}$ \eqref{eq:robust-slater-estimator-overlap} and its second moment
\begin{equation}
	\EE_{\mathrm{noisy}} \abs{E_{\phi, R}^{\mathrm{rob}}}^2
	=
	\sum_{Z \in \occset{\nm}{\np}} \int_{\U(\nm)} dg\, \abs{\sandwich{\phi}{\widehat\frameop^{-1} \omega(g)^\ad(E_Z)}{R} }^2 \osandwich{E_Z}{\Lambda \omega(g)}{\rho} \,.
\end{equation}
As before, $\EE_{\mathrm{noisy}}$ means that the average is taken with respect to the noisy distribution $\tilde p(g, Z) \coloneqq \osandwich{E_Z}{\Lambda \omega(g)}{\rho}$.
We also assume $\np \leq \nm/2$ for simplicity.
Recall that $H_k = \sum_{q = 1}^k q^{-1}$ denotes the $k$th harmonic number.
The main result of this section is the following
\begin{theorem}
	\label{thm:robust-estimator-second-moment-appendix}
	Let $\ket{\phi}$ be a Slater determinant.
	Let $s_k$ denote the eigenvalues of the measurement channel \eqref{eq:frameop_passive_fermions}.
	Fix calibration snapshots for which the empirical averages in \eqref{eq:calibrated-frame-appendix} satisfy $\hat f_k \neq 0$ for every $0 \leq k \leq \np$.
	Then, under the \ac{GTM} noise assumption, the robust estimator \eqref{eq:robust-estimator-methods} satisfies
	\begin{equation}
		\label{eq:unrestricted-robust-moment}
		\begin{gathered}
			\EE_{\mathrm{noisy}} \abs{E_{\phi, R}^{\mathrm{rob}}}^2
			\leq
			\sqrt{2 \np} (\np + 1) H_{\np + 1} \max_k|s_k/\hat f_k|^2 \,.
		\end{gathered}
	\end{equation}
\end{theorem}
To prove this theorem, let us recall the following notation:
For $0 \leq t \leq \np$, let $\Pi_{R, t}$ be the orthogonal projector onto the eigenspace of $N_R$ with $\np - t$ particles in $R$, cf.~\cref{eq:passive-stabilizer-decomposition,eq:inverse-frame-reference}, with $\Tr \Pi_{R, t} = \binom \np t \binom{\nm - \np}t$ and $\Pi_{R, 0} = E_R$.
Let $g_\phi \in \U(\nm)$ be such that $\tau(g_\phi) \ket{R} = \ket{\phi}$, and $g_Z \in \U(\nm)$ such that $\omega(g_Z) (E_R) = E_Z$.
For any $O \in \End(\focksec{\nm}{\np})$, let $o(g, Z) = \osandwich{O^\ad}{\frameop^{-1} \omega(g)^\ad}{E_Z}$ and consider
\begin{equation}
	\label{eq:unrestricted-moment-operator}
	\Gamma_t(O)
	\coloneqq
	\binom{\nm}{\np}\int_{\U(\nm)} dg\, \abs{ o(g^\ad, R) }^2 \omega(g)\!\left(\frac{\Pi_{R, t}}{\Tr \Pi_{R, t}}\right).
\end{equation}
In particular, $\Gamma_0$ is defined in \cref{eq:ideal-moment-operator-gamma0}, so we have
$\EE_{\mathrm{ideal}} \abs{ o(g, Z) }^2 =\Tr[\rho \Gamma_0(O)]$,
where  $\EE_{\mathrm{ideal}}$ denotes the average with respect to the ideal probability distribution $p(g, Z) \coloneqq \osandwich{E_Z}{\omega(g)}{\rho}$.
\begin{proof}
	%	First fix $A \in \End(\focksec{\nm}{\np})$.
	For each measurement outcome $Z \in \occset{\nm}{\np}$, let $g_Z \in \U(\nm)$ be such that $\omega(g_Z)(E_R) = E_Z$.
	By Haar invariance, and since $\omega(k) (E_R) = E_R$ for $k \in K \equiv \U(\np) \times \U(\nm - \np)$, we have
	\begin{equation}
		\label{eq:unrestricted-noisy-change-variables}
		\begin{aligned}
			\EE_{\mathrm{noisy}} \abs{E_{\phi, R}^{\mathrm{rob}}}^2
			&=
			\sum_{Z \in \occset{\nm}{\np}} \int_{\U(\nm)} dg\, \abs{E_{\phi, R}^{\mathrm{rob}}(g, Z)}^2 \osandwich{E_Z}{\Lambda \omega(g)}{\rho} \\
			&=
			\sum_{Z \in \occset{\nm}{\np}} \int_{\U(\nm)} du\, \abs{E_{\phi, R}^{\mathrm{rob}}(g_Z u^\ad, Z)}^2 \osandwich{\rho}{\omega(u) \omega(g_Z)^\ad \Lambda^\ad}{E_Z} \\
			&=
			\sum_{Z \in \occset{\nm}{\np}} \int_{K} dk \int_{\U(\nm)} du\, \abs{E_{\phi, R}^{\mathrm{rob}}(g_Z (u k)^\ad, Z)}^2 \osandwich{\rho}{\omega(u k) \omega(g_Z)^\ad \Lambda^\ad}{E_Z} \\
			&=
			\sum_{Z \in \occset{\nm}{\np}} \int_{\U(\nm)} du\, \abs{E_{\phi, R}^{\mathrm{rob}}(g_Z u^\ad, Z)}^2 \osandwich{\rho}{\omega(u)}{\int_{K} dk\, \omega(k) \omega(g_Z)^\ad \Lambda^\ad(E_Z)} \,,
		\end{aligned}
	\end{equation}
	where $u = g^\ad g_Z$.
	Next, recall that $\focksec{\nm}{\np} \cong \bigoplus_{j = \max(0, 2 \np - \nm)}^\np \left(\focksec{\np}{j} \otimes \focksec{\nm - \np}{\np - j}\right)$, cf.~\eqref{eq:passive-stabilizer-decomposition}.
	By Schur's lemma,
	\begin{equation}
		\label{eq:unrestricted-noisy-stabilizer-average}
		\int_{\U(\np) \times \U(\nm - \np)} dk\, \omega(k) \left( \omega(g_Z)^\ad \Lambda^\ad(E_Z) \right)
		=
		\sum_{t = 0}^\np \frac{\osandwich{\Pi_{R, t}}{\omega(g_Z)^\ad \Lambda^\ad}{E_Z}}{\Tr \Pi_{R, t}} \, \Pi_{R, t} \,,
	\end{equation}
	where $\Pi_{R, t}$ is the projector onto the eigenspace with $\np - t$ particles.
	Then, for $0 \leq t \leq \np$, we define
	\begin{equation}
		\label{eq:unrestricted-noisy-probabilities}
		p_t
		\coloneqq
		\binom{\nm}{\np}^{-1} \sum_{Z \in \occset{\nm}{\np}} \osandwich{\Pi_{R, t}}{\omega(g_Z)^\ad \Lambda^\ad}{E_Z}.
	\end{equation}
	The latter is nonnegative since $\Lambda^\ad$ (and $\Pi_{R, t}$) is positive \cite[Prop.~2.18]{watrous2018quantum}.
	Note also that, since $\Lambda$ is trace preserving, $\Lambda^\ad(\1) = \1$ \cite[Thm.~2.26]{watrous2018quantum}.
	Moreover, since $\sum_{t = 0}^\np \Pi_{R, t} = \1$, and $\sum_Z E_Z = \1$, it is easy to see that $\sum_{t = 0}^\np p_t = 1$.
	Now, let $O = \sum_{k = 0}^\np \frac{s_k}{\hat f_k} \mathcal P_k(\ketbra{R}{\phi})$ as in \cref{lem:unrestricted-ideal-filter}.
	Then by the \ac{irrep} decomposition of $\omega$ it follows that
	\begin{equation}
	\label{eq:unrestricted-robust-inverse}
		\begin{aligned}
			E_{\phi, R}^{\mathrm{rob}}(g, Z)
			&=
			\sandwich{\phi}{\widehat\frameop^{-1}\!\left(\omega(g)^\ad(E_Z)\right)}{R} \\
			&=
			\sum_{k = 0}^\np \frac{1}{\hat f_k} \sandwich{\phi}{\mathcal P_k\!\left(\omega(g)^\ad(E_Z)\right)}{R} \\
			&=
			\osandwich{O^\ad}{\frameop^{-1} \omega(g)^\ad}{E_Z}.
		\end{aligned}
	\end{equation}
	Substituting \cref{eq:unrestricted-noisy-stabilizer-average,eq:unrestricted-robust-inverse} into \cref{eq:unrestricted-noisy-change-variables} yields
	\begin{equation}
		\begin{aligned}
			\EE_{\mathrm{noisy}} \abs{E_{\phi, R}^{\mathrm{rob}}}^2
			&=
			\sum_{t = 0}^\np \sum_{Z \in \occset{\nm}{\np}} \osandwich{\Pi_{R, t}}{\omega(g_Z)^\ad \Lambda^\ad}{E_Z}
			\int_{\U(\nm)} du\, \abs{\Tr[O \frameop^{-1}(\omega(u)(E_R))]}^2 \Tr\!\left[\rho \omega(u)\!\left(\frac{\Pi_{R, t}}{\Tr \Pi_{R, t}}\right)\right] \\
			&=
			\binom{\nm}{\np} \sum_{t = 0}^\np p_t \int_{\U(\nm)} du\, \abs{\Tr[O \frameop^{-1}(\omega(u)(E_R))]}^2 \Tr\!\left[\rho \omega(u)\!\left(\frac{\Pi_{R, t}}{\Tr \Pi_{R, t}}\right)\right] \\
			&=
			\sum_{t = 0}^\np p_t \Tr[\rho \Gamma_t(O)].
		\end{aligned}
	\end{equation}
	In the second equality we used \cref{eq:unrestricted-noisy-probabilities}, and in the third step we used \cref{eq:unrestricted-moment-operator}.
	In particular, by \cref{lem:unrestricted-ideal-filter,lem:unrestricted-shell-transfer}, we have $\Gamma_t(O) \leq \sqrt{2 \np} (\np + 1) H_{\np + 1} \max_{0 \leq k \leq \np} \abs{s_k / \hat f_k}^2 \, \1$, and the assertion follows.
\end{proof}
In the remainder of this section, we prove a bound on $\Gamma_t$ that we used in the  proof of \cref{thm:robust-estimator-second-moment-appendix}.
For this purpose, it is convenient to give a more refined expression for the bound to $\Gamma_0$ obtained in \cref{lem:ideal-moment-reduction}:
\begin{lemma}
	\label{lem:unrestricted-ideal-filter}
	Let $1 \leq \np \leq \nm / 2$.
	For a Slater determinant $\ket{\phi} \in \focksec{\nm}{\np}$ and $a_0, \ldots, a_\np \in \CC$, set $O = \sum_{k = 0}^\np a_k \mathcal P_k(\ketbra{R}{\phi})$, with $\mathcal P_k$ as in \cref{eq:frameop_passive_fermions}.
	Then
	\begin{equation}
	\label{eq:unrestricted-ideal-filter}
		\Gamma_0(O)
		\leq
		(\np + 1) H_{\np + 1} \max_{0 \leq k \leq \np} \abs{a_k}^2 \1 .
	\end{equation}
\end{lemma}
\begin{proof}
	As in the proof of \cref{thm:ideal-overlap-variance}, we use \cref{eq:gamma-occupation-projector} to bound the operator norms appearing in \cref{lem:ideal-moment-reduction}.
	
	We first establish a property of the reduced density operators of a class of superpositions of Slater determinants.
	Fix an orthonormal basis of $\CC^\nm$ and let $B_1, \ldots, B_\np \subseteq [\nm]$ be pairwise disjoint sets of modes.
	Consider a vector $\ket{\psi} \in \focksec{\nm}{\np}$, not necessarily normalized, with exactly one particle in each $B_i$, i.e., for every $i \in [\np]$, $\braket{Y}{\psi} \neq 0$ implies that $\abs{Y \cap B_i} = 1$.
	We claim that, for every $0 \leq j \leq \np$,
	\begin{equation}
		\label{eq:one-particle-per-set}
		\gamma_j(E_\psi)
		\leq
		\norm{\psi}^2 \, \1 .
	\end{equation}
	Indeed, for a set of modes $B \subseteq [\nm]$ and $\theta \in \RR$, let $g_\theta \in \U(\nm)$ be defined such that $g_\theta \ket{a} = e^{\i \theta} \ket{a}$ if $a \in B$, and $g_\theta \ket{a} = \ket{a}$ otherwise.
	For every $A \in \End(\focksec{\nm}{r})$ and $I, K \in \occset{\nm}{r}$, \cref{eq:exterior-power-matrix-entries} yields
	\begin{equation}
		\label{eq:mode-occupation-phase}
		\begin{aligned}
			\sandwich{I}{\omega_r^\nm(g_\theta)(A)}{K}
			&=
			\sandwich{I}{\tau_r^\nm(g_\theta) A \tau_r^\nm(g_\theta)^\ad}{K}
			=
			\e^{\i \theta (\abs{I \cap B} - \abs{K \cap B})} \sandwich{I}{A}{K} .
		\end{aligned}
	\end{equation}	
	For each $B = B_i$, we have $\tau(g_\theta) \ket{\psi} = \e^{\i \theta} \ket{\psi}$.
	Hence, by the equivariance of $\gamma_j$ \eqref{eq:gamma-equivariance},
	\begin{equation}
		\begin{aligned}
			\omega_j^\nm(g_\theta)(\gamma_j(E_\psi))
			&=
			\gamma_j(\omega(g_\theta)(E_\psi))
			=
			\gamma_j(E_\psi).
		\end{aligned}
	\end{equation}
	Hence, $\sandwich{I}{\gamma_j(E_\psi)}{K} \neq 0$ implies that $\abs{I \cap B_i} = \abs{K \cap B_i}$ for $i \in [\np]$.
	Thus, $\gamma_j(E_\psi)$ is block diagonal with respect to the occupation numbers of the sets $B_1, \ldots, B_\np$.
	Let $\mathcal I \subseteq \occset{\nm}{j}$ index the occupation states $\ket{I}$ spanning one such subspace.
	Every $Y \in \occset{\nm}{\np}$ with $\braket{Y}{\psi} \neq 0$ contains at most one $I \in \mathcal I$.
	Indeed, the occupation numbers of the block specify which of the sets $B_i$ contribute their unique occupied mode in $Y$.
	Hence, by \cref{eq:gamma-occupation-projector},
	\begin{equation}
		\begin{aligned}
			\sum_{I \in \mathcal I} \sandwich{I}{\gamma_j(E_\psi)}{I}
			&=
			\sum_{I \in \mathcal I} \sandwich{\psi}{\gamma_j^\ad(E_I)}{\psi}
			=
			\sum_{I \in \mathcal I} \sum_{\substack{Y \in \occset{\nm}{\np} \\ I \subseteq Y}} \abs{\braket{Y}{\psi}}^2
			\leq
			\sum_{Y \in \occset{\nm}{\np}} \abs{\braket{Y}{\psi}}^2
			=
			\norm{\psi}^2 .
		\end{aligned}
	\end{equation}
	Since $\gamma_j(E_\psi)$ is positive, the largest eigenvalue of each block is bounded by its trace.
	This proves \cref{eq:one-particle-per-set}.
	
	We now construct a basis in which each vector $O \ket{X}$ has exactly one particle in each of $\np$ pairwise disjoint sets of modes that may depend on $X$, so that we can apply \cref{eq:one-particle-per-set}.
	For $C_\phi \equiv (g_\phi^\ad)_{R,R}$, consider a singular value decomposition $C_\phi^\ad = U \Sigma V^\ad$, with $U, V \in \U(\np)$ and $\Sigma$ a nonnegative diagonal matrix~\cite[Theorem~2.6.3(a)]{hornJohnsonMatrixAnalysis2013}.
	For $i \in R$, define the families of vectors
	\begin{equation}
		\ket{u_i}
		=
		\sum_{a \in R} U_{a, i} \ket{a},
		\qquad
		\ket{v_i}
		=
		\sum_{a \in R} V_{a, i} g_\phi \ket{a}
	\end{equation}
	such that $\braket{u_i}{v_\ell} = \sum_{a, b \in R} \overline{U_{a, i}} \sandwich{a}{g_\phi}{b} V_{b, \ell} = (U^\ad C_\phi^\ad V)_{i, \ell} = \Sigma_{i, \ell}$, and
	\begin{equation}
		\bigwedge_{i = 1}^\np \ket{u_i}
		=
		\det(U) \ket{R},
		\qquad
		\bigwedge_{i = 1}^\np \ket{v_i}
		=
		\det(V) \ket{\phi}.
	\end{equation}
	Since $\Sigma$ is diagonal, the subspaces $\linspan\{\ket{u_i}, \ket{v_i}\}$ are mutually orthogonal.
	For each $i \in R$, choose an orthonormal basis of $\linspan\{\ket{u_i}, \ket{v_i}\}$ and complete the union of these bases to an orthonormal basis of $\CC^\nm$.
	Label the resulting modes by $[\nm]$ and let $B_i \subseteq [\nm]$ denote the set of modes associated with $\linspan\{\ket{u_i}, \ket{v_i}\}$.
	By construction, the sets $B_1, \ldots, B_\np$ are pairwise disjoint and satisfy $1 \leq \abs{B_i} \leq 2$.
	For the remainder of the proof, occupation basis states refer to this basis, and we regard each remaining mode as a singleton set.
	Next, consider $g_\theta \in \U(\nm)$ introduced above.
	For each of the resulting sets of modes $B$, we have
	\begin{equation}
		\begin{aligned}
			\omega(g_\theta)(\ketbra{R}{\phi})
			&=
			\tau(g_\theta) \ketbra{R}{\phi} \tau(g_\theta)^\ad
			=
			\ketbra{R}{\phi}.
		\end{aligned}
	\end{equation}
	Hence, it follows that $\omega(g_\theta)(O) = \sum_{k = 0}^\np a_k \mathcal P_k \bigl(\omega(g_\theta)(\ketbra{R}{\phi})\bigr) = O$, and \cref{eq:mode-occupation-phase} implies
	\begin{equation}
		\label{eq:unrestricted-block-counts}
		\sandwich{Y}{O}{X}
		\neq
		0
		\quad\Longrightarrow\quad
		\abs{Y \cap B}
		=
		\abs{X \cap B} \,.
	\end{equation}
	Let $X = \{ x_1 < \dots < x_\np\} \in \occset{\nm}{\np}$.
	For each $i \in [\np]$, let $B$ be the unique set of modes containing $x_i$ and define
	\begin{equation}
		C_i
		\coloneqq
		\begin{cases}
			B, & \abs{X \cap B} = 1, \\
			\{x_i\}, & \abs{X \cap B} = 2.
		\end{cases}
	\end{equation}
	By construction, the sets $C_1, \ldots, C_\np$ are pairwise disjoint.
	Then, for $Y \in \occset{\nm}{\np}$ such that $\sandwich{Y}{O}{X} \neq 0$, \cref{eq:unrestricted-block-counts} implies that, if $\abs{X \cap B} = 1$, then $\abs{Y \cap C_i} = \abs{Y \cap B} = 1$.
	Otherwise, $\abs{Y \cap B} = \abs{X \cap B} = 2 = \abs{B}$, so $x_i \in B \subseteq Y$ and $\abs{Y \cap C_i} = 1$.
	Consequently, $\sandwich{Y}{O}{X} \neq 0$ implies $\abs{Y \cap C_i} = 1$ for each $i$.
	The resulting $\np$ sets of modes are pairwise disjoint, and every occupation state contributing to $O \ket{X}$ has exactly one particle in each of them.
	Therefore, \cref{eq:one-particle-per-set} applies to $\ket{\psi} = O \ket{X}$, yielding $\gamma_j(O E_X O^\ad) \leq \norm{O \ket{X}}^2 \, \1$.
	By linearity of $\gamma_j$, it follows
	\begin{equation}
		\label{eq:unrestricted-reduction-bound}
		\begin{aligned}
			\gamma_j(O O^\ad)
			&=
			\sum_{X \in \occset{\nm}{\np}} \gamma_j(O E_X O^\ad)
			\leq
			\sum_{X \in \occset{\nm}{\np}} \norm{O \ket{X}}^2 \, \1
			=
			\norm{O}_2^2 \, \1 .
		\end{aligned}
	\end{equation}
	Lastly, by orthogonality and completeness of the projectors in \cref{eq:frameop_passive_fermions},
	\begin{equation}
		\begin{aligned}
			\norm{O}_2^2
			&=
			\sum_{k = 0}^\np \abs{a_k}^2 \norm{\mathcal P_k(\ketbra{R}{\phi})}_2^2
			\leq
			\max_{0 \leq k \leq \np} \abs{a_k}^2 \norm{\ketbra{R}{\phi}}_2^2
			=
			\max_{0 \leq k \leq \np} \abs{a_k}^2 .
		\end{aligned}
	\end{equation}
	Hence, the statement follows from \cref{lem:ideal-moment-reduction}.
\end{proof}
Next, let $0 \leq j \leq \np$, let us consider
the map $\widetilde \gamma_j \colon \End(\focksec{\nm}{\np}) \to \End(\focksec{\nm}{j})$ defined by \cite{Ruskai1970}
\begin{equation}
	\begin{aligned}
		\sandwich{I}{\widetilde\gamma_j(X)}{K}
		&\coloneqq
		\Tr[X \annihi_I \create_K] \,,
	\end{aligned}
\end{equation}
where $I, K \in \occset{\nm}{j}$.
Note that $\widetilde\gamma_0(X) = \Tr X$, $\Tr \widetilde\gamma_j(X) = \binom{\nm - \np}{j} \Tr X$, and $\widetilde\gamma_j$ is positive.
Moreover, for $I, J \in \occset{\nm}{j}$ and $\ket{\psi} \in \focksec{\nm}{\np}$, the identity $\annihi_K^\ad \ket{\psi} = \ket{K} \wedge \ket{\psi}$~\cite{lewin2011geometric} implies \cite{Ruskai1970},
\begin{equation}
	\label{eq:tilde-gamma-j_psi}
	\begin{aligned}
		\sandwich{I}{\widetilde\gamma_j(\ketbra{\psi}{\psi})}{J}
		&=
		\sum_{K, L \in \occset{\nm}{j}} \braket{I}{K} \braket{L}{J} \sandwich{\psi}{\annihi_K \annihi_L^\ad}{\psi}
		=
		\braket{I \wedge \psi}{J \wedge \psi} \, .
	\end{aligned}
\end{equation}
In particular, $\widetilde\gamma_j(E_R) = \sum_{\substack{I \subseteq [\nm] \setminus R \\ \abs{I} = j}} E_I$.
In other words, while $\gamma_j$ \eqref{eq:gamma-reduction-def} retains the reduced density matrix of $j$ particles, $\tilde \gamma_j$ is its ``dual'', in the sense that it retains the reduced density matrix of $j$ holes.
The latter also implies
\begin{equation}
	\label{eq:gamma-adjoint-binomial}
	\begin{aligned}
		\gamma_j^\ad(\widetilde\gamma_j(E_R))
		=
		\binom{\np \1 - N_R}{j}.
	\end{aligned}
\end{equation}
Lastly, as for $\gamma_j$, cf.~\cref{eq:gamma-equivariance}, $\widetilde \gamma_j$ intertwines reference representations on different particle sectors.
Indeed, note that, for $g \in \U(\nm)$, we have $\tau_{j + \np}^\nm(g)(\ket{K} \wedge \ket{Y}) = (\tau_j^\nm(g) \ket{K}) \wedge (\tau_\np^\nm(g) \ket{Y})$.
Hence, by \cref{eq:tilde-gamma-j_psi} and unitarity of $\tau_{j + \np}^{\nm}(g)$, we obtain
\begin{equation}
	\begin{aligned}
		\sandwich{I}{\widetilde\gamma_j(\omega_\np^\nm(g)(E_\psi))}{J}
		&=
		\braket{I \wedge (\tau_\np^\nm(g) \psi)}{J \wedge (\tau_\np^\nm(g) \psi)} \\
		&=
		\braket{(\tau_j^\nm(g)^\ad I) \wedge \psi}{(\tau_j^\nm(g)^\ad J) \wedge \psi} \\
		&=
		\sandwich{I}{\omega_j^\nm(g)(\widetilde\gamma_j(E_\psi))}{J} \,,
	\end{aligned}
\end{equation}
where in the second step we used $\tau_{j + \np}^{\nm}(g)^\ad (\ket{I} \wedge (\tau_\np^\nm(g) \ket{\psi})) = (\tau_j^\nm(g)^\ad \ket{I}) \wedge \ket{\psi}$.
Since $\{E_\psi\}$ spans $\End(\focksec{\nm}{\np})$, this yields $\tilde \gamma_j \circ \omega_\np^\nm = \omega_j^\nm \circ \tilde \gamma_j$.
In particular, this implies
\begin{equation}
	\label{eq:intertwining-gammas}
	\begin{aligned}
		\gamma_j^\ad \circ \widetilde\gamma_j \circ \omega_\np^\nm(g)
		=
		\gamma_j^\ad \circ \omega_j^\nm(g) \circ \widetilde\gamma_j
		=
		\omega_\np^\nm(g) \circ \gamma_j^\ad \circ \widetilde\gamma_j \,.
	\end{aligned}
\end{equation}

Having settled the notation, we can now prove the following bound: 
\begin{lemma}
	\label{lem:unrestricted-shell-transfer}
	Let $1 \leq \np \leq \nm / 2$, and let $O \in \End(\focksec{\nm}{\np})$.
	Let $C \geq 0$.
	If $\Gamma_0(O) \leq C \1$, then $\Gamma_t(O) \leq \sqrt{2 \np}  \, C \1$ for each $0 \leq t \leq \np$.
	In particular, for a Slater determinant $\ket{\phi} \in \focksec{\nm}{\np}$, if $O = \sum_{k = 0}^\np a_k \mathcal P_k(\ketbra{R}{\phi})$ for coefficients $a_0, \ldots, a_\np \in \CC$, as in \cref{lem:unrestricted-ideal-filter}, we have
	\begin{equation}
		\label{eq:unrestricted-shell-transfer-filter}
		\Gamma_t(O)
		\leq
		\sqrt{2 \np} \, (\np + 1) H_{\np + 1} \max_{0 \leq k \leq \np} \abs{a_k}^2 \, \1
	\end{equation}
	for any $0 \leq t \leq \np$.
\end{lemma}
\begin{proof}
	The idea is to bound a weighted average of $\Gamma_s(O)$ operators using a suitable family of positive, equivariant maps parametrized by $x > 0$.
	A suitable choice of $x$ yields the bound.

	For $x > 0$, define $\Psi_x \colon \End(\focksec{\nm}{\np}) \to \End(\focksec{\nm}{\np})$ by
	\begin{equation}
		\Psi_x(O)
		\coloneqq
		\begin{cases}
			\displaystyle \sum_{j = 0}^{\np} x^{\np - j}(1 - x)^j \, \gamma_j^\ad(\gamma_j(O)), & 0 < x \leq 1, \\[4pt]
			\displaystyle \sum_{j = 0}^{\np} (x - 1)^j \, \gamma_j^\ad(\widetilde\gamma_j(O)), & x > 1 .
		\end{cases}
	\end{equation}
	$\Psi_x$ is positive since $\gamma_j$ and $\widetilde \gamma_j$ are positive.
	Note that, by \cref{eq:gamma-adjoint-number,eq:gamma-adjoint-binomial},  $\Psi_x(E_R)$ is diagonal in the occupation basis.
	Moreover, for $Z \in \occset{\nm}{\np}$, set $s \equiv \abs{Z \setminus R}$.
	Since $N_R \ket{Z} = \abs{Z \cap R} \ket{Z} = (\np - s) \ket{Z}$, we have $\sandwich{Z}{\Psi_x(E_R)}{Z} = x^s$.
	Indeed,
	\begin{equation}
		\begin{aligned}
			\sandwich{Z}{\Psi_x(E_R)}{Z}
			=
			\begin{cases}
				\displaystyle \sum_{j = 0}^{\np} x^{\np - j}(1 - x)^j \, \sandwich{Z}{\binom{N_R}{j}}{Z} , & 0 < x \leq 1, \\
				\displaystyle \sum_{j = 0}^{\np} (x - 1)^j \, \sandwich{Z}{\binom{\np \1 - N_R}{j}}{Z} , & x > 1
			\end{cases}
			=
			\begin{cases}
				\displaystyle x^s \sum_{j = 0}^{\np - s} \binom{\np - s}{j} x^{\np - s - j}(1 - x)^j, & 0 < x \leq 1, \\
				\displaystyle \sum_{j = 0}^{s} \binom{s}{j}(x - 1)^j, & x > 1 \,.
			\end{cases}
		\end{aligned}
	\end{equation}
	Hence, $\Psi_x(E_R) = \sum_{s=0}^\np x^s \Pi_{R,s}$.
	Next, note that, by \cref{eq:gamma-equivariance,eq:intertwining-gammas}, $\Psi_x$ is equivariant.
	Hence, using \cref{eq:passive-schur-average}, we have
	\begin{equation}
		\begin{aligned}
			\Psi_x(\1)
			&=
			\binom{\nm}{\np} \int_{\U(\nm)} dg \, \omega(g)(\Psi_x(E_R))
			=
			\Tr[\Psi_x(E_R)] \, \1
			=
			\sum_{s = 0}^\np x^s \Tr[\Pi_{R, s}] \, \1 \,.
		\end{aligned}
	\end{equation}
	Similarly, \cref{eq:unrestricted-moment-operator} implies
	\begin{equation}
		\begin{aligned}
			\Psi_x(\Gamma_0(O))
			&=
			\binom{\nm}{\np} \int_{\U(\nm)} dg \, \abs{o(g^\ad, R)}^2 \omega(g)(\Psi_x(E_R))
			=
			\sum_{s = 0}^\np x^s \Tr[\Pi_{R, s}] \, \Gamma_s(O) \,.
		\end{aligned}
	\end{equation}
	Since $\Psi_x$ is positive, and by assumptions, we have
	\begin{equation}
		\begin{aligned}
			\sum_{s = 0}^\np x^s \Tr[\Pi_{R, s}] \, \Gamma_s(O)
			&=
			\Psi_x(\Gamma_0(O))
			\leq
			C \Psi_x(\1)
			=
			C \sum_{s = 0}^\np x^s \Tr[\Pi_{R, s}] \, \1 \,.
		\end{aligned}
	\end{equation}
	Now, for $0 \leq s \leq \np$, set
	\begin{equation}
		\label{eq:unrestricted-continuous-weights}
		\begin{aligned}
			w_s(x)
			&\coloneqq
			\frac{x^s \Tr[\Pi_{R, s}]}{\displaystyle \sum_{\ell = 0}^\np x^\ell \Tr[\Pi_{R, \ell}]}
			=
			\frac{\binom{\np}{s} \binom{\nm - \np}{s} x^s}{\displaystyle \sum_{\ell = 0}^\np \binom{\np}{\ell} \binom{\nm - \np}{\ell} x^\ell}
			>
			0 \,.
		\end{aligned}
	\end{equation}
	Since $\Gamma_s(O) \geq 0$ for every $s$, it follows that, for every $x > 0$ and $0 \leq t \leq \np$,
	\begin{equation}
		\label{eq:unrestricted-weighted-transfer}
		\begin{aligned}
			w_t(x) \, \Gamma_t(O)
			&\leq
			\sum_{s = 0}^\np w_s(x) \, \Gamma_s(O)
			\leq
			C \1 \,.
		\end{aligned}
	\end{equation}
	We are now ready to prove the assertion.
	The case $t = 0$ is obvious, so let $t$ be such that $1 \leq t < \np$.
	In this case, we show that $1/w_t(x) \leq \sqrt{2\np}$ for some $x$.
	First, note that, for any $1 \leq s \leq \np$, 
	\begin{equation}
		\begin{aligned}
			\frac{w_s(x)}{w_{s - 1}(x)}
			&=
			x \frac{(\np - s + 1)(\nm - \np - s + 1)}{s^2}
			=
			\frac{\binom{\np}{s}}{\binom{\np}{s - 1}}
			\frac{x(\nm - \np - t + 1)}{t}
			\underbrace{\frac{t(\nm - \np - s + 1)}{s(\nm - \np - t + 1)}}_{\substack{\geq 1 \text{ for } s \leq t \\ \leq 1 \text{ for } s \geq t}}.
		\end{aligned}
	\end{equation}
	In particular, observe that, for $t < s \leq \np$,
	\begin{equation}
		\begin{aligned}
			\frac{w_s(x)}{w_t(x)}
			&=
			\prod_{j = t + 1}^{s} \frac{w_j(x)}{w_{j - 1}(x)}
			\leq
			\prod_{j = t + 1}^{s} 
			\left(
			\frac{\binom{\np}{j}}{\binom{\np}{j - 1}}
			\frac{x(\nm - \np - t + 1)}{t} 
			\right)
			=
			\frac{\binom{\np}{s}}{\binom{\np}{t}}
			\left(\frac{x(\nm - \np - t + 1)}{t}\right)^{s - t},
		\end{aligned}
	\end{equation}
	while, for $0 \leq s < t$,
	\begin{equation}
		\begin{aligned}
			\frac{w_s(x)}{w_t(x)}
			&=
			\prod_{j = s + 1}^{t} \frac{w_{j - 1}(x)}{w_j(x)}
			\leq
			\prod_{j = s + 1}^{t} 
			\left(
			\frac{\binom{\np}{j - 1}}{\binom{\np}{j}}
			\frac{t}{x(\nm - \np - t + 1)} 
			\right)
			=
			\frac{\binom{\np}{s}}{\binom{\np}{t}}
			\left(\frac{x(\nm - \np - t + 1)}{t}\right)^{s - t}.
		\end{aligned}
	\end{equation}
	Since $\sum_{s = 0}^{\np} w_s(x) = 1$, summing over $s$ and applying the binomial theorem gives
	\begin{equation}
		\begin{aligned}
			\frac{1}{w_t(x)}
			&=
			\sum_{s = 0}^{\np} \frac{w_s(x)}{w_t(x)}
			\leq
			\binom{\np}{t}^{-1} \sum_{s = 0}^{\np} \binom{\np}{s}
			\left(\frac{x(\nm - \np - t + 1)}{t}\right)^{s - t}
			=
			\binom{\np}{t}^{-1} \frac{\left(1 + x(\nm - \np - t + 1)/t\right)^{\np}}
			{\left(x(\nm - \np - t + 1)/t\right)^t} \,.
		\end{aligned}
	\end{equation}
	The right-hand side is minimized for $x_0 = t^2/[(\np - t)(\nm - \np - t + 1)]$.
	For such $x_0$,  the latter bound becomes
	\begin{equation}
		\begin{aligned}
			\frac{1}{w_t(x_0)}
			&\leq
			\binom{\np}{t}^{-1} \frac{(1 + t / (\np - t))^\np}{(t / (\np - t))^t}
			=
			\left[\binom{\np}{t} \left(\frac{t}{\np}\right)^t \left(1 - \frac{t}{\np}\right)^{\np - t}\right]^{-1}
			\leq
			\sqrt{\frac{8 t (\np - t)}{\np}},
		\end{aligned}
	\end{equation}
	where the last inequality follows from the bound \cite[Lemma~17.5.1]{cover2006elements}
	\begin{equation}
		\binom{\np}{\np p} p^{\np p} (1 - p)^{\np(1 - p)}
		\geq
		\frac{1}{\sqrt{8 \np p (1 - p)}} \,,
	\end{equation}
	with $ p = t / \np \in (0, 1)$.
	Hence, since $\sqrt{\frac{8 t (\np - t)}{\np}} =	\sqrt{\frac{2}{\np} \left(\np^2 - (\np - 2 t)^2\right)}
	\leq \sqrt{2 \np}$, $\Gamma_t(O) \leq \sqrt{2 \np} \, C \1$ follows from \cref{eq:unrestricted-weighted-transfer}.
	Lastly, if $t = \np$, we have $\gamma_\np = \id$, cf.~\cref{eq:gamma-reduction-def}.
	Therefore, by \cref{eq:gamma-adjoint-binomial},
	\begin{equation}
		\begin{aligned}
			\widetilde\gamma_\np(E_R)
			&=
			\gamma_\np^\ad(\widetilde\gamma_\np(E_R))
			=
			\binom{\np \1 - N_R}{\np}
			=
			\sum_{s = 0}^\np \binom{s}{\np} \Pi_{R, s}
			=
			\Pi_{R, \np} \,.
		\end{aligned}
	\end{equation}
	In particular, by \cref{eq:passive-schur-average} and equivariance of $\widetilde\gamma_\np$,
	\begin{equation}
		\begin{aligned}
			\widetilde\gamma_\np(\1)
			&=
			\binom{\nm}{\np} \int_{\U(\nm)} dg \, \omega(g)(\widetilde\gamma_\np(E_R))
			=
			\binom{\nm}{\np} \int_{\U(\nm)} dg \, \omega(g)(\Pi_{R, \np})
			=
			\Tr[\Pi_{R, \np}] \, \1
			=
			\binom{\nm - \np}{\np} \1 \,,
		\end{aligned}
	\end{equation}
	where we used $\Tr \Pi_{R, \np} = \binom{\nm - \np} \np$, cf.~\cref{eq:passive-stabilizer-decomposition}.
	Similarly, \cref{eq:unrestricted-moment-operator} implies $\widetilde\gamma_\np(\Gamma_0(O)) = \binom{\nm - \np}{\np} \Gamma_\np(O)$.
	Hence, since $\tilde \gamma_\np$ is positive,
	\begin{equation}
		\begin{aligned}
			\Gamma_\np(O)
			&=
			\binom{\nm - \np}{\np}^{-1} \widetilde\gamma_\np(\Gamma_0(O))
			\leq
			C \binom{\nm - \np}{\np}^{-1} \widetilde\gamma_\np(\1)
			=
			C \1 \,.
		\end{aligned}
	\end{equation}
\end{proof}

\subsection{Proof of \cref{thm:robust-sampling-methods}}
\label{sec:proof-robust-sampling}

\begin{proof}
	By the union bound, Chebyshev's inequality and the second moment bound obtained in \cref{thm:calibration-second-moment-appendix}, for $\epsilon_1, \delta_1 > 0$, we have
	\begin{equation}
		\label{eq:union-bound}
		\begin{aligned}
			\PP \left(
			\max_{1 \leq k \leq \np}
			\frac{\abs{\hat f_k - f_k}}{s_k}
			\geq \frac{\epsilon_1 \beta}{1 + \epsilon_1}
			\right)
			&\leq
			\frac{(1 + \epsilon_1)^2}{\ncal \epsilon_1^2 \beta^2} \sum_{k = 1}^\np (k + 1) H_{k + 1} 
			\leq
			\delta_1 \,.
		\end{aligned}
	\end{equation}
	Hence, $\abs{\hat f_k} \geq \abs{f_k} / (1 + \epsilon_1)$ with probability at least $1 - \delta_1$ for $1 \leq k \leq \np$
	(note $f_0 = \tilde s_0 = 1$).
	Since $\beta < \abs{f_0 / s_0} = 1$,
	\begin{equation}
		\abs{\frac{f_k}{\hat f_k} - 1}
		<
		\epsilon_1,
		\qquad
		\max_{0 \leq k \leq \np} \abs{\frac{s_k}{\hat f_k}}
		\leq
		\frac{1 + \epsilon_1}{\beta}.
	\end{equation}
	Next, for fixed calibration data, by construction, we have
	\begin{equation}
		\begin{aligned}
			\EE_{\mathrm{noisy}}[E_{\phi, R}^{\mathrm{rob}}]
			&=
			\Tr[\ketbra{R}{\phi} \widehat\frameop^{-1} \circ \widetilde\frameop(\rho)]
			=
			\sum_{k = 0}^\np \frac{f_k}{\hat f_k} \Tr[\ketbra{R}{\phi} \mathcal P_k(\rho)] \,.
		\end{aligned}
	\end{equation}
	Therefore, by Cauchy--Schwarz inequality,
	\begin{equation}
		\label{eq:bound1-proof-sampling-complexity-robust}
		\begin{aligned}
			\abs{\EE_{\mathrm{noisy}}[E_{\phi, R}^{\mathrm{rob}}] - \Tr[\ketbra{R}{\phi} \rho]}
			&=
			\abs{\sum_{k = 1}^\np \left(\frac{f_k}{\hat f_k} - 1\right) \Tr[\mathcal P_k(\ketbra{\phi}{R})^\ad \mathcal P_k(\rho)]} \\
			&\leq
			\epsilon_1 \left(\sum_{k = 1}^\np \norm{\mathcal P_k(\ketbra{\phi}{R})}_{2}^2\right)^{1/2} \left(\sum_{k = 1}^\np \norm{\mathcal P_k(\rho)}_{2}^2\right)^{1/2}\\
			&\leq
			\epsilon_1 \norm{\ketbra{\phi}{R}}_{2} \norm{\rho}_{2}\\
			&\leq
			\epsilon_1.
		\end{aligned}
	\end{equation}
	Then, \cref{thm:robust-estimator-second-moment-appendix} yields
	\begin{equation}
		\begin{aligned}
			\EE_{\mathrm{noisy}} \abs{E_{\phi, R}^{\mathrm{rob}}}^2
			&\leq
			\sqrt{2 \np} (\np + 1) H_{\np + 1} \max_{0 \leq k \leq \np} \abs{\frac{s_k}{\hat f_k}}^2
			\leq
			\frac{(1 + \epsilon_1)^2}{\beta^2} \sqrt{2 \np} (\np + 1) H_{\np + 1} \,.
		\end{aligned}
	\end{equation}
	For the empirical average over $\numsamples$ independent estimation shots, Chebyshev inequality gives
	\begin{equation}
		\begin{aligned}
			\PP \left(\abs{\hat E_{\phi, R}^{\mathrm{rob}} - \EE_{\mathrm{noisy}}[E_{\phi, R}^{\mathrm{rob}}]} \geq \epsilon_2\right)
			&\leq
			\frac{\Var(E_{\phi, R}^{\mathrm{rob}})}{\numsamples \epsilon_2^2}
			\leq
			\frac{(1+\epsilon_1)^2}{\numsamples\epsilon_2^2\beta^2} \sqrt{2\np}(\np+1)H_{\np+1}
			\leq
			\delta_2.
		\end{aligned}
	\end{equation}
	Combining \cref{eq:union-bound} with the latter estimation bound, we see that both bounds hold with probability at least $(1 - \delta_1)(1 - \delta_2) \geq 1 - \delta_1 - \delta_2$.
	On such event, $\widehat{\frameop}$ is invertible, and the triangle inequality gives
	\begin{equation}
		\begin{aligned}
			\abs{\hat E_{\phi, R}^{\mathrm{rob}} - \Tr[\ketbra{R}{\phi} \rho]}
			&\leq
			\abs{\hat E_{\phi, R}^{\mathrm{rob}} - \EE_{\mathrm{noisy}}[E_{\phi, R}^{\mathrm{rob}}]} + \abs{\EE_{\mathrm{noisy}}[E_{\phi, R}^{\mathrm{rob}}] - \Tr[\ketbra{R}{\phi} \rho]}
			<
			\epsilon_2 + \epsilon_1.
		\end{aligned}
	\end{equation}	
\end{proof}

%%%%% ==============================================
\subsection{Calibration with a noisy reference state}
\label{sec:noisy-reference-preparation}
%%%%% ==============================================

In \cref{sec:robust_shadows}, we assumed perfect preparation of $\ket{R}$ during calibration.
In this section, we comment on the more realistic setting of noisy state preparation, adapting the argument in \cite[App.~D]{Chen21RobustShadowEstimation} to particle-preserving shadows.
We show how the sampling complexity guarantees are modified by imperfections in state preparation.

Let $\tilde\rho_R$ be the noisy input state on $\focksec{\nm}{\np}$ in the calibration step, and let $\epsilon_{\mathrm{SP}} = 1 - \sandwich{R}{\tilde\rho_R}{R}$.
For the same $\tilde\rho_R$ in each calibration shot, the \ac{GTM} assumptions and \eqref{eq:noisy-measurement-channel-decomposition} give
\begin{equation}
	\begin{aligned}
		\EE_{\mathrm{noisy}}[\tilde s_k]
		=
		\frac{\osandwich{E_R}{\mathcal P_k \widetilde\frameop}{\tilde\rho_R}}{\norm{\mathcal P_k(E_R)}_2^2}
		=
		f_k a_k \,,
	\end{aligned}
\end{equation}
where $a_k \equiv \frac{\osandwich{E_R}{\mathcal P_k}{\tilde\rho_R}}{\norm{\mathcal P_k(E_R)}_2^2}$.
Since $\mathcal P_k(E_R)$ is diagonal in the occupation-number basis, cf.~\cref{prop:Qk-expansion}, we have
\begin{equation}
	\begin{aligned}
		a_k
		=
		\frac{1}{\norm{\mathcal P_k(E_R)}_2^2} \sum_Z \obraket{E_Z}{\tilde\rho_R} \osandwich{E_Z}{\mathcal P_k}{E_R}
		=
		1 - \epsilon_{\mathrm{SP}} + \sum_{Z \ne R} \sandwich{Z}{\tilde\rho_R}{Z} \frac{\osandwich{E_Z}{\mathcal P_k}{E_R}}{\norm{\mathcal P_k(E_R)}_2^2} \,.
	\end{aligned}
\end{equation}
By the Cauchy--Schwarz bound in the proof of \cref{thm:calibration-second-moment-appendix},
\begin{equation}
	\begin{aligned}
		\abs{a_k - (1 - \epsilon_{\mathrm{SP}})}
		&\leq
		\sum_{Z \ne R} \sandwich{Z}{\tilde\rho_R}{Z}
		=
		\epsilon_{\mathrm{SP}} \,.
	\end{aligned}
\end{equation}
Hence, $1 - 2 \epsilon_{\mathrm{SP}} \leq a_k \leq 1$.
Next, we show that the second moment bound in \cref{thm:calibration-second-moment-appendix} still holds.
Let $K = \U(\np) \times \U(\nm - \np)$.
By \eqref{eq:passive-stabilizer-decomposition} and \cref{lem:calibration-span-equality}, we have
\begin{equation}
	\begin{aligned}
		\int_K dh\, \omega(h)(\tilde\rho_R)
		=
		\sum_{j = 0}^\np \frac{\Tr[\mathcal P_j(E_R) \tilde\rho_R]}{\norm{\mathcal P_j(E_R)}_2^2} \mathcal P_j(E_R)
		=
		\sum_{j = 0}^\np a_j \mathcal P_j(E_R) \,.
	\end{aligned}
\end{equation}
For $h \in K$, \eqref{eq:estimator_calibration_Q_k} gives $\tilde s_k(g h, Z) = \tilde s_k(g, Z)$.
Then, by Haar invariance and following the proof of \cref{thm:calibration-second-moment-appendix}, we obtain
\begin{equation}
	\begin{aligned}
		\EE_{\mathrm{noisy}}[\tilde s_k^2]
		&=
		\sum_Z \int_{\U(\nm)} dg\, \tilde s_k(g, Z)^2 \osandwich{E_Z}{\Lambda \omega(g)}{\tilde\rho_R} \\
		&=
		\sum_Z \int_K dh \int_{\U(\nm)} dg\, \tilde s_k(g h, Z)^2 \osandwich{E_Z}{\Lambda \omega(g h)}{\tilde\rho_R} \\
		&=
		\sum_{j = 0}^\np a_j \sum_Z \int_{\U(\nm)} dg\, \tilde s_k(g, Z)^2 \osandwich{E_Z}{\Lambda \omega(g) \mathcal P_j}{E_R} \\
		&=
		\sum_{j = 0}^\np a_j \sum_Z \osandwich{E_Z}{\Lambda}{\mathcal P_j(\mathcal M_Z)} \\
		&=
		\sum_{j = 0}^\np a_j \frac{f_j}{s_j} C_{k, j} \,,
	\end{aligned}
\end{equation}
where the last two equalities follow from \cref{eq:calibration-weighted-orbit,eq:calibration-weighted-orbit-expansion} and the equivariance of $\mathcal P_j$, as in \eqref{eq:calibration-noisy-contributions}.
Since $\abs{a_j} \leq 1$, $\abs{f_j} \leq s_j$ by \eqref{eq:calibration-noisy-eigenvalue-bound}, and $C_{k, j} \geq 0$ by \eqref{eq:calibration-ideal-contributions}, we obtain
\begin{equation}
	\begin{aligned}
		\EE_{\mathrm{noisy}}[\tilde s_k^2]
		\leq
		\sum_{j = 0}^\np C_{k, j}
		=
		\EE_{\mathrm{ideal}}[\tilde s_k^2]
		\leq
		s_k^2 (k + 1) H_{k + 1} \,.
	\end{aligned}
\end{equation}
We now adapt the argument in \cite[App.~D, Eqs.~(D11)--(D13)]{Chen21RobustShadowEstimation} to the empirical averages in \eqref{eq:calibrated-frame-appendix} under the assumptions of \cref{thm:robust-sampling-methods} (except for state preparation and the lower bound on $\ncal$).
Let $\beta, \epsilon_1, \epsilon_2, \delta_1, \delta_2$ be as in \cref{thm:robust-sampling-methods}.
Suppose that $\epsilon_{\mathrm{SP}} < 1 / 2$ and $\epsilon_1 > 2 \epsilon_{\mathrm{SP}} / (1 - 2 \epsilon_{\mathrm{SP}})$, and set
\begin{equation}
	\begin{aligned}
		t
		&\coloneqq
		\frac{\epsilon_1}{1 + \epsilon_1} - 2 \epsilon_{\mathrm{SP}}
		>
		0 \,.
	\end{aligned}
\end{equation}
For $\ncal$ independent calibration shots satisfying
\begin{equation}
	\ncal
	\geq
	\frac{1}{\delta_1 \beta^2 t^2} \sum_{k = 1}^\np (k + 1) H_{k + 1} \,,
\end{equation}
the union bound and Chebyshev's inequality give, as in \eqref{eq:union-bound},
\begin{equation}
	\begin{aligned}
		\PP\left(\max_{1 \leq k \leq \np} \frac{\abs{\hat f_k - a_k f_k}}{s_k} \geq t \beta\right)
		&\leq
		\frac{1}{\ncal \beta^2 t^2} \sum_{k = 1}^\np (k + 1) H_{k + 1}
		\leq
		\delta_1 \,.
	\end{aligned}
\end{equation}
Since $\hat f_0 = f_0 = a_0 = 1$, with probability at least $1 - \delta_1$, for every $0 \leq k \leq \np$,
\begin{equation}
	\begin{aligned}
		\abs{\frac{\hat f_k}{f_k} - a_k}
		&<
		\frac{t \beta s_k}{\abs{f_k}}
		<
		t \,.
	\end{aligned}
\end{equation}
In particular,
\begin{equation}
	\begin{aligned}
		\abs{\frac{\hat f_k}{f_k}}
		&\geq
		a_k - t
		\geq
		1 - 2 \epsilon_{\mathrm{SP}} - t
		=
		\frac{1}{1 + \epsilon_1}
		>
		0 \,.
	\end{aligned}
\end{equation}
Therefore,
\begin{equation}
	\begin{aligned}
		\abs{\frac{f_k}{\hat f_k} - 1}
		=
		\frac{\abs{1 - \hat f_k / f_k}}{\abs{\hat f_k / f_k}}
		<
		\frac{1 - a_k + t}{a_k - t}
		\leq
		\frac{2 \epsilon_{\mathrm{SP}} + t}{1 - 2 \epsilon_{\mathrm{SP}} - t}
		=
		\epsilon_1 \,,
	\end{aligned}
\end{equation}
and
\begin{equation}
	\begin{aligned}
		\max_{0 \leq k \leq \np} \abs{\frac{s_k}{\hat f_k}}
		&=
		\max_{0 \leq k \leq \np} \frac{\abs{s_k / f_k}}{\abs{\hat f_k / f_k}}
		\leq
		\frac{1 + \epsilon_1}{\beta} \,.
	\end{aligned}
\end{equation}
Then, the remainder of the proof in \cref{sec:proof-robust-sampling} applies without modification.
Consequently, with probability at least $(1 - \delta_1)(1 - \delta_2) \geq 1 - \delta_1 - \delta_2$, $\widehat\frameop$ is invertible and
\begin{equation}
	\abs{\hat E_{\phi, R}^{\mathrm{rob}} - \sandwich{\phi}{\rho}{R}}
	<
	\epsilon_1 + \epsilon_2 \,.
\end{equation}

\section{Overlap derivatives for the force bias and local energy}
\label{sec:overlap-derivatives}
In this section, we detail the analytical formulas of the first and second order derivatives of the overlap estimator used to compute the force bias and the local energy. 
\subsection{Shadow overlap and first derivatives}

We first recall some definitions and setting some conventions. For a fixed snapshot $(g,Z)$, we use the complex conjugate $E(\phi)=\overline{E_{\phi,R}(g,Z)}$ of the estimator in \cref{eq:overlap-estimator}. With this convention, $E(\phi)$ is linear in the walker ket $\ket{\phi}$. Writing $\phi=(g_\phi)_{[\nm],R}$ for the $\nm\times\np$ matrix of occupied walker orbitals, we define
\begin{equation}
    \label{eq:derivative-CX}
    \begin{aligned}
        P &= \1_{R,[\nm]},
        & B &= g_{Z,R}^{\ad}g_{Z,[\nm]},\\
        C(\phi) &= P\phi,
        & X(\phi) &= B\phi.
    \end{aligned}
\end{equation}
The matrices $P$ and $B$ are independent of the walker, and $C$ and $X$ are the adjoints of $C_\phi$ and $X_\phi(w)$ in \cref{sec:shadows}. Since $d_r(C^\ad,X^\ad)=\overline{d_r(C,X)}$ and the estimator coefficients are real, we have
\begin{equation}
    \label{eq:derivative-estimator}
    \begin{aligned}
        E(\phi) &= \sum_{r=0}^{\np} c_r d_r(C,X),
        & c_r &= (-1)^{\np-r}
            \frac{\binom{\nm+1}{r}}{\binom{\np}{r}},\\
        \det(C+tX) &= \sum_{r=0}^{\np} d_r(C,X)t^r.
    \end{aligned}
\end{equation}
For snapshots collected on
$(\ket{R}+\ket{\Psi_{\textrm{T}}})/\sqrt{2}$ with
$\braket{R}{\Psi_{\textrm{T}}}=0$, the overlap estimator is
\begin{equation}
    \label{eq:shadow-overlap-derivatives}
    \widehat f(\phi)
    = \frac{2}{\numsamples}\sum_{j=1}^{\numsamples}E_j(\phi)
      - \braket{R}{\phi}.
\end{equation}
For a square matrix $K$, Jacobi's formula for the derivative of the determinant of a matrix gives
\begin{equation}
    \mathrm{d}\det K
    = \operatorname{tr}\!\left[
        \operatorname{adj}(K)\,\mathrm{d}K
    \right].
\end{equation}
Applying it to $K=C+tX$ at fixed $t$, with $\mathrm{d}C=P\,\mathrm{d}\phi$ and $\mathrm{d}X=B\,\mathrm{d}\phi$,
leads to
\begin{equation}
    \mathrm{d}\det(C+tX)
    = \operatorname{tr}\!\left[
        \operatorname{adj}(C+tX)(P+tB)\,\mathrm{d}\phi
    \right].
\end{equation}
The adjugate is also a polynomial in $t$. We expand it as $\operatorname{adj}(C+tX)=\sum_{r=0}^{\np-1}A_rt^r$. Multiplication by $P$ preserves the power of $t$, while multiplication by $tB$ increases it by one. Therefore, equating coefficients of $t^r$ gives
\begin{equation}
    \mathrm{d}d_r(C,X)
    = \operatorname{tr}\!\left[
        (A_rP+A_{r-1}B)\,\mathrm{d}\phi
    \right],
    \qquad r=0,\ldots,\np,
\end{equation}
where $A_{-1}=A_\np=0$. Summing these coefficient derivatives with
weights $c_r$ gives
\begin{equation}
    \label{eq:fb-estimator-gradient}
    \begin{aligned}
        \nabla_\phi E &= (F^C P+F^X B)^T,\\
        F^C &= \sum_{r=0}^{\np-1}c_r A_r,
        & F^X &= \sum_{r=1}^{\np}c_r A_{r-1}.
    \end{aligned}
\end{equation}
The transpose follows from writing the trace as $\mathrm{d}E=\sum_{pa}[\nabla_\phi E]_{pa}\,\mathrm{d}\phi_{pa}$. The reference overlap is $\braket{R}{\phi}=\det C=d_0(C,X)$, so its gradient follows from the same formula with $c_r=\delta_{r0}$.

The sums in \cref{eq:fb-estimator-gradient} can be evaluated in a common eigenbasis when $X$ is invertible and $Y=X^{-1}C$ is diagonalizable. Writing $Y=U\diag(\nu_1,\ldots,\nu_\np)U^{-1}$ and factoring $C+tX=X(Y+tI)$, we obtain
\begin{equation}
    \operatorname{adj}(C+tX)
    = \det X\,U
      \diag_a\!\left[\prod_{b\ne a}(\nu_b+t)\right]
      U^{-1}X^{-1}.
\end{equation}
Taking the coefficient of $t^r$ yields
\begin{equation}
    \label{eq:fb-adjugate-eigen}
    A_r
    = \det X\,U
      \diag_a\!\left[e_{\np-1-r}(\nu_{\setminus a})\right]
      U^{-1}X^{-1}.
\end{equation}
Here $\nu_{\setminus a}$ is the list of eigenvalues with $\nu_a$ omitted, and $e_j$ is defined in \cref{eq:elementary-symmetric-polynomial}. To compute $F^C$ and $F^X$, we first apply the weights $c_r$ in \cref{eq:fb-estimator-gradient} to the diagonal entries in \cref{eq:fb-adjugate-eigen}. This gives two diagonal matrices. We then multiply each by the common matrix factors, so we only need to form the two sums $F^C$ and $F^X$ as dense matrices. Diagonalizing $Y$ and forming these sums costs $\LandauO(\np^3)$. The products $F^C P$ and $F^X B$ cost $\LandauO(\nm\np^2)$. Since $\np\leq\nm$, the total gradient cost per snapshot is $\LandauO(\nm\np^2)$ when the common eigenbasis is available.

Substituting the gradients from \cref{eq:fb-estimator-gradient} into \cref{eq:shadow-overlap-derivatives} gives
\begin{equation}
    \nabla_\phi\widehat f
    = \frac{2}{\numsamples}\sum_{j=1}^{\numsamples}
      \bigl(F_j^C P+F_j^X B_j\bigr)^T
      - \bigl(\operatorname{adj}(C)P\bigr)^T,
\end{equation}
where the last term is the gradient of the reference overlap $\braket{R}{\phi}=\det C$. By the chain rule, the derivative in \cref{eq:fb-final} is
\[
    F_{v_\gamma}'(0)
    = \i\operatorname{tr}\!\left[
        (L^\gamma)^T(\nabla_\phi \widehat f)\phi^T
      \right]
\]
where we can now replace the expression for the gradient above. We are now ready to define the estimator of force bias $\bar x_\gamma$
\begin{equation}
    \widehat{\bar x}_\gamma
    = -\i\sqrt{\Delta\tau}\sum_{pq}L^\gamma_{pq}
      \frac{[(\nabla_\phi\widehat f)\phi^T]_{pq}}
           {\widehat f(\phi)}.
\end{equation}
We compute $\frac{[(\nabla_\phi\widehat f)\phi^T]_{pq}}            {\widehat f(\phi)}$ once per walker, provided $\widehat f(\phi)\ne 0$, and reuse it for every Cholesky matrix. When $X$ is invertible and $Y=X^{-1}C$ is diagonalizable for every snapshot in $\numsamples$, the total force-bias cost per walker is
\begin{equation}
    \label{eq:fb-cost}
    \LandauO\!\left(
        \numsamples\nm\np^2+\nm^2\np+N_\gamma\nm^2
    \right).
\end{equation}
The three terms are the costs of evaluating the snapshot gradients, forming the shared Green's function, and contracting it with all Cholesky matrices. The middle term can be absorbed into the first when $\numsamples\np\geq\nm$, as it happens in practice. If for some snapshot $X$ is singular, or if $X$ is invertible but $X^{-1}C$ is not diagonalizable, \cref{eq:fb-estimator-gradient} still holds. In either case, one can evaluate the adjugate at $\np$ distinct values of $t$ and recover its coefficients by polynomial interpolation, at a worse asymptotical cost of $\LandauO\!\left(\np^4\right)$ since each entry has degree at most $\np-1$. In practice, for small values $\np$, it might be faster to use polynomial interpolation rather than the derivation detailed above, due its smaller prefactors.

\subsection{Second derivatives and local energy}
We now give the analytical expression to compute the Hessian of the overlap function contracted with $D_\gamma=L^\gamma\phi$. In particular, we have two ways of computing these contractions, one requiring only second directional derivatives and the other requiring the full Hessian. Which method is in practice more advantageous will depend on the number of Cholesky vectors relative to the dimension of the Hessian $\nm\np$ as discussed at the end. 

We begin with the first method. Following \cref{eq:le-cholesky-derivative}, the local energy can be
written as
\begin{equation}
    \label{eq:le-assembled}
    E^L
    = H_0 + \sum_{pq}h_{pq}G_{pq}
      + \frac{1}{2f(\phi)}
        \sum_\gamma \nabla_\phi^2 f[D_\gamma,D_\gamma].
\end{equation}
The one-body term uses the same mixed Green's function as the
force bias. For a fixed snapshot and Cholesky matrix $L^\gamma$,
define
\[
    D_\gamma=L^\gamma\phi,\qquad
    M(t)=C+tX=(P+tB)\phi,\qquad
    N_{D_\gamma}(t)=(P+tB)D_\gamma,
\]
where $P$, $B$, $C$, and $X$ are given in \cref{eq:derivative-CX}.
For nonsingular $M(t)$, differentiating Jacobi's formula from the
preceding subsection at fixed $t$ gives
\begin{equation}
    \label{eq:le-jacobi-second}
    \begin{aligned}
        \nabla_\phi^2[\det M(t)][D_\gamma,D_\gamma]
        &= \sum_{p,a,q,b} [D_\gamma]_{pa}[D_\gamma]_{qb}
           \frac{\partial^2\det M(t)}
                {\partial\phi_{pa}\,\partial\phi_{qb}}\\
        &= \det M(t)\left\{
           \bigl[\operatorname{tr}(M^{-1}N_{D_\gamma})\bigr]^2
           - \operatorname{tr}\bigl[(M^{-1}N_{D_\gamma})^2\bigr]
           \right\},
    \end{aligned}
\end{equation}
where $[D_\gamma]_{pa}$ denotes the $(p,a)$-th element of $D_\gamma$, and we have omitted the dependence on $t$ in $M=M(t)$ and $N_{D_\gamma}=N_{D_\gamma}(t)$ in the last line.

We use the same eigenbasis of $Y=X^{-1}C$ as in \cref{eq:fb-adjugate-eigen} and write $\widetilde N_{D_\gamma}(t)=U^{-1}X^{-1}N_{D_\gamma}(t)U$. In this basis, each ordered pair $a\ne b$ in the difference of traces in \cref{eq:le-jacobi-second} has denominator $(\nu_a+t)(\nu_b+t)$. These factors cancel against $\det M(t)=\det X\prod_j(\nu_j+t)$, giving
\begin{equation}
    \nabla_\phi^2[\det M(t)][D_\gamma,D_\gamma]
    = \det X\sum_{a\ne b}
        \prod_{j\notin\{a,b\}}(\nu_j+t)
        \sum_{k=0}^{2}\kappa_{ab}^{(k)}(D_\gamma)t^k,
\end{equation}
where $\kappa_{ab}^{(k)}(D_\gamma)$ is the coefficient of $t^k$ in
\[
    [\widetilde N_{D_\gamma}(t)]_{aa}[\widetilde N_{D_\gamma}(t)]_{bb}
    -[\widetilde N_{D_\gamma}(t)]_{ab}[\widetilde N_{D_\gamma}(t)]_{ba}.
\]
As in the first-derivative calculation, we extract the coefficients of $t^r$ and sum them with weights $c_r$ from \cref{eq:derivative-estimator}. This yields the contracted Hessian of a single snapshot,
\begin{equation}
    \label{eq:le-hessian-eigen}
    \begin{aligned}
        \nabla_\phi^2 E[D_\gamma,D_\gamma]
        &= \det X\sum_{a\ne b}\sum_{k=0}^{2}
           \Lambda_{ab}^{(k)}\kappa_{ab}^{(k)}(D_\gamma),\\
        \Lambda_{ab}^{(k)}
        &= \sum_{r=0}^{\np}c_r\,
           e_{\np-2-r+k}(\nu_{\setminus\{a,b\}}).
    \end{aligned}
\end{equation}
Here $\nu_{\setminus\{a,b\}}$ is the list of eigenvalues with $\nu_a$ and $\nu_b$ omitted, and $e_j=0$ unless $0\leq j\leq\np-2$. To compute the weights, we first form the polynomial $\prod_{j=1}^{\np}(\nu_j+t)$. For each pair $a\ne b$, we divide out the factors $(\nu_a+t)$ and $(\nu_b+t)$ and use the remaining coefficients to form the three sums over $r$, one for each $k=0,1,2$. This takes $\LandauO(\np)$ work per pair and $\LandauO(\np^3)$ for all pairs. The weights depend only on the walker and snapshot, so we compute them once and reuse them for every Cholesky matrix.
For a snapshot $j$, we recall that the overlap estimator is defined as $\widehat f_j(\phi)=2E_j(\phi)-\det C$. Its Hessian contraction follows from \cref{eq:le-hessian-eigen},
\begin{equation}\label{eq:hes_dir_final}
    \begin{aligned}
        \nabla_\phi^2\widehat f_j[D_\gamma,D_\gamma]
        &= 2\nabla_\phi^2 E_j[D_\gamma,D_\gamma]
           - \nabla_\phi^2[\det C][D_\gamma,D_\gamma]\\
        &= 2\det X_j \sum_{a\ne b}\sum_{k=0}^{2}
           \Lambda_{j,ab}^{(k)}\kappa_{j,ab}^{(k)}(D_\gamma)
           - \nabla_\phi^2[\det C][D_\gamma,D_\gamma].
    \end{aligned}
\end{equation}
Averaging over multiple snapshots, we arrive at the following expression
\begin{equation}
    \nabla_\phi^2\widehat f[D_\gamma,D_\gamma]
    = \frac{1}{\numsamples}\sum_{j=1}^{\numsamples}
      \nabla_\phi^2\widehat f_j[D_\gamma,D_\gamma].
\end{equation}
So we have now found an expression for the last term of \cref{eq:le-assembled}. The Hessian of the reference overlap, the second term in \cref{eq:hes_dir_final} is common to all snapshots and can be subtracted once after averaging the snapshot terms. For each $D_\gamma$ and snapshot, forming $PD_\gamma$ and $BD_\gamma$ costs $\LandauO(\nm\np^2)$. The change of basis costs $\LandauO(\np^3)$, and evaluating the sum in \cref{eq:le-hessian-eigen} costs $\LandauO(\np^2)$. Since $\np\leq\nm$, the combined cost is $\LandauO(\nm\np^2)$ per snapshot and Cholesky matrix. We compute $D_\gamma=L^\gamma\phi$ once per walker and Cholesky matrix at a cost of $\LandauO(\nm^2\np)$ and reuse it for every snapshot. For nonsingular $C$, we factor $C$ once per walker and evaluate the reference Hessian contraction for each $D_\gamma$. This costs $\LandauO(N_\gamma\np^3)$ per walker, independently of the number of snapshots. Since $\np^3\leq\nm^2\np$, the reference cost is absorbed into the cost of forming the $D_\gamma$ matrices. Thus, when $X$ is invertible and $Y=X^{-1}C$ is diagonalizable for all $\numsamples$ snapshots and $C$ is nonsingular, the total cost of the two-body contribution per walker is
\begin{equation}
    \mathcal C_{\mathrm{dir}} =\LandauO\!\left(
        N_\gamma\numsamples\nm\np^2
        + N_\gamma\nm^2\np
    \right).
\end{equation}
We refer to this approach as directional evaluation and to its cost as $\mathcal C_{\mathrm{dir}}$. If $X$ is singular, or if $X$ is invertible but $X^{-1}C$ is not diagonalizable, the second derivative remains a polynomial in $t$ of degree at most $\np$. Its coefficients can therefore be recovered by interpolation at $\np+1$ distinct nodes. Whenever $M(t)$ is singular, the Hessian contraction can be evaluated without a matrix inverse by extracting twice the coefficient of $s^2$ in $\det(M(t)+sN_{D_\gamma}(t))$ through polynomial interpolation in the auxiliary variable $s$. The same procedure applies to the reference overlap when $C$ is singular, corresponding to a walker orthogonal to $\ket{R}$, by setting $t=0$. Evaluating the reference contribution then costs $\LandauO(N_\gamma\np^4)$ per walker, independently of the number of snapshots.

For spin-separated shadows, the estimator is the product of the two spin-sector estimators. Writing $\partial_D E_\sigma$ and $\partial_D^2 E_\sigma$ for the first and second directional derivatives in sector $\sigma$ along $D_{\gamma\sigma}$, the product rule gives
\begin{equation}
    \label{eq:le-spin-product}
    \begin{aligned}
        \nabla_\phi^2 E[D_\gamma,D_\gamma]
        &= (\partial_{D_{\gamma\uparrow}}^2 E_\uparrow)
           E_\downarrow\\
        &\quad +2(\partial_{D_{\gamma\uparrow}}E_\uparrow)
           (\partial_{D_{\gamma\downarrow}}E_\downarrow)\\
        &\quad +E_\uparrow
           (\partial_{D_{\gamma\downarrow}}^2 E_\downarrow).
    \end{aligned}
\end{equation}
An alternative way to evaluate the two-body contribution in \cref{eq:le-assembled} is to average the Hessian over all snapshots before contracting it with the Cholesky matrices. Defining
\begin{equation}
    \label{eq:le-dense-hessian}
    Q_{pa,qb}
    =\frac{1}{\numsamples}
      \sum_{j=1}^{\numsamples}
      \frac{\partial^2 E_j}
           {\partial\phi_{pa}\partial\phi_{qb}},
\end{equation}
and writing $d_\gamma=\operatorname{vec}(D_\gamma)$, the Hessian contraction entering the local energy becomes
\begin{equation}
    \nabla_\phi^2\widehat f[D_\gamma,D_\gamma]
    =2d_\gamma^T Qd_\gamma
     -\nabla_\phi^2[\det C][D_\gamma,D_\gamma].
\end{equation}
We construct $Q$ once per walker and reuse it for every Cholesky matrix. Since $\det(C+tX)$ is a polynomial of degree at most $\np$, the estimator in \cref{eq:derivative-estimator} can be expressed as a weighted sum of determinants evaluated at $\np+1$ interpolation nodes $t_j$,
\begin{equation}
    E=\sum_{j=0}^{\np}w_j\det M(t_j).
\end{equation}
The interpolation weights $w_j$ are independent of the walker, so the Hessian of $E$ is the same weighted sum of the Hessians of $\det M(t_j)$. For each nonsingular $M(t_j)$, we define the
$\np\times\nm$ matrix
\begin{equation}
    \label{eq:le-dense-theta}
    \Theta_j=M(t_j)^{-1}(P+t_jB),
\end{equation}
so that $M(t_j)^{-1}N_{D_\gamma}(t_j)=\Theta_jD_\gamma$. Expanding the traces in \cref{eq:le-jacobi-second} and collecting the terms multiplying $[D_\gamma]_{pa}[D_\gamma]_{qb}$ gives
\begin{equation}
    \label{eq:le-double-theta}
    [\nabla_\phi^2 E]_{pa,qb}
    =\sum_{j=0}^{\np}w_j\det M(t_j)
    \left[
        (\Theta_j)_{ap}(\Theta_j)_{bq}
        -(\Theta_j)_{aq}(\Theta_j)_{bp}
    \right].
\end{equation}
With $\theta_j=\operatorname{vec}(\Theta_j^T)$, the first product in brackets corresponds to the outer product $\theta_j\theta_j^T$, while the second is obtained by exchanging the indices $a$ and $b$. We therefore accumulate the weighted outer products over all snapshots and interpolation nodes as a single matrix product and perform the index permutation once at the end.
The matrices $\Theta_j$ can be computed by solving the linear systems $M(t_j)\Theta_j=P+t_jB$. For each node, the LU decomposition of $M(t_j)$ costs $\LandauO(\np^3)$, while solving the linear system with $\nm$ right-hand sides costs $\LandauO(\nm\np^2)$. For all $\np+1$ nodes, this gives a total cost of $\LandauO(\np^4+\nm\np^3)$ per snapshot.

Alternatively, we can reuse the common eigenbasis of $Y=X^{-1}C$ introduced in \cref{eq:fb-adjugate-eigen}, giving
\begin{equation}
    \label{eq:le-dense-cubic-nodes}
    \Theta_j=U\diag_a\!\left[(\nu_a+t_j)^{-1}\right]
    U^{-1}X^{-1}(P+t_jB).
\end{equation}
This reduces the cost of the matrix factorizations from $\LandauO(\np^4)$ to $\LandauO(\np^3)$ per snapshot, since a single diagonalization is sufficient for all interpolation nodes. Forming all $\Theta_j$ still requires $\LandauO(\nm\np^3)$ operations. In practice, for small $\np$, the first approach is faster despite the higher asymptotic cost of the matrix factorizations, owing to its smaller prefactor. In both cases, the dominant cost is the construction of the $\np+1$ products in \cref{eq:le-double-theta}. Since each vector $\theta_j$ has length $\nm\np$, each product costs $\LandauO(\nm^2\np^2)$, giving a total cost of $\LandauO(\nm^2\np^3)$ per snapshot. When $N_{\gamma}<\nm\np$, this cost can be reduced by observing that the local energy only requires the action of $Q$ within the subspace spanned by the vectors $d_\gamma$.  Let the columns of $V\in\mathbb{C}^{(\nm\np)\times r}$ form an orthonormal basis for this subspace, obtained through a rank-revealing QR decomposition, with $r\leq\min(N_\gamma,\nm\np)$. Writing $d_\gamma=Vb_\gamma$, where $b_\gamma=V^\ad d_\gamma$, gives
\begin{equation}
    \label{eq:le-projected-hessian}
    d_\gamma^T Qd_\gamma
    =b_\gamma^T Q_r b_\gamma,
    \qquad Q_r=V^T QV.
\end{equation}
This identity is exact and reduces the dimension of the Hessian from $\nm\np$ to $r$.

To construct $Q_r$, we compute one Hessian--vector product for each column $u_\ell$ of $V$. Let $\Delta_\ell$ be the $\nm\times\np$ matrix obtained by reshaping $u_\ell$, so that $u_\ell=\operatorname{vec}(\Delta_\ell)$. Since $Q$ is symmetric, differentiating the quadratic form $u_\ell^T Q u_\ell$ with respect to the entries of $u_\ell$, while keeping $Q$ fixed, gives
\begin{equation}
    Qu_\ell
    = \frac{1}{2}\nabla_{u_\ell}(u_\ell^T Q u_\ell)
    = \frac{1}{2\numsamples}
      \sum_{j=1}^{\numsamples}
      \nabla_{u_\ell}\!\left(
          \nabla_\phi^2 E_j[\Delta_\ell,\Delta_\ell]
      \right).
\end{equation}
We evaluate the Hessian contraction using \cref{eq:le-hessian-eigen} with $D_\gamma$ replaced by $\Delta_\ell$. Differentiation with respect to $u_\ell$ only requires differentiating the coefficients $\kappa_{ab}^{(k)}(\Delta_\ell)$, since the weights $\Lambda_{ab}^{(k)}$ are independent of $\Delta_\ell$. Each Hessian--vector product therefore costs $\LandauO(\nm\np^2)$ per snapshot.

We note that the full Hessian $Q$ can be constructed without interpolation by computing one Hessian--vector product for each of the $\nm\np$ canonical basis vectors of $\mathbb{C}^{\nm\np}$. Each such product yields one column of $Q$ and can be evaluated at a cost of $\LandauO(\nm\np^2)$ per snapshot by exploiting the same common eigenbasis introduced in \cref{eq:fb-adjugate-eigen}. This would yield the same asymptotic cost of $\LandauO(\nm^2\np^3)$ per snapshot as the interpolation-based approach detailed above. We therefore use polynomial interpolation, which allows us to accumulate the Hessian contributions from all snapshots through a single matrix multiplication.

For spin-separated shadows, $E_j=E_{j\uparrow}E_{j\downarrow}$, and the Hessian of each snapshot has the block form
\begin{equation}
    \label{eq:le-spin-hessian}
    \nabla_\phi^2E_j=
    \begin{pmatrix}
        E_{j\downarrow}\nabla_{\phi_\uparrow}^2E_{j\uparrow} & g_{j\uparrow}g_{j\downarrow}^T\\
        g_{j\downarrow}g_{j\uparrow}^T & E_{j\uparrow}\nabla_{\phi_\downarrow}^2E_{j\downarrow}
    \end{pmatrix},
    \qquad g_{j\sigma}=\operatorname{vec}(\nabla_{\phi_\sigma}E_{j\sigma}),
\end{equation}
which reproduces \cref{eq:le-spin-product} when contracted with $d_\gamma$ and is accumulated per snapshot before averaging.

We denote by $\mathcal C_{\mathrm{dense}}$ the cost of constructing the full Hessian $Q$ and contracting it with all $d_\gamma$, which we call the dense evaluation, and by $\mathcal C_{\mathrm{proj}}$ the cost of constructing its projection $Q_r$ onto the subspace spanned by the $d_\gamma$ and contracting it with all $b_\gamma$, which we call the projected evaluation. Including the construction of the basis $V$ and the formation of the directions $D_\gamma$, the total costs per walker are
\begin{align}
    \mathcal C_{\mathrm{dense}}
    &=\LandauO\!\left(
        \numsamples\nm^2\np^3+N_\gamma\nm^2\np^2
    \right),
    \label{eq:le-dense-cost}\\
    \mathcal C_{\mathrm{proj}}
    &=\LandauO\!\left(
        \numsamples r\nm\np^2
        +N_\gamma\nm\np r
        +N_\gamma\nm^2\np
    \right).
    \label{eq:le-projected-cost}
\end{align}

Since $r\leq\min(N_\gamma,\nm\np)$, the cost of the projected evaluation is bounded above by that of both the directional and dense evaluations. When the matrix whose columns are the vectors $d_\gamma$ has maximal rank, $r=\min(N_\gamma,\nm\np)$, the cost of the projected evaluation coincides with that of the directional evaluation for $N_\gamma<\nm\np$ and with that of the dense evaluation otherwise. The dense formulation is particularly attractive when combined with VCE, since the Hessian is constructed in the active space while the number of Cholesky matrices is determined by the full Hamiltonian.
In practice, the fastest evaluation is set by the number of Cholesky vectors relative to the Hessian dimension $\nm\np$ of a spin sector. For $N_\gamma\geq\nm\np$, the projection does not reduce the dimension, $r=\nm\np$, and the projected and dense evaluations share the fifth-order leading cost; the dense evaluation is faster, since it builds $Q$ from $\np+1$ outer products per snapshot instead of $\nm\np$ Hessian--vector products. For $N_\gamma<\nm\np$, $r=N_\gamma$ and the projected cost coincides with that of the directional approach. However, due to smaller prefactors, the dense evaluation remains faster down to $N_\gamma\approx0.1$--$0.15\,\nm\np$ in our benchmarks. Below this ratio, the directional approach is the fastest. For the hydrogen and beryllium chains of \cref{fig:time_scaling} we therefore automatically select, for each system, the faster of the dense and directional evaluations based on  our cost model. 
\section{Virtual correlation energy}
\label{sec:vce-reduction}

Given the limited quantum resources available, we use the virtual correlation energy method described in \cite{Jiang25MPSTrialAFQMC} to partition the orbitals into core, active, and external virtual spaces. We use the quantum device to prepare and measure the active-space trial state, while the AFQMC walkers propagate in the full space and can capture correlation outside the active space.
We write the walker matrix as
\begin{equation}
    \label{eq:vce-walker-blocks}
    \phi=\begin{pmatrix}\phi_c\\\phi_a\\\phi_v\end{pmatrix},
    \qquad \np_{\mathrm{vce}}=\np_c+\np,
\end{equation}
where $\np_{\mathrm{vce}}$ is the total number of electrons , and $\np_c$ and $\np$ are the numbers of core and active electrons in the trial state, respectively. The matrices $\phi_c$, $\phi_a$, and $\phi_v$ contain the walker rows associated with the core, active, and external virtual orbitals, respectively. Each block contains all $\np_{\mathrm{vce}}$ occupied walker columns.
For the trial in \cref{eq:vce-trial-factorization}, let $K=\Xi_c^\dagger\phi_c\in\mathbb{C}^{\np_c\times\np_{\mathrm{vce}}}$, where $\Xi_c$ is the occupied-orbital matrix of the core determinant $\ket{\Xi_c}$. The virtual row block $\phi_v$ does not contribute to the overlap because the trial has no occupied external virtual orbitals. Assume first that $K$ has full row rank and take its thin singular value decomposition,
\begin{equation}
    \label{eq:vce-core-svd}
    K=U_c\Sigma_c V_c^\dagger,
    \qquad V=(V_c\;V_a),
    \qquad K V_a=0.
\end{equation}
Here $U_c$ and $\Sigma_c$ are $\np_c\times\np_c$, $V_c$ is $\np_{\mathrm{vce}}\times\np_c$, and the columns of $V_a\in\mathbb{C}^{\np_{\mathrm{vce}}\times\np}$ complete $V_c$ to a unitary matrix $V$. Projecting the active row block onto this null space and taking a thin QR decomposition gives
\begin{equation}
    \label{eq:vce-active-qr}
    A=\phi_a V_a=\widetilde\phi_a R,
    \qquad \widetilde\phi_a^\dagger\widetilde\phi_a=1_{\np},
\end{equation}
provided $A$ has full column rank. Thus, $\widetilde\phi_a$ defines a normalized active-space Slater determinant. Multiplying the columns on the right by $V$ and the core rows on the left by $U_c^\dagger$ gives
\begin{equation}
    \begin{pmatrix}U_c^\dagger&0\\0&I\end{pmatrix}
    \begin{pmatrix}K\\\phi_a\end{pmatrix}V
    =
    \begin{pmatrix}
        \Sigma_c&0\\
        \phi_a V_c&A
    \end{pmatrix}.
\end{equation}
The zero upper-right block means that all $\np_c$ occupied core trial orbitals must overlap with the first $\np_c$ columns. This gives the factor $\det\Sigma_c$ in the transformed matrix. The remaining $\np$ columns define the unnormalized active-space walker $\ket{A}$, whose overlap with the active trial is $\braket{\Psi_{\textrm{T},a}}{A}$. Undoing the transformations and using $\ket{A}=\det R\,\ket{\widetilde\phi_a}$ gives the full overlap
\begin{equation}
    \label{eq:vce-determinant-reduction}
    \begin{aligned}
        \braket{\Psi_{\textrm{T}}}{\phi}
        &= \frac{\det\Sigma_c}
                {\det(U_c^\dagger)\det V}
           \braket{\Psi_{\textrm{T},a}}{A}\\
        &= \frac{\det\Sigma_c\,\det R}
                {\det(U_c^\dagger)\det V}
           \braket{\Psi_{\textrm{T},a}}{\widetilde\phi_a}\\
        &= \mathcal N(\phi)
           \braket{\Psi_{\textrm{T},a}}{\widetilde\phi_a}.
    \end{aligned}
\end{equation}
This reduction holds for any $\np$-electron active trial state. In the shadow calculation, we estimate the active overlap from the saved snapshots and multiply it by the classical prefactor, so that
$\widehat f(\phi)=\mathcal N(\phi)\widehat f_a(\widetilde\phi_a)$.

When using spin-separated shadows, we apply the reduction separately in each spin sector. With the $\alpha$ sector ordered before the $\beta$ sector in both the trial and the walker, we obtain
\begin{equation}
    \label{eq:vce-prefactor}
    \mathcal N(\phi)
    =\prod_{\sigma\in\{\alpha,\beta\}}
      \frac{\det\Sigma_c^\sigma\,\det R^\sigma}
           {\det[(U_c^\sigma)^\dagger]\det V^\sigma},
    \qquad
    \ket{\widetilde\phi_a}
    =\ket{\widetilde\phi_a^\alpha}
      \otimes\ket{\widetilde\phi_a^\beta}.
\end{equation}
The reduced walker factors by spin, while the overlap with a
correlated active trial is a single many-body overlap.

For the force bias and local energy in \cref{eq:fb-final,eq:le-directional}, the orbital transformation is applied to the full walker before the reduction. Differentiation acts on the complete product
$\mathcal N(\phi)\braket{\Psi_{\textrm{T},a}}{\widetilde\phi_a(\phi)}$
because both the prefactor and the reduced determinant depend on the walker.
\begin{table}[h]
\centering
\small\setlength{\tabcolsep}{3pt}
\begin{tabular}{lcccccc}
\toprule
 & \ac{HF} & CCSD & CCSD(T) & \makecell{\ac{QC-AFQMC},\\ exact energy} & \ac{ph-AFQMC} & \ac{QC-AFQMC} \\
\midrule
Reactants (Ha) & $-270.9266$ & $-272.2684$ & $-272.3275$ & $-272.320(10)$ & $-272.329(10)$ & $-272.320(10)$ \\
\ac{TS} (Ha) & $-270.8558$ & $-272.2357$ & $-272.3041$ & $-272.292(7)$ & $-272.295(7)$ & $-272.293(6)$ \\
Product (Ha) & $-270.9517$ & $-272.3209$ & $-272.3808$ & $-272.373(5)$ & $-272.382(5)$ & $-272.373(5)$ \\
\midrule
Barrier (mHa) & $70.8$ & $32.7$ & $23.5$ & $28(12)$ & $34(12)$ & $27(12)$ \\
Reaction energy (mHa) & $-25.1$ & $-52.5$ & $-53.3$ & $-52(11)$ & $-53(11)$ & $-53(11)$ \\
\bottomrule
\end{tabular}
\caption{\label{tab:da-energies}
Total energies of the Diels--Alder reaction and the resulting barrier and reaction energy.
\ac{HF}, CCSD and CCSD(T): all-electron calculations in the aug-cc-pVTZ basis.
\ac{QC-AFQMC}: spin-separated shadows in the (18e,18o) active space with the \ac{VCE}; \ac{QC-AFQMC}, exact energy: energy of the \ac{QC-AFQMC} walkers computed exactly; \ac{ph-AFQMC}: classical calculations with the same seed as \ac{QC-AFQMC}.
Averages over $\tau > 2$\,Ha$^{-1}$, with one standard error in parentheses, from a reblocking analysis; the uncertainties of energy differences add those of the individual energies in quadrature.}
\end{table}

\section{Diels--Alder reaction}\label{app:da-reaction}
The Diels--Alder reaction is a cycloaddition between a conjugated diene and a dienophile, in which two new C--C $\sigma$ bonds are formed in a single concerted step to yield a six-membered ring. This reaction is among the most widely used ring-forming reactions in organic synthesis, with applications ranging from natural-product and pharmaceutical synthesis to polymer chemistry and bioorthogonal labeling, and it is the prototypical example of a pericyclic reaction governed by orbital symmetry. Here we consider the cycloaddition of cyclopentadiene and ethylene into norbornene. Despite its apparent simplicity, the reaction barrier is a demanding benchmark for electronic-structure methods, as it requires a balanced description of static and dynamic correlation. At the TS, the $\pi$ systems of the diene and the dienophile rearrange into the forming $\sigma$ bonds, which introduces partial multireference character, while dynamic correlation over the full virtual space substantially lowers the barrier. As a consequence, the predicted barrier is highly method-dependent. The geometries of the three configurations considered are optimized at the RHF/aug-cc-pVTZ level, and the \ac{TS} was confirmed by a single imaginary frequency. In this basis the system contains 52 electrons in 552 orbitals. The QC-AFQMC calculations use RHF orbitals and an (18e,18o) active space, which maps onto 36 qubits under the Jordan--Wigner transformation, and a Cholesky decomposition with a threshold of $10^{-5}$, which yields $2\,490$, $2\,396$ and $2\,369$ vectors for the reactants, the TS and the product.

\section{Diels--Alder QC-AFQMC energies}\label{app:da-energies}

\Cref{tab:da-energies} lists the total energies of all three structures and the resulting reaction barrier and reaction energy. In \ac{QC-AFQMC}, the walkers are propagated using shadow estimates of the overlaps and force bias. For the same ensemble of walkers, we evaluate the local energies both using shadows and exactly, using the full representation of the trial wavefunction. This is possible because the trial wavefunction we use is simply the HF state and the evaluation of overlaps is efficient, and would not be possible with a general trial wavefunction. The difference between the resulting energy estimates therefore isolates the error introduced by shadow estimation in the evaluation of the local energy, since both estimates share the same walker trajectories and weights. For comparison, we also report the energies obtained from classical \ac{ph-AFQMC} calculations with identical simulation parameters, random seed and trial wave function. Comparing these energies with the exact local energies evaluated on the \ac{QC-AFQMC} walkers allows us to assess the effect of shadow estimation on the walker propagation.

% \section*{Acronyms}
\input{myacronyms}

\bibliography{refs}
\end{document}

%% file: math.tex
\newtheorem{theorem}{Theorem}
\newtheorem{corollary}[theorem]{Corollary}
\newtheorem{lemma}[theorem]{Lemma}
\newtheorem{proposition}[theorem]{Proposition}

\newtheorem{definition}[theorem]{Definition}
\theoremstyle{definition}
\newcommand{\e}{\ensuremath\mathrm{e}}
\renewcommand{\i}{\ensuremath\mathrm{i}}

\DeclareMathOperator{\LandauO}{\mathrm{O}}

\renewcommand{\Re}{\operatorname{Re}}
\renewcommand{\Im}{\operatorname{Im}}

\DeclareMathOperator{\ran}{ran}

\DeclareMathOperator{\diag}{diag}
\newcommand{\fro}{\mathrm{F}}

\DeclareMathOperator{\linspan}{span}

\renewcommand{\L}{\operatorname{L}} %linear operators
\newcommand{\id}{\mathrm{id}}

\DeclareMathOperator{\Var}{Var}

\DeclareMathOperator{\End}{\mathrm{End}}

\DeclareMathOperator{\U}{U}%unitary group U(n)
\DeclareMathOperator{\GL}{GL}%general linear group GL()
\newcommand{\CC}{\mathbb{C}}
\newcommand{\RR}{\mathbb{R}}
\newcommand{\NN}{\mathbb{N}}
\newcommand{\1}{\mathds{1}}
\newcommand{\EE}{\mathbb{E}}
\newcommand{\PP}{\mathbb{P}}

\newcommand{\mc}[1]{\mathcal{#1}}

\newcommand{\mcH}{\mc{H}}
\renewcommand{\H}{\mcH}

\newcommand{\argdot}{{\,\cdot\,}}

\newcommand{\ad}{\dagger}

\newcommand{\normalord}[1]{\mathopen{:}#1\mathclose{:}}

\DeclarePairedDelimiterX\norm[1]\lVert\rVert{%
  \ifblank{#1}{\,\cdot\,}{#1}
}   % norm [Opus 2026-11-28] uncommented

\DeclarePairedDelimiterX{\iiiNorm}[1]{\lvert}{\rvert}{%
  \delimsize\lvert\delimsize\lvert#1\delimsize\rvert\delimsize\rvert%
}

\DeclarePairedDelimiterXPP\snorm[1]{}\lVert\rVert{_\infty}{\ifblank{#1}{\,\cdot\,}{#1}}   %spectral norm  =  (2->2)-norm

\DeclarePairedDelimiterXPP\twonorm[1]{}\lVert\rVert{_2}{\ifblank{#1}{\,\cdot\,}{#1}}   % 2-norm

\DeclarePairedDelimiterXPP\trnorm[1]{}\lVert\rVert{_1}{\ifblank{#1}{\,\cdot\,}{#1}}   % trace norm

\DeclarePairedDelimiterXPP\fnorm[1]{}\lVert\rVert{_{\fro}}{\ifblank{#1}{\,\cdot\,}{#1}}   % Fro-norm

\DeclarePairedDelimiterXPP\dnorm[1]{}\lVert\rVert{_\diamond}{\ifblank{#1}{\,\cdot\,}{#1}}   % diamond norm

\DeclarePairedDelimiterXPP\cbnorm[1]{}\lVert\rVert{_\mathrm{cb}}{\ifblank{#1}{\,\cdot\,}{#1}}   % CB-norm
\DeclarePairedDelimiterXPP\onenorm[1]{}\lVert\rVert{_{1\rightarrow 1}}{\ifblank{#1}{\,\cdot\,}{#1}}   % (1->1)-norm
\DeclarePairedDelimiterXPP\ddnorm[1]{}\lVert\rVert{_{\diamond\rightarrow \diamond}}{\ifblank{#1}{\,\cdot\,}{#1}}   % (\diamond->\diamond)-norm
\DeclarePairedDelimiterXPP\ssnorm[1]{}\lVert\rVert{_{\infty\rightarrow\infty}}{\ifblank{#1}{\,\cdot\,}{#1}}   % (\infty->\infty)-norm

\DeclarePairedDelimiterX\Set[1]\{\}{%
  
  #1
}

\DeclarePairedDelimiterX\innerp[2]{\langle}{\rangle}{%
  \ifblank{#1}{\,\cdot\,}{#1} , \ifblank{#2}{\,\cdot\,}{#2}%
}

\DeclarePairedDelimiter{\bra}{\langle}{\vert}
\DeclarePairedDelimiter{\ket}{\vert}{\rangle}

\DeclarePairedDelimiterX\braket[2]{\langle}{\rangle}%
  {#1\kern0.15ex\delimsize\vert\kern0.15ex\mathopen{}#2}

\DeclarePairedDelimiterX\ketbra[2]{\vert}{\vert}%
  {#1\kern0.15ex\delimsize\rangle\delimsize\langle\kern0.15ex\mathopen{}#2}
\DeclarePairedDelimiterX\sandwich[3]{\langle}{\rangle}%
  {#1\,\delimsize\vert\kern0.15ex\mathopen{}#2\kern0.15ex\delimsize\vert\kern0.15ex\mathopen{}#3}

\DeclarePairedDelimiterX\obraket[2]{(}{)}%
  {#1\kern0.15ex\delimsize\vert\kern0.15ex\mathopen{}#2}

\DeclarePairedDelimiterX\oketbra[2]{\vert}{\vert}%
  {#1\kern0.15ex\delimsize)\delimsize(\kern0.15ex\mathopen{}#2}

\DeclarePairedDelimiterX\osandwich[3]{(}{)}%
  {#1\,\delimsize\vert\kern0.15ex\mathopen{}#2\kern0.15ex\delimsize\vert\kern0.15ex\mathopen{}#3}

\newcommand{\myleft}{\mathopen{}\mathclose\bgroup\left}
\newcommand{\myright}{\aftergroup\egroup\right}

\newcommand{\frameop}{\mathcal M} %frame operator
\newcommand{\fock}{\mathcal F} % Fock space

\newcommand{\nm}{m} % number of modes
\newcommand{\np}{\eta}
\newcommand{\nso}{n} % number of spatial orbitals, \nso = \nm/2 [added by Claude Fable 5.2 (LLM), 2026-12-07]

\newcommand{\numsamples}{\mathbb{T}}
\newcommand{\ncal}{\mathbb{T}_{\mathrm{cal}}}
\newcommand{\focksec}[2]{\bigwedge^{#2}(\CC^{#1})} %first entry num modes, second entry num particles
\newcommand{\occset}[2]{\mathcal{S}_{#2, #1}} %first entry num modes, second entry num particles
\newcommand{\annihi}{f}
\newcommand{\create}{\annihi^\ad}
\newcommand{\num}{n}
\newcommand{\GRM}{\operatorname{GRM}}

%% file: myacronyms.tex
% [Opus 2026-11-02] Copy of bib/myacronyms.tex with acronyms for paper.tex added at the beginning.
% merged acronym list.

\begin{acronym}[ctrl-VQE]%\itemsep.5\baselineskip
% [Opus 2026-11-02] Acronyms added for paper.tex.
\acro{AFQMC}{auxiliary-field quantum Monte Carlo}
\acro{HF}{Hartree--Fock}
\acro{QC-AFQMC}{quantum-classical auxiliary-field quantum Monte Carlo}
\acro{QMC}{quantum Monte Carlo}
\acro{QSCI}{quantum-selected configuration interaction}
\acro{SD}{Slater determinant}
\acro{VCE}{virtual correlation energy}
\acro{TS}{transition state}

%A
\acro{AC}{acronym}
\acro{ACES}{averaged circuit eigenvalue sampling}
\acro{AGF}{average gate fidelity}
\acro{AHT}{average Hamiltonian theory}
\acro{AI}{artificial intelligence}
\acro{AKNS}{Ablowitz-Kaup-Newell-Segur}
\acro{AMA}{associated measurement assemblage}
\acro{AP}{Arbeitspaket}
\acro{AQFT}{approximate quantum Fourier transform}
\acro{ASA}{associated steering assemblage}
\acro{ASIC}{application-specific integrated circuit}
\acro{ASS}{algorithmic shadow spectroscopy}

%B
\acro{BE}{block encoding}
\acro{BEC}{Bose-Einstein condensation}
\acro{Biq Mac}{binary quadratic and Max-Cut}
\acro{BK}{Bravyi-Kitaev}
\acro{BLGE}{Bayesian linear gradient estimator}
\acro{BOG}{binned outcome generation}
\acro{BP}{branching program}
\acro{BS}{Boson Sampling}
\acro{BW}{brickwork}

%C
\acro{CAR}{canonical anticommutation relation}
\acro{CCR}{canonical commutation relation}
\acro{CDF}{cumulative distribution function}
\acro{CFD}{computational fluid dynamics}
\acro{CFG}{context-free grammar}
\acro{CFL}{context-free language}
\acro{CGLMP}{Collins-Gisin-Linden-Massar-Popescu}
\acro{CHSH}{Clauser-Horne-Shimony-Holt}
\acro{CLT}{central limit theorem}
\acro{CMOS}{complementary metal-oxide-semiconductor}
\acro{CNF}{conjunctive normal form}
\acro{CP}{completely positive}
\acro{CPT}{completely positive and trace preserving}
\acro{CS}{compressed sensing}
\acro{cs}{computer science}
\acro{CSA}{chemical shift anisotropy}
\acro{ctrl-VQE}{ctrl-VQE}
\acro{CV}{continuous-variable}

%D
\acro{DA}{Digital Annealer}
\acro{DAG}{directed acyclic graph}
\acro{DAQC}{digital-analog quantum computing}
\acro{DAU}{Digital Annealer Unit}
\acro{DD}{dynamical decoupling}
\acro{DFA}{deterministic finite automaton}
\acro{DFE}{direct fidelity estimation}
\acro{DFT}{discrete Fourier transform}
\acro{DL}{deep learning}
\acro{DM}{dark matter}
\acro{DMRG}{density matrix renormalization group}
\acro{DQI}{decoded quantum interferometry}
\acro{DT}{Darboux transform}

%E
\acro{EASE}{efficient, arbitrary, simultaneously entangling}
\acro{EBS}{empirical Bernstein stopping}
\acro{EF}{extended formulation}
\acro{ETH}{eigenstate thermalization hypothesis}

%F
\acro{FCI}{full configuration interaction}
\acro{FFT}{fast Fourier transform}
\acro{FID}{free induction decay}
\acro{FSSA}{finite-size scaling analysis}
\acro{FT}{Fourier transform}
\acro{FTQC}{fault-tolerant quantum computing}
\acro{FWHM}{full width at half maximum}

%G
\acro{GBS}{Gaussian Boson Sampling}
\acro{gcd}{greatest common divisor}
\acro{GF}{Green's function}
\acro{GG}{generalized geography}
\acro{GKP}{Gottesmann-Knill-Preskill}
\acro{GRM}{Gaussian random matrices}
\acro{GRU}{gated recurrent unit}
\acro{GS}{ground-state}
\acro{GST}{gate set tomography}
\acro{GT}{Gelfand-Tsetlin}
\acro{GTM}{gate-independent, time-stationary, Markovian}
\acro{GUE}{Gaussian unitary ensemble}

%H
\acro{HE}{hardware efficient}
\acro{HOG}{heavy outcome generation}
\acro{HOSM}{high-order spectral method}
\acro{HPC}{high-performance computing}
\acro{HS}{hybrid solver}
\acro{HZMS}{Halbzeitmeilenstein}

%I
\acro{IF}{integrating factor}
\acro{iid}{independent and identically distributed}
\acro{IMEX}{implicit-explicit}
\acro{IQP}{Instantaneous Quantum Polynomial time}
\acro{irrep}{irreducible representation}

%J
\acro{JM}{jointly measurable}
\acro{JW}{Jordan-Wigner}

%K
\acro{KKT}{Karush-Kuhn-Tucker}
\acro{kRDM}{k-reduced density matrix}

%L
\acro{LBA}{linear bounded automaton}
\acro{LBCS}{locally-biased classical shadow}
\acro{LC}{local Clifford}
\acro{LCBO}{linearly constrained binary optimization}
\acro{LCHS}{linear combination of Hamiltonian simulation}
\acro{LCU}{linear combination of unitaries}
\acro{LDOS}{local density of states}
\acro{LDP}{Lamb-Dicke parameter}
\acro{LDPC}{low density parity check}
\acro{LFU}{local fermionic unitary}
\acro{LFUs}{local fermionic unitaries}
\acro{LGE}{linear gradient estimator}
\acro{LHS}{left-hand side}
\acro{LHV}{local hidden-variable model}
\acro{LOCC}{local operations and classical communication}
\acro{LOP}{linear optical passive}
\acro{LP}{linear program}
\acro{LRC}{local random circuit}
\acro{LSTM}{long short-term memory}

%M
\acro{MAGIC}{magnetic gradient induced coupling}
\acro{Max-Cut}{maximum cut}
\acro{MAX-SAT}{maximum satisfiability}
\acro{MBL}{many-body localization}
\acro{MCM}{mid-circuit measurement}
\acro{MCMC}{Markov chain Monte Carlo}
\acro{MCQ}{multiple choice question}
\acro{mGST}{manifold \acs{GST}}
\acro{MILP}{mixed integer linear program}
\acro{MIP}{mixed integer program}
\acro{ML}{machine learning}
\acro{MLE}{maximum likelihood estimation}
\acro{MMP}{matrix mortality problem}
\acro{MNPP}{multiway number partitioning problem}
\acro{MPO}{matrix product operator}
\acro{MPS}{matrix product state}
\acro{MQLib}{Max-Cut and QUBO instances library}
\acro{MS}{M{\o}lmer-S{\o}rensen}
\acro{MSE}{mean squared error}
\acro{MSVE}{mean squared variation error}
\acro{MTM}{multi-tape Turing machine}
\acro{MUB}{mutually unbiased bases}
\acro{MUBs}{mutually unbiased bases}
\acro{MVE}{mean variation error}
\acro{MW}{micro wave}
\acro{mw}{micro wave}

%N
\acro{NFA}{non-deterministic finite automaton}
\acro{NFT}{nonlinear Fourier transform}
\acro{NISQ}{noisy and intermediate scale quantum}
\acro{NLSE}{nonlinear Schr{\"o}dinger equation}
\acro{NLSE+}{self-focusing nonlinear Schr\"odinger equation}
\acro{NLSE-}{defocusing nonlinear Schr\"odinger equation}
\acro{NMR}{nuclear magnetic resonance}
\acro{NN}{nearest-neighbor}
\acro{NTM}{non-deterministic Turing machine}

%O
\acro{ODE}{ordinary differential equation}
\acro{ONB}{orthonormal basis}
\acro{OPI}{optimal polynomial intersection}
\acro{OTOC}{out-of-time order correlator}
\acro{OVM}{operator-valued measure}

%P
\acro{PCP}{Post correspondence problem}
\acro{PDA}{pushdown automaton}
\acro{PDE}{partial differential equation}
\acro{PDF}{probability density function}
\acro{ph-AFQMC}{Phaseless Auxiliary-field Quantum Monte Carlo}
\acro{PM}{person month}
\acro{PMF}{probability mass function}
\acro{PMS}{post-measurement state}
\acro{PNR}{particle number-resolving}
\acro{PO}{Portfolio Optimization}
\acro{POVM}{positive operator valued measure}
\acro{PQC}{parametrized quantum circuit}
\acro{PSD}{positive-semidefinite}
\acro{PSR}{parameter shift rule}
\acro{PTM}{probabilistic Turing machine}
\acro{PVM}{projector-valued measure}

%Q
\acro{QA}{Quantum Annealer}
\acro{QAOA}{quantum approximate optimization algorithm}
\acro{QBF}{quantified Boolean formula}
\acro{QC}{quantum computation}
\acro{QCVV}{quantum characterization, verification, validation}
\acro{QEC}{quantum error correction}
\acro{QECC}{quantum error correction code}
\acro{QEM}{quantum error mitigation}
\acro{QET}{quantum eigenvalue transformation}
\acro{QFT}{quantum Fourier transform}
\acro{QHO}{quantum harmonic oscillator}
\acro{QiC}{quantum-inspired computing}
\acro{QM}{quantum mechanics}
\acro{QML}{quantum machine learning}
\acro{QMT}{measurement tomography}
\acro{QoI}{quantities of interest}
\acro{QPE}{quantum phase estimation}
\acro{QPT}{quantum process tomography}
\acro{QPU}{quantum processing unit}
\acro{QRAM}{quantum random access memory}
\acro{QRT}{quantum resource theory}
\acro{QSP}{quantum signal processing}
\acro{QST}{quantum state tomography}
\acro{QSVT}{quantum singular value transformation}
\acro{QTT}{quantized tensor train}
\acro{QUBO}{quadratic unconstrained binary optimization}
\acro{QWC}{qubit-wise commutativity}

%R
\acro{RB}{randomized benchmarking}
\acro{RBM}{restricted Boltzmann machine}
\acro{RC}{randomized compiling}
\acro{RDM}{reduced density matrix}
\acro{rf}{radio frequency}
\acro{RHS}{right-hand side}
\acro{RIC}{restricted isometry constant}
\acro{RIP}{restricted isometry property}
\acro{RK}{Runge-Kutta}
\acro{RKDP}{Runge-Kutta Dormand prince}
\acro{RL}{reinforcement learning}
\acro{RMSE}{root mean squared error}
\acro{RNN}{recurrent neural network}
\acro{ROBP}{read once branching program}
\acro{RPE}{robust phase estimation}
\acro{RQC}{random quantum circuit}
\acro{RSD}{relative standard deviation}
\acro{RSE}{robust shadow estimation}
\acro{RV}{random variable}

%S
\acro{SA}{simulated annealing}
\acro{SDG}{sustainable development goal}
\acro{SDP}{semidefinite program}
\acro{SFE}{shadow fidelity estimation}
\acro{SFN}{saddle free Newton}
\acro{SG}{Stern-Gerlach}
\acro{SGE}{Stern-Gerlach experiment}
\acro{SIC}{symmetric, informationally complete}
\acro{SLGE}{single measurement Bayesian linear gradient estimator}
\acro{SM}{Supplemental Material}
\acro{SNR}{signal-to-noise ratio}
\acro{SPAM}{state preparation and measurement}
\acro{SPCP}{silly Post correspondence problem}
\acro{SPSA}{simultaneous perturbation stochastic approximation}
\acro{SSFM}{split-step Fourier method}
\acro{SVD}{singular value decomposition}

%T
\acro{TCI}{tensor cross interpolation}
\acro{TM}{Turing machine}
\acro{TN}{tensor network}
\acro{TQBF}{true quantified Boolean formula}
\acro{TSP}{travelling salesman problem}
\acro{TT}{tensor train}
\acro{TV}{total variation}

%U
\acro{UCC}{unitary coupled cluster}
\acro{UCCS}{unitary coupled cluster single excitation}
\acro{UCCSD}{unitary coupled cluster single double excitation}
\acro{UI}{uninformative}
\acro{ULGE}{unbiased linear gradient estimator}
\acro{UN}{United Nations}
\acro{UTM}{universal Turing machine}

%V
\acro{VC}{vertex cover problem}
\acro{VH}{variational Hamiltonian}
\acro{VQA}{variational quantum algorithm}
\acro{VQE}{variational quantum eigensolver}

%W
\acro{WMA}{weighted measurement assemblage}

%X
\acro{XEB}{cross-entropy benchmarking}

%Z
\acro{ZS}{Zakharov-Shabat}
\acro{ZULF}{zero- to ultralow-field}

%Ü
\acro{ÜP}{Übergabepunkt}

\end{acronym}